\documentclass[%
reprint,
superscriptaddress,
frontmatterverbose, 
nofootinbib,
amsmath,amssymb,
aps,
prd,
prstab,
prstper,
floatfix,
]{revtex4-2}

\usepackage{graphicx}
\usepackage{dcolumn}
\usepackage{bm}
\usepackage{hyperref}
\usepackage[mathlines]{lineno}
\usepackage[caption=false]{subfig}
\usepackage{ulem} 
\usepackage{comment}
\usepackage{orcidlink}
\usepackage{multirow}

\usepackage{tikz}
\usepackage{adjustbox}
\usetikzlibrary{positioning, shapes.geometric, calc, fit}
\usetikzlibrary{arrows.meta}
\usepackage[
scale=0.7, marginratio={1:1, 2:3}, ignoreall,
text={7in,10in},centering,
margin=0.24in, 
total={6.5in,8.75in}, top=1.2in, left=0.6in,right = 0.6in, includefoot, 
]{geometry}

\usepackage{setspace}
\hypersetup{
	colorlinks=true, linkcolor=blue, 
    urlcolor=purple, 
	citecolor= cyan, 
    linktocpage = true
}
\usepackage{hyperref}
\usepackage{url}
\usepackage{natbib}
\usepackage{standalone}

\usepackage{enumitem}

\usepackage{array} 
\usepackage{multirow}
\usepackage{booktabs} 
\usepackage{amssymb}

\usepackage{xcolor}
\usepackage{pifont}
\newcommand{\cmark}{\textcolor{green}{\checkmark}}

\newcommand{\gp}[1]{{\textcolor{blue}{\sf{[Greg: #1]}} }}

\newcommand{\change}[1]{{\textcolor{blue}{\sf{#1}} }}

\begin{document}

\preprint{APS/123-QED}





\title{An Enhanced Feature-Driven Framework for Early Detection and Time-to-Merger Estimation of BNS and NSBH Inspirals in Next-Generation GW Detector Networks}



\author{\large Grigorios Papigkiotis \orcidlink{0009-0008-2205-7426}}
\email{gpapigki@auth.gr}
\affiliation{\large Department of Physics, Aristotle University of Thessaloniki,\\ Thessaloniki 54124, Greece}
\author{\large Georgios Vardakas \orcidlink{0000-0003-1352-2062}}
\email{gvardakas@auth.gr}
\affiliation{\large Department of Physics, Aristotle University of Thessaloniki,\\ Thessaloniki 54124, Greece}
\author{\large Nikolaos Stergioulas \orcidlink{0000-0002-5490-5302}}
\email{niksterg@auth.gr}
\affiliation{\large Department of Physics, Aristotle University of Thessaloniki,\\ Thessaloniki 54124, Greece}

\date{\today}

\begin{abstract}

Next-generation gravitational-wave (GW) observatories such as the Einstein Telescope (ET) and Cosmic Explorer (CE) are expected to detect binary neutron star (BNS) and neutron star--black hole (NSBH) inspirals with high signal-to-noise ratios and long in-band durations, making systematic pre-merger alerts increasingly realistic for multimessenger astronomy. In this work, we extend our previously developed feature-driven early-warning framework to coincident observations in networks of next-generation detectors. The resulting methodology, denoted \texttt{GW-FALCON II}, constructs multi-detector datasets from coincident observational time windows containing simulated partial-inspiral signals embedded in colored Gaussian noise, together with corresponding noise-only samples, 
generated from ET and CE design power spectral densities, extracts detector-specific statistical, temporal, and spectral features, and combines them into unified network-level inputs for compact feed-forward artificial neural networks (ANNs). In parallel, we develop dedicated regression ANNs to estimate the residual time to merger using 
detector-frame chirp-mass information taken from the injected source parameters. We demonstrate the method on BNS and NSBH populations across ET+CE, CE+CE, and ET+CE+CE detector-network configurations. The resulting classifiers achieve consistently strong performance, with test accuracies better than $97\%$ for BNS and above $98\%$ for NSBH, while maintaining false-alarm probabilities (FAPs) below $1\%$. The time-to-merger ANN models are trained separately for different $f_{\mathrm{max}}$ datasets, so that each model learns the mapping between the detector-frame chirp mass $\mathcal{M}_{c,\mathrm{det}}$ and the corresponding residual time to merger $\Delta t$ measured from the waveform frequency cutoff associated with that dataset. In this way, the models reproduce the $\Delta t(\mathcal{M}_{c,\mathrm{det}})$ relation established in this work, achieving median absolute relative errors below $1.41\%$ for BNS and $2.88\%$ for NSBH on the corresponding test sets, with model-dependent $90\%$ intervals contained within $[0.04,3.59]\%$ and $[0.11,10.25]\%$, respectively, and maximum deviations of $7.93\%$ and $19.27\%$. 
These results demonstrate the potential of feature-based multi-detector inference for computationally efficient early-warning detection, complemented by residual-time-to-merger estimation at the investigated inspiral stages.
To the best of our knowledge, this work presents the first deep-learning framework for early-warning BNS and NSBH detection in next-generation GW detector networks that integrates 
feature-based classification of coincident detector strain data with a dedicated residual-time-to-merger regression stage in a unified workflow.

\end{abstract}

\maketitle

\section{Introduction}
Gravitational-wave (GW) astronomy has established compact binary coalescences (CBCs) as key probes of fundamental physics and astrophysics. This way, GW observations have transformed the study of compact objects and relativistic gravity into a data-driven observational science. Since the first detections reported in the initial observing run (O1), successive releases of the Gravitational-Wave Transient Catalog (GWTC) by the LIGO-Virgo-KAGRA (LVK) Collaboration have expanded the sample of confident events through the second part of the fourth observing run O4b \cite{aasi2015advanced, acernese2014advanced,akutsu2021overview, abbott2019gwtc,abbott2021gwtc,abbott2021gwtc_2,abbott2023gwtc,abac2025gwtc, abac2025gwtc_2, abac2025gwtc_3,abac2026gwtc,abac2026gwtc_methods,abac2026gwtc_updated}. In addition, independent searches that analyze public data from the Gravitational Wave Open Science Center (GWOSC) \cite{gwosc}, along with community-produced catalogs such as the OGC  \cite{nitz20191,nitz20202,nitz20213,nitz20234}, IAS \cite{olsen2022new,mehta2025new,wadekar2023new}, PyCBC\_KDE \cite{kumar2024optimized}, and AResGW \cite{koloniari2025new}, have further expanded the number of publicly available CBC candidates. Together, these efforts have grown the sample to more than three hundred confident events with astrophysical probability $p_{\rm astro} \geq 0.5$ \cite{aubin2021mbta,allene2025mbta,farr2015counting,abbott2023gwtc,abac2025gwtc,abac2025gwtc_2}, enabling population-level inference of mass and spin distributions and CBC merger rates \cite{kumar2024optimized,abbott2023population,abac2025gwtc_pop,abbott2021population,farr2015counting,wolfe2026neural,abac2026gwtc_pop_studies}.

In particular, these GW catalogs show that, at the sensitivities achieved by the LVK detectors across the O1-O4b observing runs, binary black holes (BBHs) constitute the most frequently observed sources to date, while also confirming the presence of binary neutron star (BNS) and neutron star-black hole (NSBH) systems \cite{abbott2019gwtc,abbott2021gwtc,abbott2021gwtc_2,abbott2023gwtc,abac2025gwtc,abac2025gwtc_2,abac2025gwtc_3,olsen2022new,mehta2025new,wadekar2023new,kumar2024optimized,koloniari2025new}. 
BNS mergers are of particular importance because they can produce EM counterparts and place constraints on the physics of dense matter \cite{goodman1986gamma, Abbot2017multi,perego20172017gfo,mccully2017rapid,abbott2019properties}. For NSBH systems, however, EM counterparts are less certain and may be weak or absent, since bright emission typically requires tidal disruption of the neutron star outside the black hole, which occurs only for a restricted range of binary parameters (see e.g., Refs. \cite{kyutoku2021coalescence, barbieri2020electromagnetic}).
Notably, the multimessenger discovery of GW170817, detected during the second observing run (O2), remains a cornerstone of GW astronomy \cite{abbott2017gw170817, coulter2017swope, Abbot2017multi,abbott2017gravitational, cowperthwaite2017electromagnetic, soares2017electromagnetic,nicholl2017electromagnetic,margutti2017electromagnetic,margutti2017electromagnetic,chornock2017electromagnetic, abbott2019properties}. For this event, extensive coordinated observations spanning the EM spectrum, together with the GW signal, provided strong evidence for r-process nucleosynthesis in BNS mergers and constrained the properties of the ejecta and relativistic outflow, as well as the host-galaxy properties of the merger \cite{Abbot2017multi,perego20172017gfo,mccully2017rapid,abbott2017gw170817,coulter2017swope,abbott2017gravitational,cowperthwaite2017electromagnetic,soares2017electromagnetic,nicholl2017electromagnetic,margutti2017electromagnetic,chornock2017electromagnetic,abbott2019properties,goldstein2017ordinary,savchenko2017integral}.
Following the first multimessenger detection, subsequent confident BNS and NSBH events reported during the O3 and O4a observing periods have not been associated with confirmed EM counterparts, in part because sky-localization uncertainties were often too large to enable efficient and timely follow-up observations \cite{abbott2023gwtc,abac2025gwtc,abac2025gwtc_2}. Therefore, for such cases, low-latency alert dissemination is critical for multimessenger observations. Rapid alerts, together with accurate sky localization, allow EM facilities to initiate follow-up promptly after merger, increasing the likelihood of capturing rapidly fading post-merger emission (including prompt emission and the earliest afterglow phases) and enabling more effective coordination of EM follow-up resources when counterparts are brightest and evolving most rapidly \cite{metzger2020kilonovae, sagues2021detectability, meegan2009fermi, savchenko2017integral}. 

Beyond the O4 observing run, the LVK ground-based detector network is advancing through staged upgrades to current second-generation instruments and the development of theoretical concepts that bridge toward third-generation observatories. In the near term, upgrades to Advanced LIGO and Advanced Virgo aim to improve strain sensitivity and observational uptime. For LIGO detectors, this roadmap includes the planned A+ upgrade and the proposed Voyager design sensitivity, which targets further broadband sensitivity gains and serves as an intermediate pathway toward third-generation capabilities \cite{LIGO_A_plus,adhikari2020cryogenic}. Virgo is also pursuing continued sensitivity improvements through its upgrade program, including AdV+O5 and Virgo nEXT  \cite{acernese2023advanced,garufi2024advanced,abac2025gwtc,Acernese_virgo_plus_O5}. In parallel, the expansion of the global detector network, including LIGO-India \cite{saleem2021science}, is expected to improve sky localization and strengthen multimessenger follow-up capability \cite{abbott2020prospects,pandey2025critical}. Collectively, these upgrades and the expanded detector network are expected to increase the detection rates of BNS and NSBH mergers and to extend the duration over which their inspirals are detectable in band relative to earlier observing runs. Consequently, this underscores the need for robust low-latency triggering and alert dissemination to maximize the probability of detecting EM counterparts \cite{abbott2020prospects,capote2025advanced,pandey2025critical,sachdev2020early,hu2023rapid}.





Looking ahead, third-generation observatories such as the Einstein Telescope (ET) \cite{hild2011sensitivity,maggiore2020science,abac2025science,branchesi2023science} and Cosmic Explorer (CE) \cite{abbott2017exploring,reitze2019cosmic,evans2021horizon} are expected to deliver substantially improved strain sensitivity over a broader frequency range than current second generation detectors and their planned upgrades, thereby increasing CBC detection rates by orders of magnitude and enabling more comprehensive population and multimessenger studies \cite{iacovelli2022forecasting, kalogera2021next, gupta2023characterizing}.
By extending the sensitive band and reducing instrumental noise at both low and high frequencies, these facilities will increase the accumulated signal-to-noise ratio (SNR) of CBC signals in band and allow longer portions of the inspiral to be observed. Low-frequency sensitivity is central to early warning: BNS (and, NSBH systems with relatively low total mass) inspirals can remain in band for extended durations, and the accumulated SNR can become sufficient for confident triggering well before coalescence for a non-negligible fraction of sources \cite{punturo2010einstein,hild2011sensitivity,maggiore2020science,reitze2019cosmic,abac2025science,branchesi2023science,tsutsui2022early,nitz2020gravitational,chan2018binary,li2022exploring,reitze2019cosmic,abbott2017exploring,maggiore2008gravitational,evans2021horizon}. As a consequence, detection rates may rise dramatically, potentially reaching tens of thousands of events per year depending on astrophysical rate uncertainties and the adopted detection threshold (e.g., for a network of CE+CE+ET detectors with SNR $>10$, $N_{\rm BBH} = 9.5^{+5.5}_{-2.8}\times10^{4}\,{\rm yr}^{-1}$ and $N_{\rm BNS} = 4.7^{+7.2}_{-3.5}\times10^{5}\,{\rm yr}^{-1}$) \cite{iacovelli2022forecasting, kalogera2021next, gupta2023characterizing}. Improved sensitivity and network performance are also expected to enhance early-warning capability and sky localization, increasing the lead time available for coordinated multimessenger follow-up across the  EM spectrum \cite{sachdev2020early,tsutsui2022early,nitz2020gravitational,nitz2018rapid,chan2018binary,li2022exploring,kovalam2022early,magee2022observing,chaudhary2024low,kang2022electromagnetic,banerjee2023pre,abac2025science,reitze2019cosmic,evans2021horizon,hu2023rapid}. Recent work has further shown that the early-warning performance of ET can be significantly affected by site-dependent low-frequency noise and detector geometry, influencing both BNS warning times determined from accumulated network-SNR thresholds and premerger sky-localization accuracy \cite{crescimbeni2026impact}. At the same time, earlier triggers pose practical low-latency challenges: longer in-band signals increase the amount of data that must be processed in real time, and higher event rates motivate computationally efficient inference methodologies that can operate continuously, integrate cleanly with data conditioning, and deliver robust decisions within stringent latency requirements \cite{hild2011sensitivity,maggiore2020science,abac2025science,branchesi2023science,chaudhary2024low,chan2018binary,reitze2019cosmic,abbott2017exploring,reitze2019cosmic,evans2021horizon}.


Current low-latency CBC searches, including both detection and early-warning analyses, are primarily based on matched filtering with template banks. In this approach, detector strain data are correlated against modeled waveforms 
over the analyzed frequency range and combined with signal-consistency tests, background estimation, and multi-detector coincidence ranking to identify candidate events buried in detector noise \cite{maggiore2008gravitational,cannon2012toward,usman2016pycbc,dal2014implementing,messick2017analysis,sachdev2019gstlal,hanna2020fast,cannon2021gstlal,biwer2019pycbc,nitz2018rapid,allen2005chi,nitz2017detecting,davies2020extending,nitz2022dfinstad,kumar2024optimized,adams2016low,aubin2021mbta,allene2025mbta,chu2022spiir,klimenko2016method,drago2021coherent,klimenko2021cwb,klimenko2011localization,abbott2019gwtc,abbott2021gwtc,abbott2021gwtc_2,abbott2023gwtc,davis2021ligo,abac2025gwtc,abac2025gwtc_2,abac2025gwtc_3,ligo2025all,sachdev2020early,nitz2020gravitational,magare2023gear,magare2025early}. For early-warning applications, matched filtering pipelines such as GstLAL, PyCBCLive, and MBTA have incorporated inspiral-restricted matched-filtering strategies, allowing candidate signals to be identified before coalescence \cite{sachdev2020early,nitz2020gravitational,allene2025mbta}. Under favorable conditions, performance studies indicate that these approaches can identify BNS signals tens of seconds before merger, with warning times approaching one minute in some configurations, depending on the detector sensitivity, source properties, and the adopted false-alarm criteria. While highly effective, this approach can be computationally intensive, as it typically employs the full bank of theoretical waveforms. Therefore, it can become a bottleneck for real-time operation, particularly for CBC sources with more complex dynamics such as precession or generically misaligned spins, which require denser coverage of the waveform parameter space \cite{usman2016pycbc,dal2014implementing,messick2017analysis,abbott2019gwtc,abbott2021gwtc,abbott2021gwtc_2,abbott2023gwtc,davis2021ligo,abac2025gwtc,abac2025gwtc_2,abac2025gwtc_3,ligo2025all}. This challenge is expected to be amplified in third-generation GW observatories, where longer in-band inspirals and orders-of-magnitude higher event rates will further raise the computational demands of low-latency analysis and early alert generation with traditional matched-filtering pipelines \cite{hild2011sensitivity,maggiore2020science,abac2025science,branchesi2023science,abbott2017exploring,reitze2019cosmic,evans2021horizon,iacovelli2022forecasting, kalogera2021next, gupta2023characterizing}. These considerations motivate the investigation of complementary low-latency strategies that can reduce the computational cost while preserving sensitivity to CBC signals and supporting early-warning analyses in the third-generation detector era.


In parallel, machine-learning (ML) and deep-learning (DL) techniques have become powerful tools in GW astronomy, owing to their effectiveness across a wide range of tasks involving data processing, pattern recognition, and GW analysis \cite{cuoco2020enhancing,benedetto2023ai,zhao2023dawning,cuoco2025applications,stergioulas2024machine}. Notably, their computational efficiency arises from the fact that most of the processing is incurred during an offline training phase, enabling fast inference once deployed \cite{bishop2006pattern,goodfellow2016deep,prince2023understanding,lecun2015deep}. Accordingly, complex ML and DL architectures—including artificial neural networks (ANNs), Bayesian neural networks (BNNs), convolutional neural networks (CNNs), deep residual networks (ResNets), Autoencoders, and Transformers—have been applied successfully to a broad range of tasks, including CBC detection, burst searches, glitch classification and data-quality mitigation, parameter estimation, sky localization, and synthetic data generation (see, e.g., the Refs \cite{cuoco2020enhancing,benedetto2023ai,zhao2023dawning,cuoco2025applications,stergioulas2024machine,papigkiotis2026gw,nagarajan2025identifying,marx2025machine,yamamoto2025hybrid,vandyke2025cobits,silver2025search,koloniari2025new,kofler2026flexible} and references therein).  
In addition, DL techniques have shown strong potential for early-warning applications across both current- and next-generation detector scenarios. Previous studies have investigated premerger detection under Advanced-LIGO design sensitivity, simulated and real O3 noise, and projected O4 sensitivity \cite{baltus2021convolutional,yu2021early,baltus2022convolutional,martins2025improving,alfaidi2024long}, while Ref. \cite{papigkiotis2026gw} extends such investigations to ET- and CE-like sensitivities. In all cases, the reported early-warning performance of these approaches should be interpreted in light of the adopted detector sensitivities, assumed source properties, and false-alarm criteria, particularly when comparing results across different detector scenarios. DL methods have also been explored for the rapid estimation of GW source sky localization, further supporting their potential for real-time alert generation \cite{dax2025real}.

Building on this framework, feature-based DL offers a complementary approach to signal detection for both offline analyses and low-latency deployments. By mapping each time series segment window into a compact, fixed-length feature vector, it reduces the effective input dimensionality, improves training conditioning, and preserves a degree of interpretability while enabling fast inference suitable for streaming operation under realistic conditions \cite{lopez2025ameliorating,barandas2020tsfel,papigkiotis2026gw}. In Ref. \cite{papigkiotis2026gw}, we adopted this feature-driven philosophy and proposed the \texttt{GW-FALCON} pipeline, a feature-based deep-learning approach for low-latency classification aimed at generating early-warning alerts for BNS and NSBH inspirals in single-detector configurations relevant to third-generation GW observatories such as ET and CE \cite{hild2011sensitivity,maggiore2020science,abac2025science,branchesi2023science,abbott2017exploring,reitze2019cosmic,evans2021horizon}. To support pre-merger alerting at different lead times, we constructed datasets corresponding to multiple inspiral frequency cutoffs and trained a separate feed-forward ANN model for each dataset. More specifically, using the TSFEL Python library \cite{barandas2020tsfel}, we extracted a fixed feature vector from whitened and band-pass-filtered observation time windows (OTWs) of a chosen duration, containing either inspiral GW signal portions injected into noise or noise-only data. Then, we trained early-warning ANN models (EW-ANNs) to perform low-latency detection by classifying signal-plus-noise foreground segments against noise-only background segments in feature space. Across datasets, CBC classes employed, and detector configurations, this framework yielded strong classification performance and good generalization under the investigated conditions.

In this work, we extend that framework to a more realistic operational setting by incorporating multi-detector observations from two- and three-detector network configurations representative of third-generation observatories. Throughout, we adopt the same detector configurations as in Ref.~\cite{papigkiotis2026gw} and use them as theoretical placeholders, since the final ET and CE site locations and the corresponding network geometry are expected to be determined in the near future. This extension is motivated by the advantages of network-based detection: astrophysical signals appear coherently across detectors (up to light-travel-time delays and antenna-pattern projections), whereas instrumental noise is largely uncorrelated between sites. Coincidence and coherence information, therefore, provide powerful constraints for suppressing spurious noise triggers and improving alert reliability. Accordingly, we construct coincident foreground and background datasets by processing OTWs from simultaneously operating detectors, extracting per-detector TSFEL features using the same configuration as in Ref. \cite{papigkiotis2026gw}, and concatenating them into a network-level feature vector that serves as input to the EW-ANN classifier. 
Finally, we complement the EW-ANN classification stage with a dedicated ANN model that estimates the remaining time to coalescence from detector-frame chirp-mass information for inspiral segments defined by specific waveform frequency cutoffs, thereby linking each early-warning dataset to an approximate merger timescale.

A central goal of this paper is controlled benchmarking. We therefore reuse the same waveform BNS and NSBH populations, detector configurations, OTW definitions, preprocessing steps, and training/testing strategy as in Ref.~\cite{papigkiotis2026gw}, treating them explicitly as fixed benchmarks, so that performance differences can be attributed primarily to the inclusion of joint-network information rather than changes in the underlying data or ANN configuration. In this way, we quantify the incremental gain from extending single-detector, feature-based classification to a multi-detector setting under identical datasets and training assumptions. 
Furthermore, we introduce an auxiliary ANN for residual-time-to-merger inference, using detector-frame chirp-mass information across the inspiral stages associated with the adopted waveform frequency cutoffs, thereby providing an approximate merger timescale for each early-warning dataset. To the best of our knowledge, this work presents the first deep-learning framework for early-warning BNS and NSBH detection in next-generation GW detector networks that integrates low-latency, feature-based classification with a dedicated residual-time-to-merger regression stage in a unified workflow.

The paper is organized as follows. In Sec. \ref{sec:methodology_network}, we outline the benchmark setup adopted for third-generation GW detector networks. Section \ref{sec:datasets_features} describes the construction of the supervised-learning datasets and the associated feature-extraction strategy, including the generation of coincident detector data segments, the definition of observational time windows, and the mapping of the resulting time-series windows into fixed-length feature vectors. In Sec. \ref{sec:gwfalconII_framework}, we introduce the enhanced \texttt{GW-FALCON II} deep-learning framework associated with GW detector networks and the methodology employed for early time-to-merger estimation. We then present and discuss in Sec. \ref{sec:results_discussion} the performance of the trained ANN models for BNS and NSBH early-warning alerts, together with the corresponding models for relative-time-to-merger estimation. Section \ref{sec:summary_conclusions} summarizes the main findings and draws the overall conclusions of this work. Finally, Appendices~\ref{app:ew_ann_training_properties}, 
\ref{app:eval_Meas_class}, \ref{app:independent_window_far}, \ref{app:eval_meas_reg}, 
\ref{app:CBC_found_missed_parameter_space}, and 
\ref{app:luminosity_distance_efficiency} provide supplementary material supporting the main-text discussion. This includes the ANN training hyperparameters, the evaluation measures adopted in the classification and regression analyses, the ANNs' false-alarm behavior, the distributions of correctly identified and missed BNS and NSBH signals across the GW  parameter space, and the detection-efficiency curves of the EW-ANN models as a function of luminosity distance.

\section{\label{sec:methodology_network}Methodology and benchmark setup of third-generation detector networks}

\subsection{Signal loudness and early-warning detectability}

Matched filtering provides the standard cumulative detection statistic in CBC searches by quantifying the agreement between the detector strain data $d(t)$ and a modeled waveform template $h(t;\vec{\theta})$, characterized by source parameters $\vec{\theta}$ \cite{maggiore2008gravitational,nitz2018rapid}. Following the standard approach in GW data analysis \cite{allen2012findchirp,biwer2019pycbc,nitz2018rapid,allen2005chi,dal2014implementing,usman2016pycbc,nitz2017detecting,davies2020extending,nitz2022dfinstad,kumar2024optimized}, both $d(t)$ and $h(t;\vec{\theta})$ are transformed to the frequency domain to enable efficient noise-weighted cross-correlation. Over the analysis frequency band $[f_{\mathrm{min}},f_{\mathrm{max}}]$, the corresponding optimal SNR is obtained when the template waveform is correlated with itself, and is given by
\begin{align}
\label{eq:opt_snr}
\rho_{\mathrm{opt}}
=
2\left(
\int_{f_{\mathrm{min}}}^{f_{\mathrm{max}}}
\frac{|\tilde{h}(f;\vec{\theta})|^2}{S_n(f)}\,df
\right)^{1/2},
\end{align}
where $\tilde{h}(f;\vec{\theta})$ denotes the Fourier-domain waveform template and $S_n(f)$ is the one-sided noise power spectral density (PSD) of the detector. At this point, $\rho_{\mathrm{opt}}$ provides a reference measure of the signal strength, or loudness, as observed by the detector, and serves as a benchmark for assessing detectability within the matched-filter framework. Furthermore, for a network of GW observatories indexed by $i=1,\ldots, N$, the incoherent network optimal SNR is commonly defined as:
\begin{align}
\label{eq:net_snr}
\rho_{\mathrm{net}}=\left(\sum_{i=1}^{N}\rho_{\mathrm{opt},i}^2\right)^{1/2},
\end{align}
where $\rho_{\mathrm{opt},i}$ is computed independently for each interferometer. This network combination provides a more representative measure of the signal strength across the network than any single-detector optimal SNR.

In practice, interferometer data depart from the stationary Gaussian-noise idealization. Non-Gaussian and non-stationary artifacts, including transient glitches, can produce prominent peaks in the SNR time series that resemble GW signals. When two or more detectors provide coincident data, offline and low-latency analyses impose coincidence across the network to suppress single-detector noise artifacts and apply signal-consistency tests, such as the $\chi^2$ time--frequency discriminator, to penalize triggers inconsistent with the expected GW waveform morphology \cite{allen2005chi,babak2013searching,nitz2018rapid}. For each candidate trigger, GW searches typically quantify detection confidence using a false-alarm rate (FAR), which estimates the rate at which noise fluctuations and glitches produce a ranking statistic at least as large as that of the candidate. The ranking statistic is commonly constructed as a multivariate combination of multiple metrics, such as the matched-filter SNR and the signal-consistency $\chi^{2}$ test \cite{messick2017analysis,nitz2018rapid,cannon2021gstlal,usman2016pycbc,davies2020extending, nitz2022dfinstad, kumar2024optimized}. In DL-based approaches, the ranking statistic can be obtained directly from the model output (e.g., a classification probability or detection score) \cite{koloniari2025new,cuoco2025applications,cuoco2020enhancing,trovato2024neural}. Candidate events are also often assigned an astrophysical probability $p_{\mathrm{astro}}$, which quantifies the likelihood that a trigger is astrophysical rather than of terrestrial origin. Following the standard practice, events with $p_{\mathrm{astro}}\ge 0.5$ are considered as confident GW candidates \cite{aubin2021mbta,allene2025mbta,farr2015counting,abbott2023gwtc,abac2025gwtc,abac2025gwtc_2}.

For early-warning alert studies, however, the relevant GW waveform morphology is restricted to the inspiral portion accumulated up to a chosen pre-merger part of the signal. The appropriate loudness measure is then the partial-inspiral SNR (PI SNR), defined in direct analogy with Eq.~(\ref{eq:opt_snr}) by 
replacing the full waveform with an inspiral-only (or time-truncated) template
$h_{\mathrm{PI}}$ that retains the signal portion associated with the pre-merger stage under consideration, with the frequency integration restricted to the corresponding analysis band \cite{baltus2021convolutional,baltus2022convolutional}. Thus, PI SNR provides a physically meaningful measure of the signal power available at a given lead time, thereby quantifying early-warning triggering prospects and EM follow-up opportunities. Because a substantial fraction of the SNR accumulates at higher frequencies during the late inspiral and merger, restricting the analysis to an early inspiral segment yields a PI SNR that is smaller than the full-band optimal SNR; correspondingly, the available signal power is reduced relative to the merger, consistent with the lower waveform amplitude of the early inspiral. Therefore, it increases as a larger fraction of the inspiral is integrated within the adopted observation window (equivalently, as the instantaneous maximum frequency $f_{\mathrm{max}}$ is raised), improving detectability but reducing the available pre-merger lead time for early-warning triggering. These objectives introduce a practical trade-off: integrating longer improves PI SNR and detection robustness, while triggering earlier maximizes lead time. Early-warning strategies, therefore, should seek PI-SNR thresholds that maintain reliable detections while still providing sufficient lead time for EM follow-up. Accordingly, for a detector network, an incoherent network PI SNR can be defined in direct analogy with the full-band case in Eq.~(\ref{eq:net_snr}) by replacing $\rho_i$ with the corresponding partial-inspiral values $\rho_{i,\mathrm{PI}}$, computed using the signal-portion $h_{\mathrm{PI}}$ and the detector-specific PSD. In this case, this quantity provides a convenient pre-merger loudness metric for low-latency triggering and rapid sky localization.

\subsection{Representative third-generation detector networks}

To enable a controlled extension from single-detector to multi-detector early-warning inference, we retain the same ET- and CE-like benchmark detector configurations and noise levels adopted in our previous study, now combined into coincident two- and three-detector network configurations. To model detector strain noise in our simulations, we generated colored Gaussian realizations consistent with analytical design PSDs for ET and CE. More specifically, for the ET- and CE-like configurations we adopted the ET-D and wideband CE design sensitivity PSDs---\texttt{EinsteinTelescopeP1600143} and \texttt{CosmicExplorerWidebandP1600143}, respectively---to generate colored Gaussian noise and construct the simulated detector strain data\footnote{Additional information on analytical PSD models and generators for detector design sensitivities is available in the PyCBC documentation (\url{https://pycbc.org/pycbc/latest/html/pycbc.psd.html}).}  \cite{punturo2010einstein,hild2011sensitivity,abbott2017exploring,maggiore2020science,abac2025science,reitze2019cosmic,evans2021horizon}. Specifically, the ET-D PSD is assigned
to all interferometers comprising the ET-based
configurations, whereas the CE-wideband PSD
is adopted for the CE-based configurations. Differences in detector arm lengths
therefore characterize the assumed configurations
without introducing distinct arm-length-dependent
sensitivity curves. This common-PSD prescription
provides a controlled setting for investigating
the contribution of coincident detector information
under consistent sensitivity assumptions within
each detector family. The purpose of this choice is methodological: by keeping the underlying detector facilities and PSDs fixed, one can directly assess the benefit of incorporating synchronized network information into the feature-based classification problem, without conflating it with changes in sensitivity and detector assumptions.

Building on this discussion, the employed ET-like configurations are represented in two forms. First, ET1 denotes a single-site ET observatory, modeled as an array of three interferometers with $10\,\mathrm{km}$ arms arranged in a triangular geometry \cite{punturo2010einstein,hild2011sensitivity,maggiore2020science,abac2025science,branchesi2023science}. Second, ET2 denotes a $2$L-$45^{\circ}$ ET-like two-site configuration, represented by two $15\,\mathrm{km}$ L-shaped interferometers located at distinct sites, with the second rotated by $45^{\circ}$ relative to the first \cite{maggiore2020science,abac2025science,branchesi2023science}. In addition, CE-like facilities are commonly modeled as L-shaped interferometers with varying arm lengths \cite{abbott2017exploring,reitze2019cosmic,evans2021horizon}. Within this framework, we considered two benchmark detectors, denoted CE1 and CE2, with arm lengths of 20 km and 40 km, respectively. However, the final designs of both ET and CE remain under development. For ET, both a single-site triangular configuration and a co-located two-interferometer design with nontrivial orientation diversity are currently under consideration, with a decision among the European candidate sites expected in the near future. Similarly, for CE, the number of planned facilities and their locations in North America are still under evaluation, and final design and site-selection decisions are anticipated in the coming years.

Within this framework, since the final site locations of the planned third-generation observatories have not yet been determined, we assign ET-like and CE-like configurations to representative European and North American locations corresponding to existing second-generation facilities \cite{aasi2015advanced, acernese2014advanced}. Specifically, ET1 is placed at the Virgo site, while ET2 uses Virgo and GEO600 \cite{willke2002geo} for its two L-shaped interferometers, with the second facility rotated by $45^{\circ}$ with respect to the first. Likewise, CE1 and CE2 are associated with the Hanford and Livingston sites, respectively. As such, this choice reflects an agnostic approach in which we treat the current detector locations as temporary placeholders. Although individual-source sky localization and arrival-time patterns depend on the detector siting, we expect only weak sensitivity to modest changes in the assumed locations within North America and Europe when averaging over large ensembles of simulated injections and the resulting SNR distributions \cite{li2022exploring}. In this way, the early-warning approach investigated here is driven primarily by the network geometry, detector sensitivity, and the availability of coincident information, rather than by variations in the assumed site coordinates \cite{maggiore2020science,abac2025science,branchesi2023science,abbott2017exploring,reitze2019cosmic,evans2021horizon}.

Using the detector placeholders defined above, we consider the multi-detector networks summarized in Table~\ref{tab:det_network_prd_full}. In all cases, we adopt a consistent notation to identify the participating third-generation observatories and the assumed site locations. The resulting set spans a representative hierarchy of network configurations, ranging from two-detector ET-CE and CE-CE combinations to three-detector layouts that more closely resemble the coincident operation expected to be most relevant for third-generation low-latency GW detection and early-warning alerts. Notably, a network of simultaneously observing detectors provides additional coincident constraints and can improve sky localization by adding independent arrival-time baselines and antenna-pattern diversity \cite{abac2025science,maggiore2008gravitational,schutz2011networks}.

\begin{table}[!tbh]
\caption{\label{tab:det_network_prd_full}Two- and three-detector configurations of theoretical third-generation GW observatories employed in this work. Columns list the detector network configuration and notation, followed by the assumed sites corresponding to present second-generation observatories: V1 (Virgo), G1 (GEO$600$), H1 (LIGO-Hanford), and L1 (LIGO-Livingston). A \cmark\ symbol indicates the site where the detector was placed. ET1 denotes a triangular ET-like array with \(10\,\mathrm{km}\) arms, ET2 denotes a \(2\)L--\(45^{\circ}\) ET-like realization comprising two \(15\,\mathrm{km}\) L-shaped interferometers located at distinct sites, and CE1 and CE2 denote CE-like L-shaped facilities with \(20\,\mathrm{km}\) and \(40\,\mathrm{km}\) arms, respectively. All detector locations are adopted as theoretical placeholders.}
\begin{ruledtabular}
\begin{tabular}{c|c|cccc}
\multirow{3}{*}{\textbf{Detector Network}} & \multirow{3}{*}{\textbf{Notation}}& \multirow{3}{*}{\textbf{V1}}& \multirow{3}{*}{\textbf{G1}} & \multirow{3}{*}{\textbf{H1}}&\multirow{3}{*}{\textbf{L1}} \\
 & &  &    &  &\\
 &  & &    & & \\
\hline
&  ET1+CE1 & \cmark & - & \cmark & -\\
\multirow{3}{*}{Two Detectors}
&  ET1+CE2 & \cmark & - & - & \cmark\\
&  ET2+CE1 & \cmark & \cmark & \cmark & -\\
&  ET2+CE2 & \cmark & \cmark & - & \cmark\\
&  CE1+CE2 & - & - & \cmark & \cmark\\
\hline
\multirow{2}{*}{Three Detectors}
&  ET1+CE1+CE2 & \cmark & - & \cmark & \cmark\\
&  ET2+CE1+CE2 & \cmark & \cmark & \cmark & \cmark \\
\end{tabular}
\end{ruledtabular}
\end{table}



\subsection{Detector response and the role of network coherence}

Beyond the intrinsic signal strength, the detector's PSD sensitivity, and placement of individual third-generation observatories, the response of a detector network to a CBC waveform depends on the geometry of each detector and on the source position and orientation relative to the network. A passing GW described by $\vec{\theta}$ parameters carries two polarizations in the wave frame, denoted by $h_{+}(t;\vec{\theta})$ and $h_{\times}(t;\vec{\theta})$, and each detector configuration measures a particular linear combination determined by its antenna response. As a result, a single in-band GW signal produces detector-dependent strain amplitudes, phases, and SNRs across the network.

Building on this discussion, in a spherical coordinate system centered on detector $k$, the measured data strain can be expressed as
\begin{align}
d_k(t)=n_k(t)+h_{\mathrm{det},k}(t;\vec{\theta}),
\end{align}
where $n_k(t)$ is the instrumental noise and $h_{\mathrm{det},k}(t;\vec{\theta})$ represents the in-band response of the detector to the incoming signal. This response depends on the interferometer geometry and on the source's sky position and orientation. 
More specifically, in the wave-frame and the standard polarization basis, the associated detector's response takes the form
\begin{align}
\label{eq:detector_response}
h_{\mathrm{det},k}(t;\vec{\theta})
= 
\nonumber F^{(k)}_{+}(\theta,\phi,\psi)\,
h_{+}(t-\tau_k;\vec{\theta})
 & \\
+ F^{(k)}_{\times}(\theta,\phi,\psi)\,
h_{\times}(t-\tau_k;\vec{\theta}),
\end{align}
where $F^{(k)}_{+}$ and $F^{(k)}_{\times}$ are the antenna-pattern functions of detector $k$, $(\theta,\phi)$ specify the source sky position in the detector frame, $\psi$ is the polarization angle, and $\tau_k$ denotes the arrival-time offset at site $k$ relative to a chosen reference (typically either the geocentric event time or a reference-detector trigger time) \cite{schutz2011networks,maggiore2008gravitational}. In this framework, for the ET1 configuration, we adopted the triangular-detector antenna-pattern functions given in Ref.~\cite{regimbau2012mock}. Furthermore, for the ET2 and CE-like L-shaped configurations, we used the L-interferometer antenna patterns summarized in Refs.~\cite{schutz2011networks,maggiore2008gravitational}. A detailed summary of the employed antenna-pattern conventions is provided in Ref.~\cite{papigkiotis2026gw}. Consequently, a single GW signal produces detector-dependent responses through antenna-pattern projection and inter-site arrival-time delays. These inter-site delays are small in absolute terms, with coincident arrival times differing by up to $\sim\!10\,\mathrm{ms}$ for a two-detector CE+CE network and up to $\sim\!30\,\mathrm{ms}$ across the ET+CE+CE configuration under the assumed site locations.

At sufficiently low frequencies, GW signals can remain in the detector band for extended durations \cite{maggiore2008gravitational,hild2011sensitivity,maggiore2020science,abac2025science,reitze2019cosmic,evans2021horizon}. At the same time, the Earth’s rotation changes the signal's apparent source sky position in the detector frame and introduces a slow time dependence in the antenna-pattern functions $F_{+}$ and $F_{\times}$ for long-duration observations \cite{schutz2011networks,maggiore2008gravitational}. In addition, as the GW signal remains in band, the detector’s motion relative to the source induces a Doppler modulation of the signal phase. However, for the early-warning timescales of up to hundreds of seconds emphasized here, this Doppler modulation is typically subdominant for sky-localization inference uncertainties relevant to EM follow-up campaigns and can be neglected at leading order \cite{chan2018binary}.

In any case, this detector dependence is central to the interpretation of coincident GW observations. The antenna-pattern functions modulate the observed GW strain amplitude and therefore the signal loudness in each detector. For a given CBC source, one interferometer may observe a comparatively strong signal while another registers a weaker response, depending on the sensitivity and the relative source-detector geometry. Furthermore, the arrival-time offsets encode the signal’s propagation across the Earth and provide key timing constraints for network-based sky localization and source-parameter estimation \cite{schutz2011networks,maggiore2008gravitational,chan2018binary,hu2023rapid}. Moreover, the relative phase and amplitude relationships across detectors carry physical information that instrumental noise fluctuations are unlikely to reproduce coherently. Consequently, when an astrophysical signal is detectable in multiple observatories, it is expected to yield mutually consistent timing and amplitude patterns across the network (up to antenna-pattern projection and inter-site delays). In contrast, accidental noise fluctuations are, to a good approximation, local and uncorrelated between sites \cite{schutz2011networks,cannon2012toward,sachdev2020early,nitz2020gravitational,chan2018binary,hu2023rapid}.


These considerations are especially pertinent in the early-warning alerts framework considered here. During the early inspiral phase, only the low-frequency signal portion has accumulated in band, so the available PI SNR can remain modest \cite{sachdev2020early,nitz2020gravitational,chan2018binary,li2022exploring,hu2023rapid, baltus2021convolutional,baltus2022convolutional,papigkiotis2026gw}. Under these conditions, a single detector may show only a marginal excess of the signal above the background. However, in a detector network, even modest signal contributions become more informative when assessed jointly, because requiring consistency in inter-site arrival times (within light-travel delays) and in the relative amplitude/phase response across detectors provides an additional physical constraint beyond per-detector loudness alone \cite{schutz2011networks,cannon2012toward,chan2018binary,hu2023rapid}. Accordingly, multi-detector early-warning alerting benefits not only from the larger accumulated incoherent network PI SNR, but also from the expectation that an astrophysical signal produces a mutually consistent coincident trigger pattern that instrumental noise typically does not \cite{sachdev2020early,nitz2020gravitational,li2022exploring,hu2023rapid}.


\subsection{\label{subsec:waveform_parameters} BNS and NSBH Waveforms Distributions}

To preserve a benchmark setting for assessing the impact of a network of third-generation observatories, we retain the same assumptions for the CBC parameter distributions as in Ref.~\cite{papigkiotis2026gw}. Focusing on the early-inspiral portion of the signal relevant for pre-merger alerts, we restrict to nonspinning CBC systems, since spin contributions enter the inspiral phasing at higher post-Newtonian order \cite{blanchet2024post}. We also neglect tidal effects, which become informative primarily at higher frequencies closer to merger ($\gtrsim 100$--$400\,\mathrm{Hz}$) and are subdominant in the low-frequency, $\mathcal{O}(10)\,\mathrm{Hz}$, regime employed in this work \cite{chatziioannou2020neutron,flanagan2008constraining,dietrich2021interpreting}. For the source-parameter distributions, we consider both BNS and NSBH systems and generate the corresponding inspiral signals using the \texttt{SpinTaylorT4} approximant \cite{buonanno2003detecting}. BNS source component masses $m_1$, and $m_2$ are drawn uniformly in the source frame from $1$--$3\, M_{\odot}$ distribution, enforcing $m_1>m_2$. Furthermore, for NSBH systems, the NS source mass is sampled uniformly over the same interval, while the corresponding BH mass is drawn uniformly within the range $[3,20]\, M_{\odot}$. This range targets relatively low-mass BH binaries and also includes the putative $3$--$5\, M_{\odot}$ lower-mass-gap region \cite{ligo2024observation}. Following the MLGWSC-1 data challenge setup \cite{schafer2023first}, we sample signals in chirp distance rather than uniformly in comoving volume, which increases the representation of lower-mass systems and nearby events in our simulated data sets. 

For the remaining parameters of interest, we adopt uniform sky position by sampling the right ascension $\alpha\sim\mathcal{U}(0,2\pi)$ and the declination $\delta$ through $\sin\delta\sim\mathcal{U}(-1,1)$. In addition, we also consider isotropic source orientation by sampling the inclination angle $\cos\iota\sim\mathcal{U}(-1,1)$. Finally, we draw the polarization angle $\psi$ and coalescence phase $\Phi_0$ uniformly within the range $[0,2\pi]$. In each case, the luminosity distance $d_L$ and the associated redshift $z$ are inferred consistently from the adopted chirp-distance distribution and a fiducial cosmological model\footnote{More specifically, redshifts are computed in a fiducial flat $\Lambda$CDM cosmology (Planck 2018) by inverting the luminosity-distance relation $d_L(z)$ using the \textsc{Astropy} Python library \cite{price2022astropy}.}. Therefore, the BNS and NSBH source-frame component masses are mapped to the detector frame using the inferred redshift, thereby yielding redshifted waveforms that are then injected into the detector strain data.

Both the simulated detector strain data and the injected waveforms are sampled at $512\,\mathrm{Hz}$. We generate an ensemble of $10^{6}$ GW signals for each CBC category considered. In addition, waveforms are generated with low-frequency cutoffs of $12\,\mathrm{Hz}$ for BNS systems and $8\,\mathrm{Hz}$ for NSBH systems. For the adopted mass ranges and $f_{\mathrm{low}}$ choices, the resulting BNS signals span durations from hundreds to thousands of seconds in the detector's band. In contrast, NSBH signals typically last a few hundred seconds, with longer durations for lower chirp-mass binaries. 
Furthermore, Figs. \ref{fig:BNS_models_found_missed_plots} and \ref{fig:NSBH_models_found_missed_plots} in Appendix \ref{app:CBC_found_missed_parameter_space} present the CBC parameter distributions for the BNS and NSBH populations used in this work, including the detector-frame chirp mass among other parameters. The adopted chirp-distance sampling, together with the resulting luminosity-distance distributions for the two populations, is described in Ref. \cite{papigkiotis2026gw} (see e.g., Fig. 3 and Table II therein for a detailed review).


Motivated by the prospect of multimessenger detectability, we restrict the BNS luminosity-distance distribution to nearby sources where kilonova emission may remain observable \cite{metzger2020kilonovae,sagues2021detectability}. For NSBH systems, EM counterparts are less certain and may be weak or absent. Producing bright emission typically requires tidal disruption of the neutron star outside the black hole, which occurs only in a restricted region of parameter space \cite{kyutoku2021coalescence,barbieri2020electromagnetic}. Nevertheless, extending the NSBH distance distribution to large values is optimistic for joint GW-EM observations but remains useful for exploring best-case multimessenger scenarios, while GW-only NSBH detections such as the GW200115 event can still place informative constraints on formation channels and compact-object properties \cite{dichiara2021constraints}. In the longer term, with third-generation observatories in operation, CBC detections are expected to increase by orders of magnitude and extend to higher redshifts and luminosity distances, shifting GW observing toward a survey-scale regime where low-latency pre-merger alerts can become routine, even though EM follow-up will remain most effective for the nearby subset of events \cite{maggiore2020science,reitze2019cosmic,iacovelli2022forecasting,kalogera2021next}. 

Taken together, the assumptions described above define controlled injection populations tailored to the early-warning and multimessenger scenarios investigated in this work. In particular, sampling in chirp distance rather than uniformly in comoving volume represents a deliberate population-design choice, emphasizing the source regimes most relevant to the present study while enabling a consistent assessment of the proposed early-warning methodology across the explored BNS and NSBH parameter ranges.

\section{\label{sec:datasets_features}Multiple-detector datasets and feature extraction}

\subsection{Coincident observational time windows}

Building on the detector-response relation introduced in Eq. \ref{eq:detector_response}, we generated an ensemble of $10^6$ redshifted detector-frame waveforms $h_{\mathrm{det},k}(t;\vec{\theta})$ for each of the BNS and NSBH systems and injected them into simulated strain data. For each GW injection, we drew a single parameter set $\vec{\theta}$, shared across detectors, and constructed the corresponding detector-dependent responses across the network. In each case, the detector background was modeled as colored Gaussian noise consistent with the relevant design-sensitivity PSD, adopting ET-D for ET-based configurations and the CE-wideband curve for CE-based ones. Furthermore, the duration of the detector's noise strain segment used for each injection depends on the component masses and, across the considered CBC populations, ranges from a few hundred to several thousand seconds.

Given the simulated detector-network strain data, our objective is to develop an early-warning detection methodology that distinguishes coincident foreground segments containing a selected inspiral portion of the GW signal from noise-only background segments. For the foreground datasets, we adopt the same dataset-construction procedure introduced in Ref. \cite{papigkiotis2026gw} for the single-detector case. More specifically, for BNS signals, we generated eleven foreground datasets characterized by the maximum instantaneous GW frequencies
\[
f_{\max}=\{14,15,16,17,18,19,20,22,25,27,30\}\,\mathrm{Hz},
\]
while for the NSBH waveforms, we considered nine corresponding datasets with
\[
f_{\max}=\{14,15,16,17,18,19,20,22,25\}\,\mathrm{Hz}.
\]

Furthermore, for a given CBC waveform and the chosen $f_{\max}$, we define $t_{\max}$, measured relative to the coalescence time $t_c$, as the time at which the inspiral part of the signal reaches the associated instantaneous maximum frequency. The corresponding detector-dependent times differ only by inter-site light-travel delays, which are typically at the level of a few to tens of milliseconds for the ground-based third-generation configurations considered here. 
In addition, at the low frequencies used in this analysis, the inspiral part of the signal evolves slowly enough that millisecond-level inter-site timing offsets are negligible for the adopted $f_{\max}$-based segmentation. 
Therefore, after applying the appropriate timing shifts between detectors, we treat the associated data segments as effectively synchronized for the purpose of constructing the coincident network datasets.

Regarding the dataset construction, for each detector, we first extract an initial $60\,\mathrm{s}$ foreground window within the range  $[t_{\max}-50\,\mathrm{s},\, t_{\max}+10\,\mathrm{s}]$, which encloses the selected inspiral portion of the GW signal. Each time series window is then whitened using a one-sided PSD estimated from an independent $400\,\mathrm{s}$ noise-only segment from the same detector, computed with Welch's method \cite{allen2012findchirp,welch2003use,villwock2008application}. At this point, we should note that the selected background noise segments used for whitening are generated independently for each injection, using distinct random seeds. After whitening, the data are band-pass filtered with a high-pass cutoff of $12\,\mathrm{Hz}$ and a low-pass cutoff set by the corresponding $f_{\max}$ of that dataset. From each filtered foreground segment, we define a $40\,\mathrm{s}$ observation time window (OTW) spanning the interval $[t_{\max}-40\,\mathrm{s},\,t_{\max}]$. The additional $10\,\mathrm{s}$ extending beyond $t_{\max}$ in the initial $60\,\mathrm{s}$
segment serves as a preprocessing buffer and is excluded from the final OTW. This segment is therefore band-limited by a lower frequency cutoff of $12\,\mathrm{Hz}$ and an upper cutoff set by the selected $f_{\max}$. The instantaneous GW frequency at the beginning of the OTW, determined from the injected waveform before filtering, depends on the waveform parameters and may differ from the fixed lower cutoff of the analysis band.

Following Ref.~\cite{papigkiotis2026gw}, we adopt the same OTW duration for the BNS and NSBH inspiral portions considered in the early-warning alert investigation. This choice reflects an empirical trade-off between retaining sufficient inspiral information and maintaining low latency over the explored parameter space. Across injections, the resulting time-series windows define the foreground dataset $D_i$ for each $f_{\max}$ value and CBC class\footnote{For the BNS case, we use $i=1,\ldots,11$, where $i=1$ corresponds to $f_{\max}=14\,\mathrm{Hz}$ and $i=11$ to $f_{\max}=30\,\mathrm{Hz}$. Furthermore, for NSBH datasets we take $i=1,\ldots,9$, where $i=1$ corresponds to $f_{\max}=14\,\mathrm{Hz}$ and $i=9$ to $f_{\max}=25\,\mathrm{Hz}$. In both cases, intermediate indices follow the ordered $f_{\max}$ values reported.}. Additionally, we constructed a matched background dataset $D_i'$ from noise-only OTWs using the same whitening, band-pass filtering, and windowing procedure. In this way, the datasets $D_i$ and $D_i'$ share the same upper frequency cutoff $f_{\max}$. Extending this framework to a detector network, we combine the synchronized foreground OTWs
from the participating detectors for each injection to construct the corresponding network-level foreground dataset $D_{\mathrm{net},i}$.
Using the same procedure, we constructed the matched network-level background set $D'_{\mathrm{net}, i}$, yielding paired foreground and background datasets for the subsequent analysis. In this way, both datasets undergo identical preprocessing, differing only in whether an injected GW signal is present across the detector network. Thus, for a given CBC source realization, the foreground dataset $D_{\mathrm{net}, i}$ contains mutually consistent inspiral information across detectors. By contrast, the corresponding background set $D'_{\mathrm{net}, i}$ comprises synchronized, noise-only streams with independent noise realizations.

\begin{figure*}[!thb]
    \centering
    \subfloat[BNS: ET2+CE1 configuration]{%
    \includegraphics[width=0.47\textwidth]{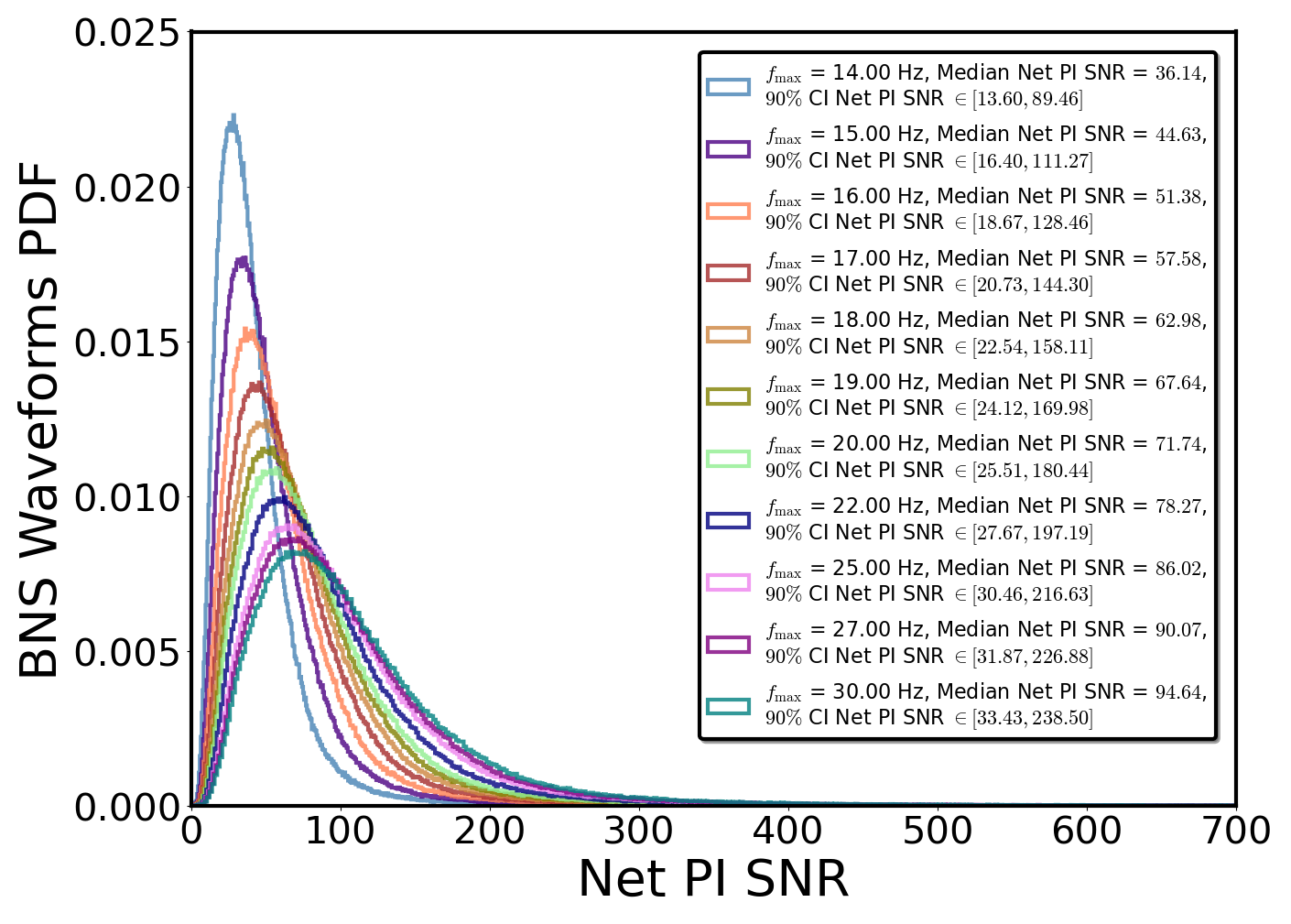}
    \label{fig:bns_etvg_ceh_pisnr}} 
    \subfloat[BNS: ET2 + CE1 + CE2 configuration]{%
    \includegraphics[width=0.47\textwidth]{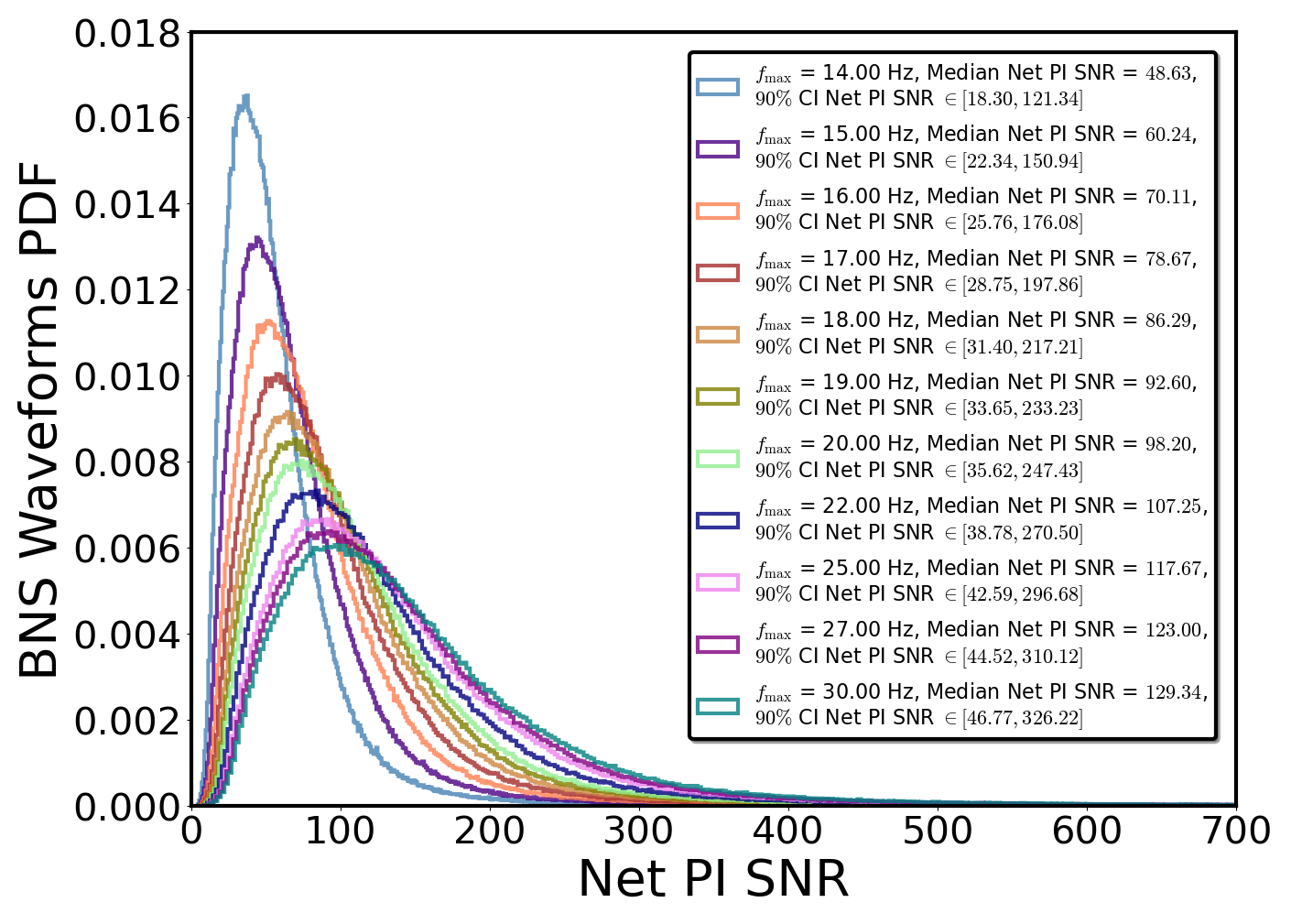}
    \label{fig:bns_etvg_ceh_cel_pisnr}}\\
    \subfloat[NSBH: ET2 + CE1 configuration]{%
    \includegraphics[width=0.47\textwidth]{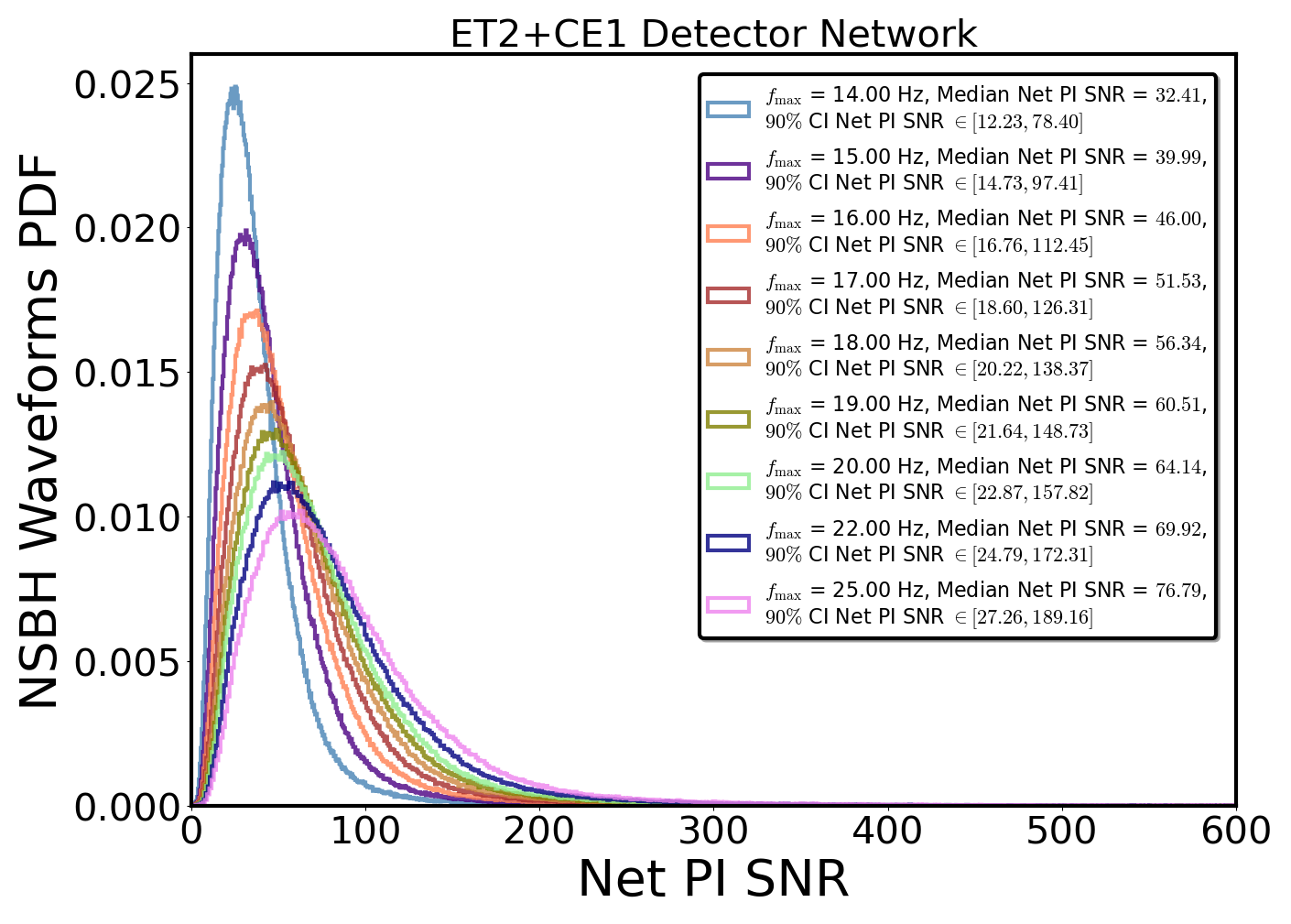}
    \label{fig:nsbh_etvg_ceh_pisnr}}
    \subfloat[NSBH: ET2 + CE1 + CE2 configuration]{%
    \includegraphics[width=0.47\textwidth]{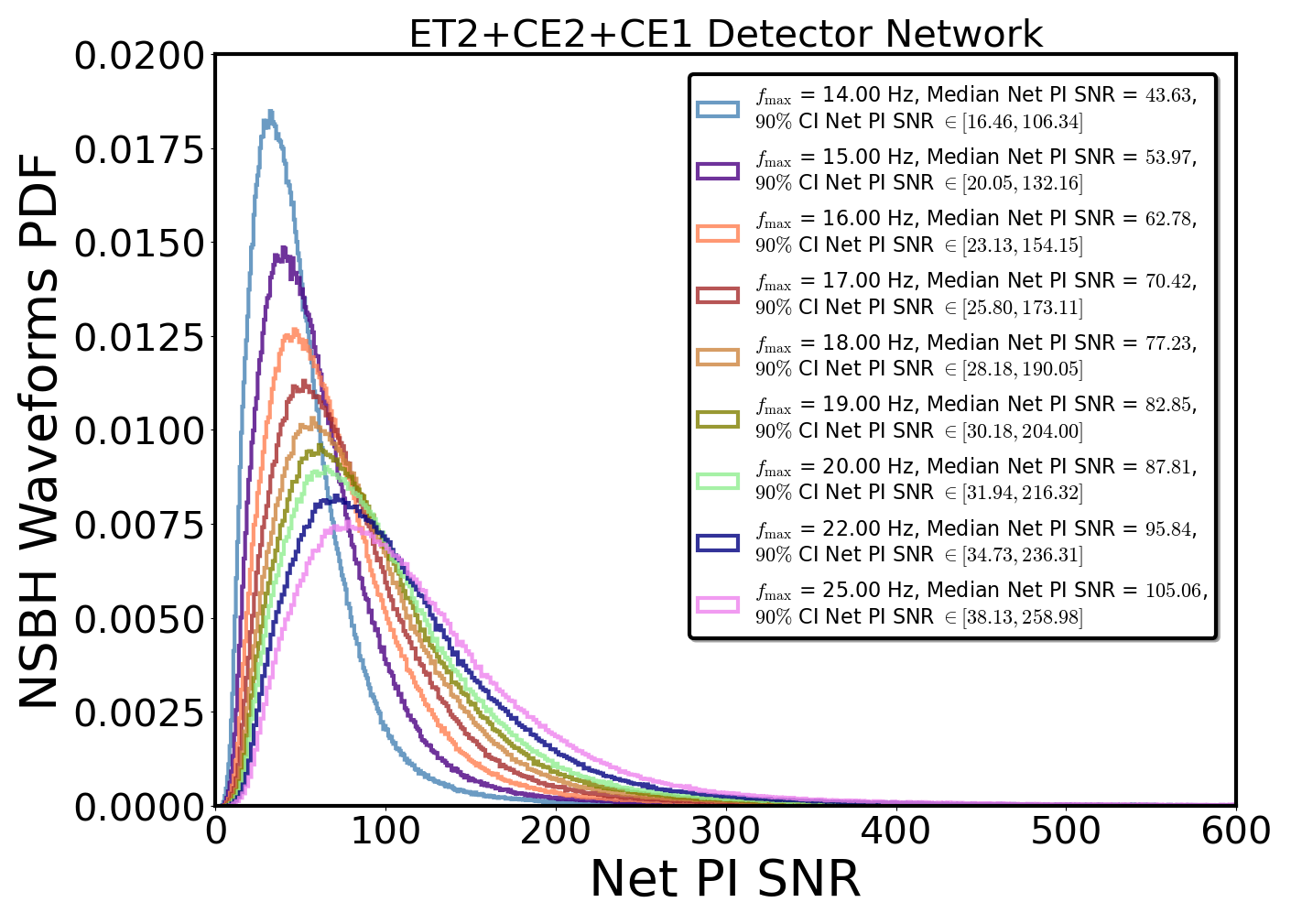}
    \label{fig:nsbh_etvg_ceh_cel_pisnr}}\\
    \caption{\label{fig:PI_snr_examples_for_det_networks} Network PI-SNR distributions for BNS (top panels) and NSBH injections (bottom panels) embedded in the corresponding detector-network strain data. Each histogram is color-coded by the annotated maximum instantaneous frequency $f_{\mathrm{max}}$. For each distribution, we report the median network PI SNR together with the corresponding $90\%$ central interval, enabling a direct comparison of the characteristic inspiral loudness and its spread across the different cases.}
\end{figure*}

For the foreground datasets, the relevant physical loudness scale is provided by the incoherent network partial-inspiral SNR, rather than by any single-detector PI SNR alone. For each detector, the PI SNR is evaluated from the inspiral waveform over the frequency interval from $12\,\mathrm{Hz}$ to the dataset-specific $f_{\max}$, thereby characterizing the cumulative noise-weighted signal content up to that inspiral stage. The associated network PI SNR is then obtained by combining the detector-specific values in quadrature, following Eq.~(\ref{eq:net_snr}), and thus characterizes the inspiral loudness across the detector network. As in the single-detector analysis of Ref. \cite{papigkiotis2026gw}, this quantity should be distinguished from an OTW-specific PI SNR, which instead provides a complementary local characterization based solely on the signal content within the corresponding observational window. 
The ordered sequence of $f_{\mathrm{max}}$ values therefore probes different stages of the early inspiral. Lower-frequency cutoffs correspond to earlier pre-merger signal portions, 
for which less noise-weighted signal content has accumulated, and the signal detection task is more challenging. As $f_{\mathrm{max}}$ increases, progressively more inspiral signal power contributes to the PI SNR, and the corresponding network PI-SNR distributions shift toward higher values.
In this way, the adopted $f_{\mathrm{max}}$ sequence enables the evaluation of the proposed network-based framework across a broad range of early-warning conditions, spanning low-, intermediate-, and high-network-PI-SNR regimes. 
For example, in Fig.~\ref{fig:PI_snr_examples_for_det_networks} top and bottom panels, we present the network PI SNR distributions for BNS and NSBH injections in the ET2+CE1 and ET2+CE1+CE2 configurations, together with their medians and central $90\%$ intervals. For completeness, 
the corresponding network PI SNR distributions for the remaining two- and three-detector network configurations are provided in Ref.~\cite{falconmaterial}.

In all cases, the choice of $f_{\max}$ also determines the pre-merger time offset $\Delta t \equiv t_c - t_{\max}$ for each injected waveform. Across detectors, the resulting $\Delta t$ distributions are effectively identical, since inter-site arrival-time differences are only a few to tens of milliseconds and have a negligible effect on the corresponding pre-merger time offsets. 
Consistent with the signal's chirp evolution in the detector's band, increasing $f_{\max}$ moves $t_{\max}$ closer to the time of coalescence, thereby reducing the available lead time for rapid alert generation (see, e.g., Table~III and Fig.~6 of Ref.~\cite{papigkiotis2026gw} for the $\Delta t$ characteristics associated with each $f_{\max}$ dataset, including the corresponding histogram distributions for the employed BNS and NSBH CBC populations).

Finally, constructing the network-level foreground and background sets yields balanced datasets for binary classification. These datasets form the basis of the supervised-learning GW detection task. For the foreground category, this procedure preserves the physical coincidence structure expected from a coherent GW signal, while remaining directly comparable to the single-detector benchmark of Ref. \cite{papigkiotis2026gw}. Relative to the single-detector framework, the key difference is that each supervised example now consists of synchronized, detector-specific windows across the network rather than a single-detector strain segment. 

Furthermore, 
the estimation of the remaining time to coalescence, $\Delta t$ (pre-merger time offset), provides a complementary objective within the early-warning detection framework. In an online setting, low-latency classification can operate alongside rapid localization and source-characterization pipelines, 
which can provide preliminary source-parameter estimates and sky localization information following trigger generation \cite{abbott2019low,chaudhary2024low,dax2025real}. 
Such source-parameter information could serve as input to a complementary regression model for estimating the residual time to merger. Such an estimate, when combined with accurate sky maps, would provide an additional operationally useful alert quantity by translating an early-warning trigger into an expected merger timescale, thereby supporting the scheduling and prioritization of EM follow-up observations.


\subsection{From coincident observational time windows to network-based feature vectors}

For each detector network comprising $K$ interferometers, indexed by $k=1,\ldots, K$, we represent coincident foreground segments by the collection of per-detector OTWs. For a given $f_{\max}$ setting denoted by $i$, we construct the network-level foreground dataset, sample-wise across injections, as
\begin{align}
D_{\mathrm{net},i} \equiv \bigl[\,D_{1,i},\,D_{2,i},\,\ldots,\,D_{K,i}\,\bigr],
\end{align}
where $D_{k,i}$ denotes the foreground OTWs from detector $k$ constructed with the same $f_{\max}$-based segmentation and preprocessing choices.
Applying the same procedure to noise-only segments yields the matched network-level background dataset,
\begin{align}
D'_{\mathrm{net},i} \equiv \bigl[\,D'_{1,i},\,D'_{2,i},\,\ldots,\,D'_{K,i}\,\bigr],
\end{align}
where $D'_{k, i}$ denotes the corresponding background OTWs after identical preprocessing and the same $f_{\max}$ cutoff. 
In each case, for every detector $k$, we generated $10^{6}$ foreground OTWs 
in $D_{i,k}$ and $10^{6}$ background counterparts in $D^{\prime}_{i,k}$, yielding balanced per-detector time series collections before concatenation across the network.

\begin{figure*}[!htb]
\centering
\begin{tikzpicture}[
  font=\small,
  node distance=8mm and 12mm
]
\usetikzlibrary{arrows.meta,positioning,shapes.geometric,fit}

\tikzset{
  proc/.style={
    draw, rounded corners, align=center,
    minimum width=43mm, minimum height=9mm,
    fill=blue!6
  },
  dataset/.style={
    draw, very thick, rounded corners, align=center,
    minimum width=53mm, minimum height=11mm,
    fill=yellow!10
  },
  merge/.style={
    draw, diamond, aspect=2, align=center,
    inner sep=1pt, fill=orange!10
  },
  note/.style={draw=none, align=left, font=\scriptsize},
  arrow/.style={-Latex, thick}
}

\node[proc] (source) {Choose CBC source\\ $s\in\{\mathrm{BNS},\,\mathrm{NSBH}\}$};

\node[proc, below=of source] (fmax) {Select $f_{\max}$ setting\\ (index $i$)};

\node[note, right=3mm of fmax, anchor=west] (irange) {$\begin{aligned}
\text{BNS: }& i=1,\ldots,11\\
\text{NSBH: }& i=1,\ldots,9
\end{aligned}$};

\node[proc, below left=14mm and 20mm of fmax] (genF)
{Generate $10^6$ coincident \\ foreground datasets};

\node[proc, below=of genF] (prepF)
{For each detector $k$: \\ whitening + bandpass filtering\\ $\longrightarrow$ extract $40\,\mathrm{s}$ OTWs\\ with upper cutoff $f_{\max}$};

\node[dataset, below=of prepF] (Dnet)
{Final network foreground\\ OTWs dataset $D^{(s)}_{\mathrm{net},i}$};

\node[proc, below right=14mm and 20mm of fmax] (genB)
{Generate $10^6$ coincident \\ background datasets};

\node[proc, below=of genB] (prepB)
{For each detector $k$:\\ Apply whitening and identical \\ bandpass filtering\\ $\longrightarrow$ extract $40\,\mathrm{s}$ OTWs\\ with upper cutoff $f_{\max}$};

\node[dataset, below=of prepB] (Dnetp)
{Final network background\\ OTWs dataset $D^{(s)\prime}_{\mathrm{net},i}$};

\node[merge, below=40mm of fmax] (m) {Concatenate};

\node[dataset, below=of m] (Xnet)
{Composite balanced timeseries\\ dataset 
$X^{(s)}_{\mathrm{net},i}=
[\,D^{(s)}_{\mathrm{net},i},\,D^{(s)\prime}_{\mathrm{net},i}\,]$};

\node[proc, below=of Xnet] (task)
{Appropriate for binary classification\\ or further feature extraction};

\draw[arrow] (source) -- (fmax);
\draw[arrow] (fmax) -- (genF);
\draw[arrow] (fmax) -- (genB);

\draw[arrow] (genF) -- (prepF);
\draw[arrow] (prepF) -- (Dnet);

\draw[arrow] (genB) -- (prepB);
\draw[arrow] (prepB) -- (Dnetp);

\draw[arrow, shorten >=2pt, shorten <=2pt] (Dnet.east) -- (m.west);
\draw[arrow, shorten >=2pt, shorten <=2pt] (Dnetp.west) -- (m.east);

\draw[arrow] (m) -- (Xnet);
\draw[arrow] (Xnet) -- (task);


\end{tikzpicture}
\caption{\label{fig:OTW_dataset_flow_network}
Schematic workflow for constructing the balanced multi-detector time-series datasets $X^{(s)}_{\mathrm{net}, i}$ for each CBC class $s$ and inspiral cutoff $f_{\max}$. For a chosen detector network, we first generate $10^{6}$ coincident $60\,\mathrm{s}$ foreground realizations and $10^{6}$ noise-only background ones. Each detector stream is then whitened and band-pass filtered identically, after which $40\,\mathrm{s}$ OTWs are extracted with an upper frequency cutoff set by $f_{\max}$. The associated foreground OTWs end at $t_{\max}$, the instant at which the injected waveform reaches the selected $f_{\max}$. The resulting network-level OTW collections, $D^{(s)}_{\mathrm{net},i}$ and $D^{(s)\prime}_{\mathrm{net},i}$, are concatenated to form the composite dataset $X^{(s)}_{\mathrm{net},i}$ used for subsequent analysis.}
\end{figure*}
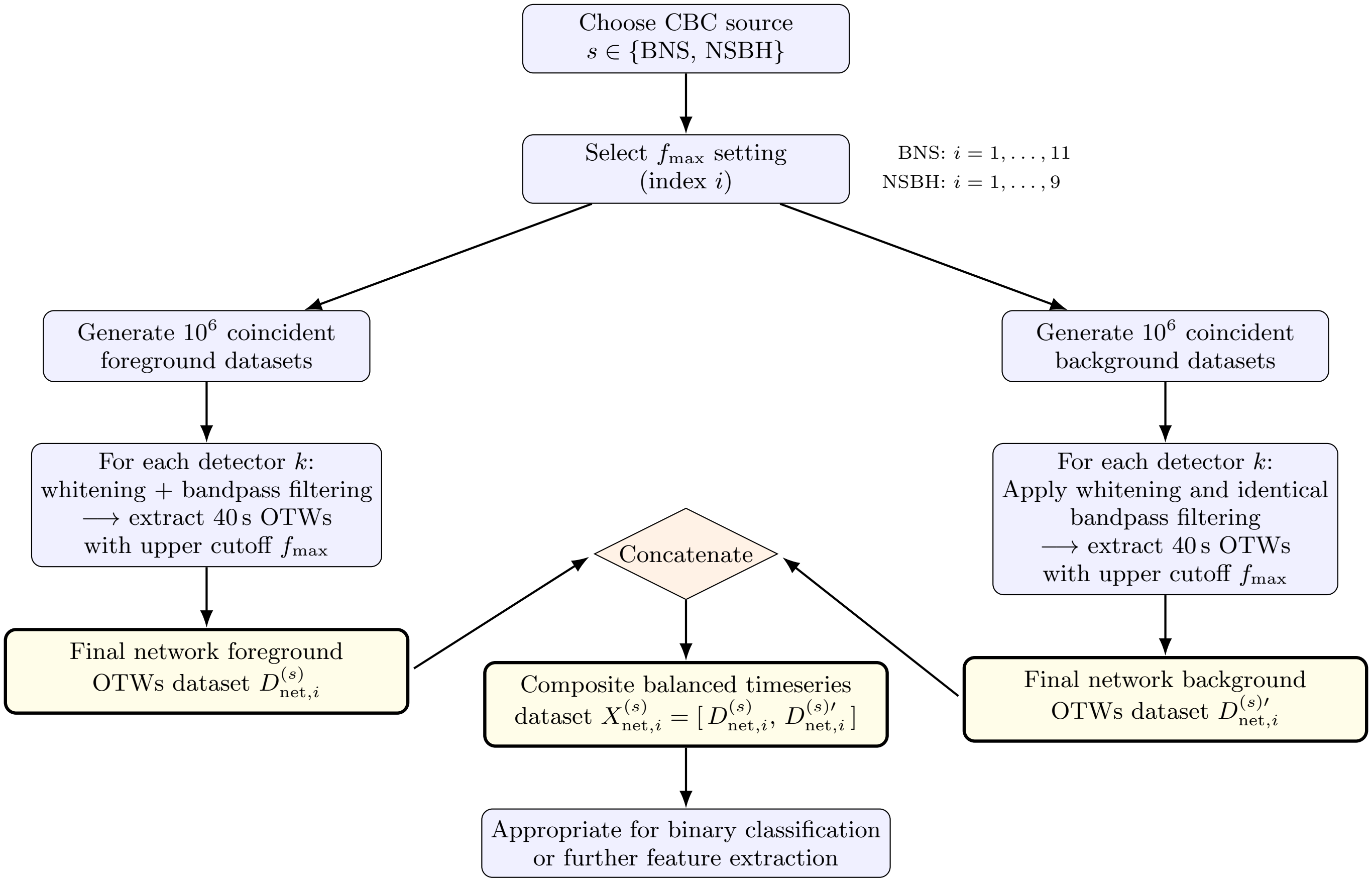

Building on this framework, for each CBC class $s\in\{\mathrm{BNS},\mathrm{NSBH}\}$, we construct the composite dataset
\begin{align}
X^{(s)}_{\mathrm{net},i} \equiv \bigl[\,D^{(s)}_{\mathrm{net},i},\,D^{(s)\prime}_{\mathrm{net},i}\,\bigr],
\end{align}
which defines the baseline for the binary classification problem, corresponding to signal-plus-noise versus noise-only time series data, for each network time-series dataset 
considered \cite{cuoco2020enhancing,benedetto2023ai,zhao2023dawning,cuoco2025applications}. A schematic overview of the data-construction procedure is provided in Fig. \ref{fig:OTW_dataset_flow_network}. More specifically, it summarizes, for each detector, the generation of foreground and background segments, the whitening and band-pass filtering steps, the OTW extraction, and the final construction of the composite network dataset $X^{(s)}_{\mathrm{net},i}$.

From a data-analysis perspective, detector strain one-dimensional time series data encode informative structure through their statistical properties, temporal correlations, and frequency-domain content, all of which can be leveraged in a binary-classification setting. To map the associated coincident foreground and background OTWs to a representation suitable for supervised learning, we follow the same detector-level feature-extraction strategy adopted in Ref. \cite{papigkiotis2026gw}. More specifically, each detector-specific OTW is transformed into a fixed-length feature vector using the Time Series Feature Extraction Library (TSFEL) \cite{barandas2020tsfel}, which computes a set of statistical, temporal, and spectral descriptors from the conditioned strain data. Notably, TSFEL provides a deterministic mapping from each OTW to a fixed-dimensional feature vector with 156 components. In our investigation, we retain the complete TSFEL feature set rather than a preselected subset. A systematic assessment of feature selection and dimensionality reduction is left for future work. In this way, this representation transfers the analysis from filtered strain time series to a common feature space that is directly comparable across detectors and analysis settings.

For detector \(k\), let \(\phi_k\) denote the corresponding feature map from the one-dimensional OTW to its feature representation. Then, for each CBC class \(s\in\{\mathrm{BNS},\mathrm{NSBH}\}\) and each \(f_{\max}\) setting indexed by \(i\), the foreground and background detector-level feature datasets are defined as
\begin{align}
\mathbb{X}^{(s)}_{k,i} &= \phi_k\!\left(D^{(s)}_{k,i}\right)\in\mathbb{R}^{N_{\mathrm{fg}}\times d_k},\\
\mathbb{X}^{(s)\prime}_{k,i} &= \phi_k\!\left(D^{(s)\prime}_{k,i}\right)\in\mathbb{R}^{N_{\mathrm{bg}}\times d_k},
\end{align}
where \(d_k\) is the feature dimension associated with detector \(k\), while \(N_{\mathrm{fg}}=N_{\mathrm{bg}}=\mathcal{N}=10^6\) denotes the numbers of foreground and background samples in each class. By construction, the feature names and ordering within each detector block are fixed and identical for foreground and background datasets, ensuring direct compatibility between the two classes.

The network-level feature representation is then constructed by concatenating the detector-specific feature blocks sample-wise across the network. Accordingly, for each source class $s$ and inspiral stage $i$, we form the network-level foreground and background feature matrices by employing column-wise concatenation as,
\begin{align}
\mathbb{X}^{(s)}_{\mathrm{net},i}
&=
\Bigl[\,
\mathbb{X}^{(s)}_{1,i}\;\;
\mathbb{X}^{(s)}_{2,i}\;\;
\cdots\;\;
\mathbb{X}^{(s)}_{K,i}
\,\Bigr]
\in\mathbb{R}^{\mathcal{N}\times d_{\mathrm{net}}},
\\
\mathbb{X}^{(s)\prime}_{\mathrm{net},i}
&=
\Bigl[\,
\mathbb{X}^{(s)\prime}_{1,i}\;\;
\mathbb{X}^{(s)\prime}_{2,i}\;\;
\cdots\;\;
\mathbb{X}^{(s)\prime}_{K,i}
\,\Bigr]
\in\mathbb{R}^{\mathcal{N}\times d_{\mathrm{net}}},
\end{align}
where
\begin{align}
\label{det_network_feat_dimension}
d_{\mathrm{net}}=\sum_{k=1}^{K} d_k
\end{align}
is the total feature dimension of the associated detector network. In this representation, each row of \(\mathbb{X}^{(s)}_{\mathrm{net}, i}\) or \(\mathbb{X}^{(s)\prime}_{\mathrm{net}, i}\) corresponds to a synchronized network feature representation, with per-detector feature parameters retained in a fixed order.

\begin{figure*}[!htb]
\centering
\begin{tikzpicture}[font=\small, node distance=8mm and 14mm]
\usetikzlibrary{arrows.meta,positioning,fit,calc}
\tikzset{
  head/.style={draw, rounded corners, fill=blue!6, align=center,
               minimum width=150mm, minimum height=8mm},
  proc/.style={draw, rounded corners, fill=blue!4, align=center,
               minimum width=56mm, minimum height=10mm},
  mat/.style={draw, very thick, rounded corners, fill=yellow!10, align=center,
              minimum width=96mm, minimum height=12mm},
  arrow/.style={-Latex, thick},
  note/.style={draw=none, font=\scriptsize, align=left}
}

\node[head] (H)
{Detector-agnostic feature extraction from balanced network time series datasets};

\node[proc, below=9mm of H] (Xts)
{For CBC source $s$ and $f_{\mathrm{max}}$ setting $i$:\\ Network time series dataset $X^{(s)}_{\mathrm{net},i}$\\
(for a chosen detector-network representation)};

\node[note, right=3mm of Xts, anchor=west] (chnote)
{Each dataset contains foreground \\
and background detector streams,\\ depending on the selected network \\
configuration\\
};

\node[proc, below=11mm of Xts] (phi)
{Apply detector-specific feature maps\\
$\phi_k:\mathrm{OTW}_k\mapsto \mathrm{feature \ vector \ } \mathbf{x}_k \in \mathbb{R}^{d_k}$\\
and concatenate across the network};

\node[note, right=3mm of phi, anchor=west] (fdim)
{Detector-block dimensions satisfy \\ $d_k\in\{156,312,468\} \mapsto \{\mathrm{CE1 \& 2},\mathrm{ET2},\mathrm{ET1}\}$,\\
depending on the detector realization, while\\ the network feature-vector dimension $d_{\mathrm{net}}$ \\ is given in Eq. \ref{det_network_feat_dimension}.};

\draw[arrow] (Xts) -- (phi);

\node[mat, below=11mm of phi] (Xy)
{Feature-space dataset for binary classification\\[-1mm]
\scriptsize stack foreground over background in network feature space:
\\
$\mathbf{X}^{(s)}_{\mathrm{net},i}\in
\mathbb{R}^{(N_{\mathrm{fg}}+N_{\mathrm{bg}})\times d_{\mathrm{net}}}$,\;
$\mathbf{y}^{(s)}_{\mathrm{net},i}=
\begin{bmatrix}
\mathbf{1}_{\mathcal{N}\times1}\\
\mathbf{0}_{\mathcal{N}\times1}
\end{bmatrix}$\\[-1mm] };

\draw[arrow] (phi) -- (Xy);

\node[mat, below=10mm of Xy] (Dfinal)
{Final features dataset for the network of\\ detectors employed:
$\mathcal{D}^{(s)}_{\mathrm{net},i}
=\{(\mathbf{X}^{(s)}_{\mathrm{net},i},\,\mathbf{y}^{(s)}_{\mathrm{net},i})\}$};

\draw[arrow] (Xy) -- (Dfinal);



\end{tikzpicture}
\caption{\label{fig:generic_feature_construction_network}
Detector-agnostic construction of the final feature dataset for binary classification. Starting from $X^{(s)}_{\mathrm{net}, i}$, which contains foreground and background detector streams for a given network configuration, detector-specific OTWs are transformed by the corresponding feature maps $\phi_k$ into feature vectors and concatenated across detectors in the network. The resulting representations are then stacked to form the design matrix $\mathbf{X}^{(s)}_{\mathrm{net}, i}$ in a network-dependent $d_{\mathrm{net}}$-dimensional feature space, together with the associated binary label vector $\mathbf{y}^{(s)}_{\mathrm{net}, i}$, yielding the final supervised dataset $\mathcal{D}^{(s)}_{\mathrm{net}, i}$.}
\end{figure*}
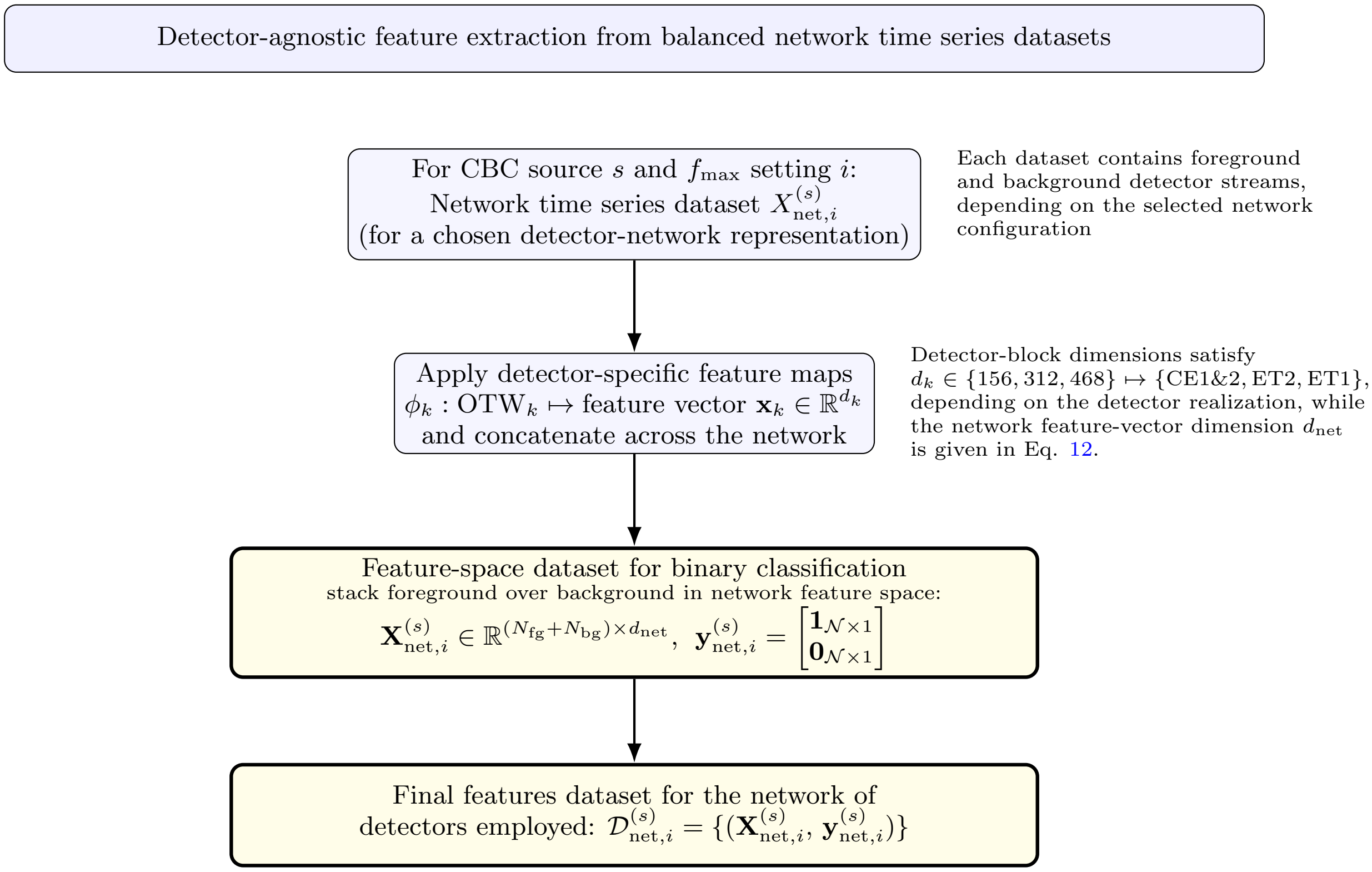

In this framework, the final balanced design matrix is obtained by vertically stacking the foreground and background network feature matrices,
\begin{align}
\mathbf{X}^{(s)}_{\mathrm{net},i}
=
\begin{bmatrix}
\mathbb{X}^{(s)}_{\mathrm{net},i}\\[4pt]
\mathbb{X}^{(s)\prime}_{\mathrm{net},i}
\end{bmatrix}
\in
\mathbb{R}^{(N_{\mathrm{fg}}+N_{\mathrm{bg}})\times d_{\mathrm{net}}},
\end{align}
together with the associated binary label vector
\begin{align}
\mathbf{y}^{(s)}_{\mathrm{net},i}
=
\begin{bmatrix}
\mathbf{1}_{\mathcal{N}\times1}\\[4pt]
\mathbf{0}_{\mathcal{N}\times1}
\end{bmatrix},
\end{align}
where the entries equal to \(\mathbf{1}\) and \(\mathbf{0}\) denote the foreground and background classes, respectively. Therefore, the final supervised-learning dataset for each source class \(s\),  $f_{\mathrm{max}}$ setting, and detector network takes the form
\begin{align}
\mathcal{D}^{(s)}_{\mathrm{net},i}
=
\Bigl\{
\bigl(
\mathbf{X}^{(s)}_{\mathrm{net},i},
\mathbf{y}^{(s)}_{\mathrm{net},i}
\bigr)
\Bigr\}.
\end{align}
Accordingly, the total feature dimensionality of the associated final dataset is the sum of the per-detector feature dimensions. For completeness, Table \ref{tab:network_datasets_definition} summarizes the dataset notation adopted throughout this work for each detector-network configuration, together with the corresponding feature dimensionality\footnote{For the ET1 configuration (a triangular observatory comprising three co-located interferometers), we extract a 156-dimensional TSFEL feature vector per interferometer, yielding a total of 468 features per OTW. For the ET2 configuration, represented by two L-shaped detectors located at distinct sites, we get  312 features in total. In addition, for the CE-like single-detector configurations (CE1 and CE2), each OTW is represented by a 156-dimensional feature vector.}.
\begin{table}
\caption{\label{tab:network_datasets_definition}
Final dataset notation by detector-network configuration, for each source class \(s\in\{\mathrm{BNS},\mathrm{NSBH}\}\) and selected $f_{\max}$ setting indexed by $i$. For the BNS early-warning analysis, we consider eleven datasets (\(i=1,\ldots,11\)), while for the NSBH case, we consider nine (\(i=1,\ldots,9\)). In any case, the dataset is balanced, containing \(\mathcal{N}=10^6\) foreground and background multi-detector realizations. Each dataset's total dimension is obtained by summing the detector-specific feature-block dimensions, with \(d_{\mathrm{ET1}}=468\), \(d_{\mathrm{ET2}}=312\), and \(d_{\mathrm{CE1}}=d_{\mathrm{CE2}}=156\).}
\begin{ruledtabular}
\begin{tabular}{ccc}
{\textbf{Detector}} & \textbf{Final Dataset} & \textbf{Dimension}\\
\textbf{Network} & \textbf{for case} $(i,s)$ &  \textbf{$d_{\mathrm{net}}$}\\
\hline
ET1+CE1 & \(\mathcal{D}^{(s)}_{i,\mathrm{ET1+CE1}}\) & \(624\) \\
ET1+CE2 & \(\mathcal{D}^{(s)}_{i,\mathrm{ET1+CE2}}\) & \(624\) \\
ET2+CE1 & \(\mathcal{D}^{(s)}_{i,\mathrm{ET2+CE1}}\) & \(468\) \\
ET2+CE2 & \(\mathcal{D}^{(s)}_{i,\mathrm{ET2+CE2}}\) & \(468\) \\
CE1+CE2 & \(\mathcal{D}^{(s)}_{i,\mathrm{CE1+CE2}}\) & \(312\) \\
ET1+CE1+CE2 & \(\mathcal{D}^{(s)}_{i,\mathrm{ET1+CE1+CE2}}\) & \(780\) \\
ET2+CE1+CE2 & \(\mathcal{D}^{(s)}_{i,\mathrm{ET2+CE1+CE2}}\) & \(624\)
\end{tabular}
\end{ruledtabular}
\end{table}
Finally, Fig. \ref{fig:generic_feature_construction_network} illustrates the mapping from time series OTWs to feature-space representations and the associated final dataset definition. In this representation, the datasets are organized as feature matrices accompanied by their corresponding label vectors, making them directly suitable for supervised binary classification with standard machine-learning models, such as feed-forward ANNs.

\section{\label{sec:gwfalconII_framework}\texttt{GW-FALCON II:} Extended DL framework}

For supervised learning, the mapping from coincident multi-detector time-series windows to fixed-length network feature vectors makes it natural to adopt fully connected ANN models, since much of the temporal structure is encoded in the feature representation. In this setting, the feature-extraction stage compresses each coincident OTW into a structured representation containing statistical, temporal, and spectral information from all detectors in the selected network configuration. As a result, the proposed feature-based representation allows us to avoid training more complex architectures directly on strain time series, as commonly done in many end-to-end DL approaches for GW detection \cite{cuoco2020enhancing,benedetto2023ai,zhao2023dawning,cuoco2025applications}.

In what follows, we first describe the ANN-based models trained on the datasets summarized in Table~\ref{tab:network_datasets_definition} for binary classification. Then, using the trained models, we discuss an evaluation procedure on continuous data streams and the conversion of their outputs into a ranking statistic suitable for low-latency alert generation. Finally, we outline a complementary regression extension that can be coupled to the classification framework to estimate, for each adopted $f_{\max}$ cutoff, the corresponding residual time to coalescence using rapidly inferred source properties available at trigger time. At this point, such CBC source properties are assumed to be provided by external rapid source-characterization pipelines rather than inferred within the present analysis \cite{abbott2019low,chaudhary2024low,dax2025real}. In this direction, we deploy an ANN-based regression model to provide cutoff-specific estimates of the residual time to coalescence. When combined with accurate, low-latency sky localization, such predictions can enhance early-warning alert products by linking a trigger to an estimated time to coalescence, thereby aiding the scheduling of EM follow-up campaigns.

\subsection{\label{sec:ANN_classifiers}Network-based early-warning ANN classification}

For each detector-network configuration, source class \(s\in\{\mathrm{BNS},\mathrm{NSBH}\}\), and inspiral frequency cutoff $f_{\mathrm{max}}$ (indexed by $i$), we trained a separate binary ANN classifier using data samples from the corresponding dataset \(\mathcal{D}^{(s)}_{\mathrm{net},i}\) presented in Table \ref{tab:network_datasets_definition}. The purpose of each model is to discriminate coincident GW signal-plus-noise OTWs from noise-only background ones in the network-level feature space. The network input feature vector \(\mathbf{x}\in\mathbb{R}^{d_{\mathrm{net}}}\), constructed from the employed detectors, is mapped by a feed-forward ANN $\hat{\mathcal{F}}_{\theta}(\mathbf{x})$ to a two-class probability output,  where \(\theta\) denotes the trainable parameters of the model. In this setting, the class assignment is obtained by applying a decision threshold of $0.5$ to the predicted foreground probability.

For each case, the trainable parameters $\theta$ are estimated by minimizing the cross-entropy loss function \cite{bishop2006pattern,goodfellow2016deep}. This gradient-descent-based optimization process yields the parameter vector $\theta^\star$, which defines the trained classifier used in the subsequent evaluation. However, the central objective is not merely to minimize the training loss, but to obtain a classifier that generalizes to previously unseen samples drawn from the same underlying distribution, thereby maintaining reliable discrimination between foreground and background without overfitting \cite{bishop2006pattern,prince2023understanding}. In this framework, generalization refers to robust performance within the validated domain of the training distribution, rather than to arbitrary extrapolation beyond it.

Across the detector-network configurations and the datasets $(s,i)$ considered, we trained a dedicated ANN classifier for each case. More specifically, we employed the same ANN architecture throughout, while optimizing the model parameters and tuning training hyperparameters (e.g., learning rate, batch size, and number of epochs) separately for each dataset. In the following, we summarize the datasets and train-test splits used for training and evaluating the proposed classifiers. For each dataset $\mathcal{D}^{(s)}_{i,\mathrm{net}}$, we constructed an $80:20$ train-test split: $1.6\times10^{6}$ samples were used for training, consisting of $8\times10^{5}$ foreground and $8\times10^{5}$ background samples, while the remaining $4\times10^{5}$ samples were reserved for testing, consisting of $2\times10^{5}$ foreground and $2\times10^{5}$ background samples, respectively. Finally, we fixed the random seed so that, across all $(s, i)$ cases, feature representations derived from the same injected coincident foreground realizations were assigned consistently to the corresponding split.


For the DL model\footnote{For the ANN architecture development, we used the \href{https://pytorch.org/}{PyTorch} Library \cite{paszke2019pytorch}.}, we adopted the same ANN architecture proposed in Ref. \cite{papigkiotis2026gw} as a baseline for training and evaluation across all datasets considered. More specifically, this model takes as input a feature vector of dimensionality $d_{\mathrm{net}}$, followed by six hidden layers with $100$, $75$, $50$, $25$, $15$, and $10$ neurons, and a final two-unit output layer. In each hidden layer, we have used the GeLU activation function to introduce nonlinearity \cite{hendrycks2023gaussian}. Furthermore, to mitigate overfitting, dropout regularization \cite{srivastava2014dropout} is applied after the first three hidden layers with rates of $30\%$, $20\%$, and $10$\%, respectively. Finally, at the output layer, we used the softmax activation \cite{goodfellow2016deep} to produce probabilities for the foreground and background classes.

Before training, the feature vectors are standardized component-wise using the mean and standard deviation estimated from the corresponding training dataset. Furthermore, the mean and standard deviation obtained from the training set are subsequently used to standardize the corresponding test dataset. This step ensures that all parameters contribute on a comparable scale, preventing those with larger numerical ranges from dominating the learning dynamics. It also improves the conditioning of the optimization problem, typically leading to faster convergence and more stable model performance. Given the nonconvex nature of the training objective admitting many stationary points (local minima and saddle points) \cite{goodfellow2016deep,prince2023understanding,lecun2015deep}, we optimized the network parameters using the Adamax variant of Adam during backpropagation \cite{kingma2015adam}. We initialized $\theta$ with Xavier uniform initialization to promote well-scaled activations and stable gradients at the start of training \cite{pmlr-v9-glorot10a}. The resulting optimized parameter vector $\theta^{\star}$ defines the trained model. Overall, we trained 140 network-based classification models spanning all BNS and NSBH early-warning cases examined in this work. In Appendix \ref{app:ew_ann_training_properties}, we present the corresponding training hyperparameters, namely the batch size, learning rate, and number of epochs, for each DL model.

Finally, we evaluate the performance and generalization behavior of all ANN classifiers on the corresponding training and test sets using standard classification evaluation measures. More specifically, we report accuracy, precision, recall (detection efficiency), specificity, the F1-score, the Matthews correlation coefficient (MCC), the false-alarm probability (FAP), and the false-discovery rate (FDR) \cite{bishop2006pattern,goodfellow2016deep,lecun2015deep,prince2023understanding}. These quantities are computed from the confusion-matrix entries---true positives (TP), true negatives (TN), false positives (FP), and false negatives (FN)---and jointly summarize the ability of each model to separate signal-plus-noise examples from noise-only background. For completeness, explicit definitions of all metrics employed in this work are provided in Appendix B of Ref. \cite{papigkiotis2026gw}. Since a well-generalizing model typically performs slightly worse on held-out test data than on the training set, we report the full collection of evaluation measures on both the training and test sets for each ANN model. This enables consistent comparisons across datasets and detector-network configurations. In future work, as a natural extension of this framework, we plan to augment the aggregate performance metrics reported here with feature-level interpretability analyses that quantify the contribution of individual inputs to the ANN predictions, following an approach similar to that presented in Ref. \cite{papigkiotis2025assessing}.

\subsection{\label{sec:ranking_far_fap_defs} Ranking Statistic, False-Alarm Rate, and False-Alarm Probability}



Beyond the classification measures used to evaluate the trained models, it is also important to characterize the responses of the proposed early-warning ANN classifiers (EW-ANNs) to individual coincident OTWs and to assess how the models perform when deployed on continuous, simulated detector strain streams containing injected BNS and NSBH signals. The latter analysis provides a proof-of-concept test of the triggering behavior under simulated multi-detector streaming conditions. It also illustrates the models' response to signals embedded in extended stretches of noise, while emulating key elements of low-latency early-warning operation.

Building on this discussion, the associated EW-ANN output is most useful when treated not only as a binary decision, but also as the basis for a ranking statistic that characterizes the strength of the model's signal-like response to the corresponding network-level input. In this setting, the ranking statistic is constructed directly from the model's output  \cite{koloniari2025new,cuoco2025applications,cuoco2020enhancing,trovato2024neural}. 
Given a network feature vector $\mathbf{x}\in\mathbb{R}^{d_{\mathrm{net}}}$, the trained EW-ANN $\hat{\mathcal{F}}_{\theta^\star}(\mathbf{x})$ returns a foreground class probability $p$. Following Ref.~\cite{koloniari2025new}, we map this probability to the ranking statistic, 
\begin{align}
\label{eq:ranking_statistic_network}
\mathcal{R}_s
=
-\log_{10}\!\left(1-p+10^{-16}\right).
\end{align}
This transformation stretches the high-confidence regime, so that predictions with $p\simeq 1$ are more clearly separated in $\mathcal{R}_s$, while the additive constant $10^{-16}$ ensures numerical stability as $p\rightarrow 1$. Since the transformation is monotonic in $p$,
it preserves the ordering of the corresponding
predictions. Accordingly, larger values of $\mathcal{R}_s$ indicate more signal-like coincident realizations, whereas values close to zero correspond to low-confidence outputs that are more consistent with background-like responses (or merit additional investigation to assess their origin).

Furthermore, the interpretation of $\mathcal{R}_s$ is particularly well-suited to the present multi-detector framework. Since each EW-ANN  operates on network-level feature vectors constructed from coincident detector data, the resulting ranking statistic aggregates information from all participating GW observatories into a single scalar score. In this sense, $\mathcal{R}_s$ operates as a network-level detection statistic: it is sensitive not only to the strength of the detector-specific responses encoded in the feature blocks, but also to their mutual consistency across detectors in feature space.

To emulate low-latency operation, it is important to quantify not only how early and how reliably the EW-ANNs identify true GW signals, but also how often they produce spurious triggers on noise-only background data. It is therefore natural to complement the classification measures used to assess model performance and generalization ability with a time-based measure of false positives. In direct analogy with standard matched-filter GW searches, we quantify the statistical significance of EW-ANN triggers using the false-alarm rate (FAR) \cite{messick2017analysis,nitz2018rapid,cannon2021gstlal,usman2016pycbc,davies2020extending,nitz2022dfinstad,kumar2024optimized}. Accordingly, for a chosen threshold on the ranking statistic $\mathcal{R}_s$, the cumulative FAR for each deployed ANN model is
\begin{align}
\mathrm{FAR}(\geq\mathcal{R}_s^{\ast}) = \frac{N_{\mathrm{FP}}(\geq\mathcal{R}_s^{\ast})}{T_{\mathrm{obs}}},
\end{align}
where $N_{\mathrm{FP}}(\geq\mathcal{R}_s^{\ast})$ counts the number of false-positive (noise-only) network-level triggers, each associated with a set of coincident OTWs, with $\mathcal{R}_s$ equal to or exceeding the threshold $\mathcal{R}_s^{\ast}$, and $T_{\mathrm{obs}}$ is the total effective background observation time over which the analysis is performed. 
In this form, the FAR quantifies the rate of spurious coincident triggers produced by each $(s, i)$ detector-network classifier.

In addition, for each test dataset, we consider the false-alarm probability (FAP) associated with a given ranking-statistic threshold. It is estimated as the fraction of noise-only network samples or triggers whose ranking statistic equals or exceeds $\mathcal{R}_s^{\ast}$,
\begin{align}
\label{eq:network_fap_definition}
\mathrm{FAP}(\geq\mathcal{R}_s^{\ast})=\frac{N_{\mathrm{FP}}(\geq\mathcal{R}_s^{\ast})}
{N_{\mathrm{bg}}},
\end{align}
where $N_{\mathrm{bg}}$ denotes the total number of background-only network samples in the corresponding test dataset. For each EW-ANN model and detector-network configuration considered, we use $N_{\mathrm{bg}}=2\times10^{5}$ background samples, each comprising a set of coincident, non-overlapping OTWs of duration $\Delta t_{\mathrm{OTW}}=40\,\mathrm{s}$. The corresponding effective background observation time is therefore $T_{\mathrm{obs}}= N_{\mathrm{bg}}\Delta t_{\mathrm{OTW}} \simeq 8\times10^{6}\,\mathrm{s}$, or approximately $92.6\,\mathrm{days}$. Combining the definitions of FAR and FAP yields
\begin{align}
\label{eq:network_fap_far_relation}
\mathrm{FAP}(\geq\mathcal{R}_s^{\ast})
=
\Delta t_{\mathrm{OTW}}\,
\mathrm{FAR}(\geq\mathcal{R}_s^{\ast}).
\end{align}
The FAR and FAP therefore provide complementary normalizations of the same background counts. For the adopted $40\,\mathrm{s}$ network OTWs, a per-network-sample requirement of
$\mathrm{FAP}\leq1\%$ corresponds to $\mathrm{FAR}\leq21.6\,\mathrm{day}^{-1}$, whereas restricting the FAR to $1\,\mathrm{day}^{-1}$ corresponds to $\mathrm{FAP}\leq0.046\%$. Thus, for the independent-window background calibration considered here, the latter FAR requirement represents a more stringent false-alarm operating point.

In each case, for the adopted effective background observation time, the smallest nonzero empirical FAR that can be resolved corresponds to a single above-threshold background sample, yielding $1 /T_{\mathrm{obs}}\simeq 1.08\times10^{-2}\,\mathrm{day}^{-1}$. Similarly, the minimum nonzero empirical FAP is $1/N_{\mathrm{bg}}=5\times10^{-6}$. These limits reflect the finite size of the available background dataset. Consequently, the absence of background samples above a given ranking-statistic threshold does not imply a vanishing underlying false-alarm rate; rather, it indicates that no false-positive responses were observed in the analyzed background dataset.


In this framework, it is often advantageous to impose a persistence criterion by requiring multiple consecutive evaluations of the ranking statistic to exceed a threshold before issuing an early-warning alert. This criterion is well motivated in multi-detector streaming analyses, since successive observational windows overlap strongly and the corresponding EW-ANN outputs are temporally correlated. A sustained sequence of above-threshold $\mathcal{R}_s$ values is therefore more informative than an isolated threshold crossing, and it provides a practical way to suppress spurious transient activations while preserving sensitivity to coherent inspiral signals. Accordingly, one may require not a single high value of $\mathcal{R}_s$, but a sequence of consecutive above-threshold activations from at least one EW-ANN model. As an indicative choice, one could demand that the same EW-ANN returns a ranking statistic $\mathcal{R}_s>1$ (equivalently $p>0.9$) for a specified number of successive analysis windows before promoting the GW candidate to an early-warning alert. However, such a persistence criterion inevitably increases the waiting time and reduces the recorded remaining time to coalescence. Therefore, in practice, it must be tuned to balance the goal of very early warnings against the need to control the false-alarm rate. The FAR and FAP estimated from non-overlapping background network samples characterize individual network-classifier responses, rather than the false-alert rate associated with the persistence criterion applied to overlapping windows. The latter requires a separate evaluation on background-only streams using the same sliding-window configuration and persistence criterion. 
Representative FAR curves obtained from non-overlapping background network samples are presented in Appendix~\ref{app:independent_window_far}, while the calibration required for persistence-based triggering in overlapping detector streams is discussed in Sec.~\ref{sec:streaming_bg_calibration}.

\subsection{\label{sec:time_inference_ann}Residual time-to-merger inference}

Viewed operationally, the ranking-statistic construction provides the interface between the classification stage and alert generation. Once a candidate satisfies the adopted significance threshold and persistence requirements, the alert product can be augmented with information delivered by external low-latency inference pipelines, such as a sky-localization estimate and preliminary source-parameter summaries available shortly after triggering \cite{abbott2019low,chaudhary2024low,dax2025real}. 
In parallel, this setting also motivates a complementary regression task: using detector-frame source-parameter information, one can estimate the residual time to coalescence for inspiral stages associated with specific waveform frequency cutoffs, thereby assigning an approximate merger timescale to each early-warning dataset.

Motivated by the operational considerations outlined above, we implemented a proof-of-concept regression extension that estimates the residual time to coalescence, $\Delta t = t_c - t_{\max}$, for inspiral stages defined by specific waveform frequency cutoffs, using detector-frame source information that could in practice be available from a rapid parameter-estimation task. In this setting, the regression input is the detector-frame chirp mass, $\mathcal{M}_{c,\mathrm{det}}=(1+z)\mathcal{M}_c$, and the associated target is $\Delta t$. At this point, we denote this auxiliary model as the early-warning time-to-merger model EW-TM.

For each CBC class $s\in\{\mathrm{BNS},\mathrm{NSBH}\}$ and each frequency cutoff $f_{\max}$, we constructed the corresponding regression dataset by pairing the injected detector-frame chirp masses $\mathcal{M}_{c,\mathrm{det}}$ with their associated $\Delta t$ values. In a network of ground-based GW observatories, the detector-dependent $t_{\max}$ values differ only by inter-site light-travel delays, which are at the millisecond level. These offsets are negligible compared to the $\mathcal{O}(10$--$10^2)\,\mathrm{s}$ pre-merger timescales spanned by the early-warning foreground datasets. We therefore treat $\Delta t$ as effectively common across the network for a given injection. Additional characteristics of the $\Delta t$ distributions as a function of $f_{\max}$ are summarized in Table III and Fig. 6 of Ref. \cite{papigkiotis2026gw}.

Although $\Delta t$ can, in principle, be approximated as a smooth function of $\mathcal{M}_{c,\mathrm{det}}$ and fitted with low-order polynomials over a restricted domain, such parametric fits impose a prescribed functional form and a chosen truncation order. These choices can limit the ability to capture subtle curvature and higher-order behavior across the full range of detector-frame chirp masses and inspiral cutoffs considered here, and they often require manual tuning of the polynomial degree to avoid underfitting or overfitting. Therefore, for each $(s, i)$ case, we adopt an EW-TM model in the form of a fully connected feed-forward ANN model, which provides a flexible representation of the mapping $\Delta t(\mathcal{M}_{c,\mathrm{det}})$, without committing to a specific basis expansion. The EW-TM architecture consisted of a fully connected input layer followed by five hidden layers with $50$, $40$, $30$, $20$, and $10$ neurons, respectively, each using the GeLU activation function. The output layer was one-dimensional, corresponding to the single regression target $\Delta t$. In all cases, to restrict predictions to the physically admissible interval covered by the associated targets, we applied a bounded output activation by rescaling a sigmoid to the observed target range,
\begin{align}
\label{eq:modified_sigmoid_reg}
\tilde{\sigma}(\mathbf{x})
=
{t}_{\min}
+
\bigl({t}_{\max}-{t}_{\min}\bigr)\odot
\sigma(\mathbf{x}),
\end{align}
where $\mathbf{x}$ denotes the pre-activation output of the final linear layer, $\sigma(\mathbf{x})$ is the standard sigmoid activation function applied element-wise, and ${t}_{\min}$ and ${t}_{\max}$ denote the minimum and maximum $\Delta t$ values in the associated dataset. In the single-target case considered here, Eq.~(\ref{eq:modified_sigmoid_reg}) reduces to a scalar rescaling of the sigmoid to the interval $[t_{\min},t_{\max}]$.

As in the classification stage, we standardized the regression inputs using the mean and standard deviation estimated from the corresponding training set, with the same parameters applied to the associated test set. We initialized the EW-TM model weights with Xavier \cite{pmlr-v9-glorot10a} uniform initialization and optimized the mean-squared-error objective with the Adamax optimizer \cite{prince2023understanding,goodfellow2016deep,kingma2015adam}. Each EW-TM model was trained for $400$ epochs using an $80{:}20$ train-test partition. For all models, we used a batch size of $512$ and a learning rate of $10^{-3}$ for the first $200$ epochs, followed by $5\times 10^{-4}$ for the remaining $200$ epochs. In total, we trained 11 EW-TM models for the BNS case and 9 for the NSBH case, with one ANN model trained for each $f_{\max}$ dataset (i.e., one model per $(s, i)$ configuration).

Across the regression models examined, we evaluate the predictive performance using a standard set of regression metrics computed on the corresponding training and test sets (see, e.g., the Refs. \cite{bishop2006pattern,prince2023understanding,papigkiotis2025universal,papigkiotis2023universal} for detailed reviews). The reported measures include the mean absolute error (MAE), maximum residual error (MRE), mean-squared error (MSE), maximum relative deviation ($d_{\max}$), mean absolute percentage error (MAPE), explained variance $\mathrm{Exp Var}$, and the coefficient of determination ($R^{2}$). In all cases, a modest degradation in test-set performance relative to the training set is expected for models with good generalization behavior, provided that the train-test gap remains small.

\begin{figure}[!t]
\centering
\begin{adjustbox}{max width=0.85\linewidth,center}
\begin{tikzpicture}[
    >=Latex,
    node distance=9mm and 9mm,
    every node/.style={font=\footnotesize},
    stage/.style={
        draw,
        rounded corners=2.5pt,
        line width=0.85pt,
        text width=2.2cm, 
        minimum height=0.95cm,
        align=center,
        fill=blue!3
    },
    model/.style={
        draw,
        rounded corners=2.5pt,
        line width=0.85pt,
        text width=3.2cm,
        minimum height=0.95cm,
        align=center,
        fill=orange!12
    },
    aux/.style={
        draw,
        rounded corners=2.5pt,
        line width=0.85pt,
        text width=3.2cm,
        minimum height=0.95cm,
        align=center,
        fill=green!8
    },
    decision/.style={
        draw,
        diamond,
        aspect=2.0,
        inner sep=1pt,
        line width=1.25pt,
        text width=1.95cm,
        align=center,
        fill=yellow!15
    },
    result/.style={
        draw,
        rounded corners=2.5pt,
        line width=0.85pt,
        text width=3.95cm,
        minimum height=0.95cm,
        align=center,
        fill=gray!6
    },
    arrow/.style={->, line width=0.95pt}
]

\node[stage] (input)
{Coincident multi-detector\\ OTWs of specific duration};

\node[stage, right=of input] (features)
{Detector-specific feature extraction\\ and network-level concatenation};

\node[stage, right=of features] (standardize)
{Feature standardization\\ as a preprocessing step};

\node[model, below=11mm of standardize] (classifier)
{EW-ANN classifier:\\ foreground / background};

\node[decision, below=11mm of classifier] (fgcheck)
{Foreground-like\\ output?};

\node[aux, below=11mm of fgcheck] (ranking)
{Ranking statistic\\ $\mathcal{R}_s$ estimation};

\node[decision, below=11mm of ranking] (trigger)
{Persistent \\ EW trigger?};

\node[result, left=11mm of fgcheck] (continueA)
{Background-like sample:\\ continue streaming analysis};

\node[result, left=11mm of trigger] (continueB)
{No alert issued:\\ continue streaming analysis};

\node[aux, below=11mm of trigger] (far)
{Assign FAR/FAP of \\ the GW candidate};

\node[model, below=11mm of far] (rapid)
{EW-TM ANN model:\\ estimation of $\Delta t$ at \\ $f_{\mathrm{max}}$ if $\mathcal{M}_{c,\mathrm{det}}$ is\\ provided};

\draw[arrow] (input) -- (features);
\draw[arrow] (features) -- (standardize);
\draw[arrow] (standardize) -- (classifier);

\draw[arrow] (classifier) -- (fgcheck);
\draw[arrow] (fgcheck) -- node[right,font=\scriptsize] {Yes} (ranking);
\draw[arrow] (ranking) -- (trigger);

\draw[arrow] (fgcheck) -- node[above,font=\scriptsize] {No} (continueA);
\draw[arrow] (trigger) -- node[above,font=\scriptsize] {No} (continueB);

\draw[arrow] (trigger) -- node[right,font=\scriptsize] {Yes} (far);
\draw[arrow] (far) -- (rapid);

\end{tikzpicture}
\end{adjustbox}
\caption{\label{fig:network_falcon_II_flowchart}
Schematic of the enhanced multi-detector \texttt{GW-FALCON II} workflow for low-latency operation. Coincident observational time windows are mapped to network-level features and evaluated by the EW-ANN classifier. Foreground-like outputs are converted into the ranking statistic $\mathcal{R}_s$ and tested against a persistence requirement. Confident candidates are assigned a false-alarm rate. When preliminary source-parameter information is available, the EW-TM ANN can also estimate the residual time to coalescence, $\Delta t$, for the inspiral stage defined by the corresponding waveform frequency cutoff.}
\end{figure}
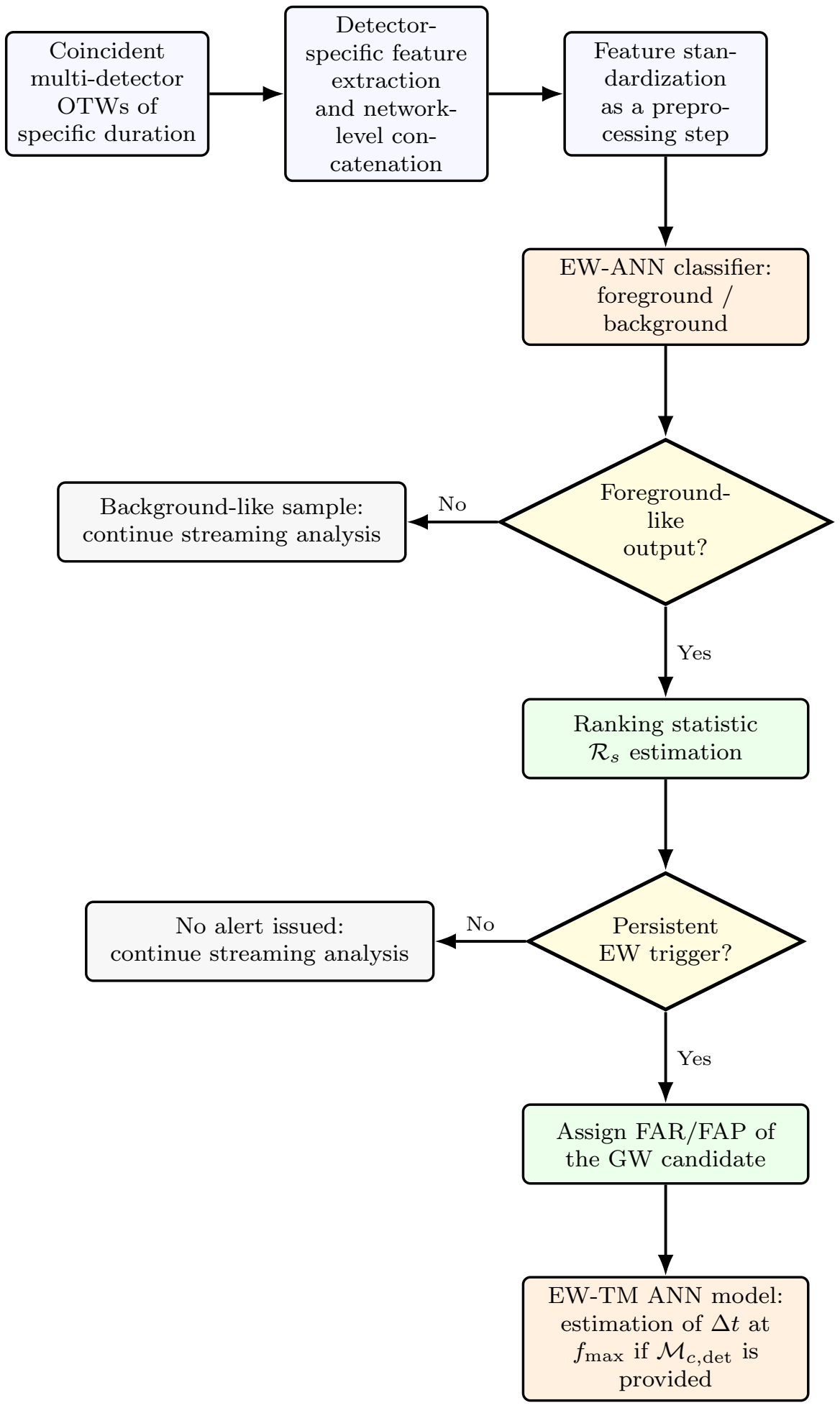

Finally, Fig. \ref{fig:network_falcon_II_flowchart} summarizes the \texttt{GW-FALCON II} workflow developed in this work. The pipeline begins with coincident, detector-specific strain OTWs, which are converted into fixed-length feature vectors using TSFEL \cite{barandas2020tsfel} and then assembled into a network-level representation. After standardization, the resulting detector-network feature representation is passed to the associated EW-ANN model to distinguish foreground from background samples. In each case, the classifier's output is then mapped to the ranking statistic $\mathcal{R}_s$, which serves as the trigger quantity in data stream sliding-window analyses and can be supplemented by a persistence requirement to suppress isolated noise fluctuations. Once a trigger candidate satisfies the adopted $\mathcal{R}_s$-based persistence threshold, an early-warning alert can be issued and augmented with products delivered by supplementary low-latency inference pipelines, such as rapid sky localization and preliminary source-parameter summaries.  
In addition, with preliminary source-parameter information available at trigger time or shortly thereafter, the EW-TM ANN can provide an estimate of the residual time to coalescence $\Delta t$. In the present implementation, the EW-TM input is the detector-frame chirp mass $\mathcal{M}_{c,\mathrm{det}}$, and the mapping is calibrated for inspiral stages defined by the adopted waveform frequency cutoffs.

\section{\label{sec:results_discussion}Results and Discussion}

In this section, we evaluate the performance of the enhanced GW-\texttt{FALCON} early-warning pipeline using data from networks of two and three next-generation detectors. In particular, we assess the ANN models developed for early-warning alerts (EW-ANN models) for BNS and NSBH systems. Based on the $(i,s)$ datasets summarized in Table \ref{tab:network_datasets_definition}, we train a separate ANN model for each dataset of interest. For the pattern-recognition task, we employ the feed-forward network architecture described in Sec. \ref{sec:ANN_classifiers}. In each case, the corresponding training and test subsets are drawn from the same underlying data distribution, ensuring a consistent assessment of model performance and generalization. In addition, using the foreground datasets, we develop separate ANN models to estimate the relative time to merger (EW-TM ANNs), as described in Sec. \ref{sec:time_inference_ann}. The performance measures reported below are interpreted within the controlled injection framework defined in the previous section. This common setup enables a consistent comparison of the EW-ANN models across detector-network configurations, CBC source classes, and $f_{\max}$-dependent inspiral stages. The resulting metrics therefore characterize the behavior of the proposed network-based methodology under the adopted source-parameter distributions, Gaussian-noise assumptions, and multimessenger-motivated distance ranges.

We first present the detection characteristics of the resulting ANN configurations for BNS and NSBH early-warning alerts on the datasets introduced in the previous sections. The relative-time-to-merger models complement the detection stage by estimating the time remaining until merger for each $f_{\mathrm{max}}$ cutoff considered, thereby providing an additional quantification of the early-warning capability of the proposed framework. We then turn to more realistic scenarios by applying the proposed approach to independent strain data containing simulated BNS and NSBH mergers. This second part provides a practical validation of the method, allowing us to assess model performance under more realistic conditions and to determine when the classifier would issue triggers suitable for low-latency alerts.

\subsection{Performance of network EW-ANNs for BNS inspirals}

\subsubsection{Global classification performance}

We first assess the overall classification performance of the proposed EW-ANNs across all BNS early-warning datasets and detector-network configurations considered. For each dataset, a dedicated ANN classifier was trained and evaluated on both the training and test subsets using the full set of evaluation measures reported in Sec. \ref {sec:ANN_classifiers}. 
In Appendix \ref{app:eval_Meas_class}, Table \ref{tab:detector_dataset_metrics_BNS} provides a complete summary of the performance of the associated EW-ANNs on the training and test partitions for each dataset and detector-network configuration considered. In all cases, a decision threshold of $p=0.5$ is applied to the ANN-predicted foreground probability.

Across the examined two- and three-detector network configurations, the ANN models achieve consistently high classification performance. For the ET-CE two-detector configurations, the training and test overall accuracies typically lie between about $98\%$ and $99.1\%$, with the lowest values appearing in the earliest datasets. The corresponding precision and specificity values are generally above $99\%$, while the recall values fall in the range $96.4\%$--$98.6\%$. Furthermore, the MCC values range from $95.6\%$ to $98.4\%$, indicating strong overall discrimination between GW signal-plus-noise and noise-only samples. 
Detection performance improves further for the CE1+CE2 network. In this case, both training- and test-set accuracies range from about $98.4\%$ in the earliest dataset to above $99.2\%$ for the later ones. The precision and specificity values approach $99.8\%$, while the recall lies in the range $97.2\%$-$98.7\%$, and the MCC reaches values above $98\%$ for the later models. This improvement is consistent with the lower noise PSDs of the CE detectors, whose higher sensitivity leads to larger PI SNR values for the same injected signals and, consequently, to more informative feature representations across the network.

As expected, the ET+CE+CE three-detector configurations considered here yield the highest overall detection performance for the EW-ANN models. In these cases, the training and test accuracies exceed $99\%$ across all datasets and reach values close to $99.7\%$ for the later models. The precision remains close to $99.9\%$, while the recall lies in the range $98.4\%$-$99.5\%$, with the highest values obtained for the later datasets. The specificity remains above $99.6\%$, while the MCC ranges from about $98.9\%$ to $99.5\%$. This systematic improvement over the two-detector networks is consistent with the additional coincident information available in a three-detector network, which provides a more informative set of synchronized features and enhances cross-detector consistency. This, in turn, improves the rejection of noise fluctuations and the identification of high-confidence early-warning GW triggers.

The recall values reported in Table \ref{tab:detector_dataset_metrics_BNS} directly quantify the detection efficiency for the GW signal-plus-noise class. The consistently high recall across all network and dataset configurations indicates that the EW-ANN models recover most injected inspiral signals, even at early in-band stages corresponding to the lowest $f_{\mathrm{max}}$ values. The high precision values further indicate that foreground predictions are only rarely associated with noise fluctuations. The F1-score, which balances precision and recall, remains high across all cases and closely tracks the overall accuracy, indicating that the models maintain a good balance between correctly identifying signal-plus-noise samples and suppressing false-positive triggers. Conversely, the specificity values of the EW-ANNs quantify the true-negative rate for the noise-only class. The high specificity across all ANN configurations indicates that noise-only samples are misclassified as containing a signal at a low rate, consistent with the correspondingly low FAP and FDR values. For the ET+CE-based two-detector configurations, the reported FAP and FDR on the test set remain below the $1\%$ level. More specifically, the FAP and FDR values lie in the ranges $0.28\%$-$0.82\%$ and $0.28\%$-$0.86\%$, respectively. In addition, for the CE1+CE2 network, these values are further reduced for most models, ranging from about $0.5\%$ in the earliest dataset to below $0.2\%$ for the best-performing later models. In the ET+CE+CE cases investigated, the FAP and FDR are further suppressed. More specifically, across the training and test partitions, both the FAP and FDR values lie in the range $0.04\%$-$0.34\%$. For the later datasets, these values are reduced to the level of $0.1\%$, reaching $0.04\%$-$0.12\%$ for the best-performing models. Overall, this behavior indicates that increasing the number of detectors improves the robustness of the ANN models against noise-induced early-warning triggers.

In all cases, the training and test evaluation measures remain closely aligned, with differences of only a few tenths of a percent for most quantities. This small train-test gap indicates that the EW-ANN models generalize well to unseen data and show no evidence of significant overfitting. Moreover, the consistently low FAP and FDR values across both the training and test sets further support the stability of the classifiers, indicating that the achieved false-positive performance is not specific to the training data and is maintained on independent test samples. Taken together, these results indicate that the trained ANN models achieve strong and consistent generalization performance across the considered data sets.

\subsubsection{Detected and missed BNS signals}

Within each detector-network configuration, a clear overall trend is observed across the datasets indexed by $i = 1, \ldots, 11$. From $\mathcal{D}_{\mathrm{net},1}$ to $\mathcal{D}_{\mathrm{net},11}$, the training and test accuracies, together with the other evaluation metrics, generally improve. This behavior is consistent with the increase in network PI SNR as $f_{\mathrm{max}}$ grows: at higher frequency cutoffs, the fixed-duration OTWs sample progressively later and generally louder portions of the inspiral, providing more distinctive signal-related feature representations. As a result, the corresponding EW-ANNs exhibit improved discrimination between foreground and background samples, although early detection remains the primary challenge. Notably, unlike in the single-detector ET cases investigated in Ref. \cite{papigkiotis2026gw}, the performance degradation previously observed for datasets $\mathcal{D}_{2}$ and $\mathcal{D}_{8}$, corresponding to  $f_{\mathrm{max}} = 15 \, \mathrm{Hz}$ and $f_{\mathrm{max}} = 22 \,\mathrm{Hz}$, respectively, is largely mitigated in the ET+CE network results. Some ET-containing network configurations still exhibit mild nonmonotonic behavior, but the corresponding reduction in performance is much smaller than in the single-detector case. This behavior indicates that the CE contribution mitigates the impact of the increased ET noise in the relevant frequency ranges, thereby preserving high classification performance across the datasets considered.

\begin{figure*}[!thb]
    \centering
    \subfloat[BNS detections per EW-ANN model]{%
    \includegraphics[width=0.5\textwidth]{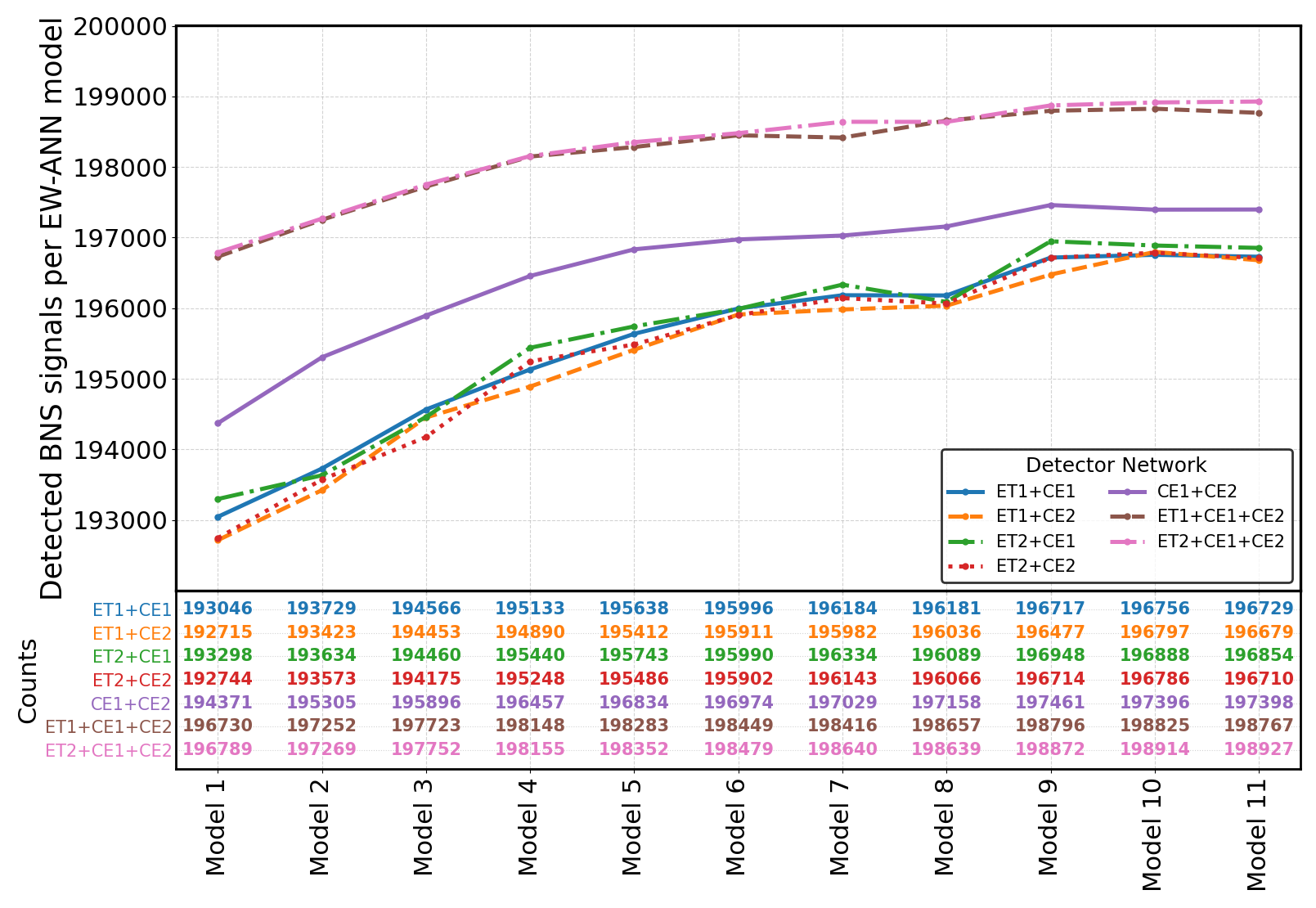}
    \label{fig:BNS_ANN_detections}}
    \subfloat[EW-ANNs BNS cumulative detections]{%
    \includegraphics[width=0.5\textwidth]{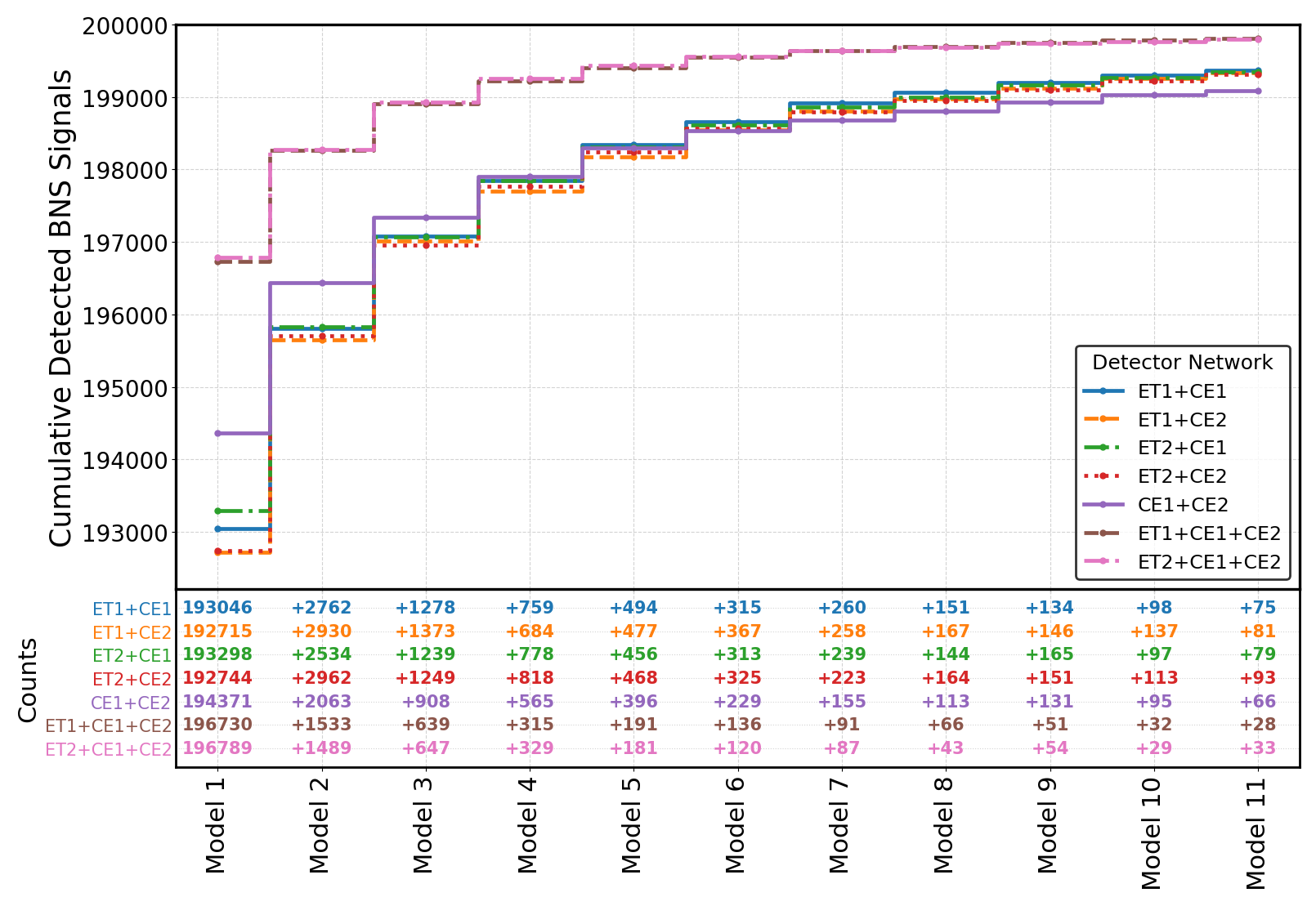}
    \label{fig:BNS_ANN_cumul_detections}}\\
    \subfloat[ET2 + CE1 Network: BNS EW-ANNs cumulative recovered and missed signals]{%
    \includegraphics[width=0.5\textwidth]{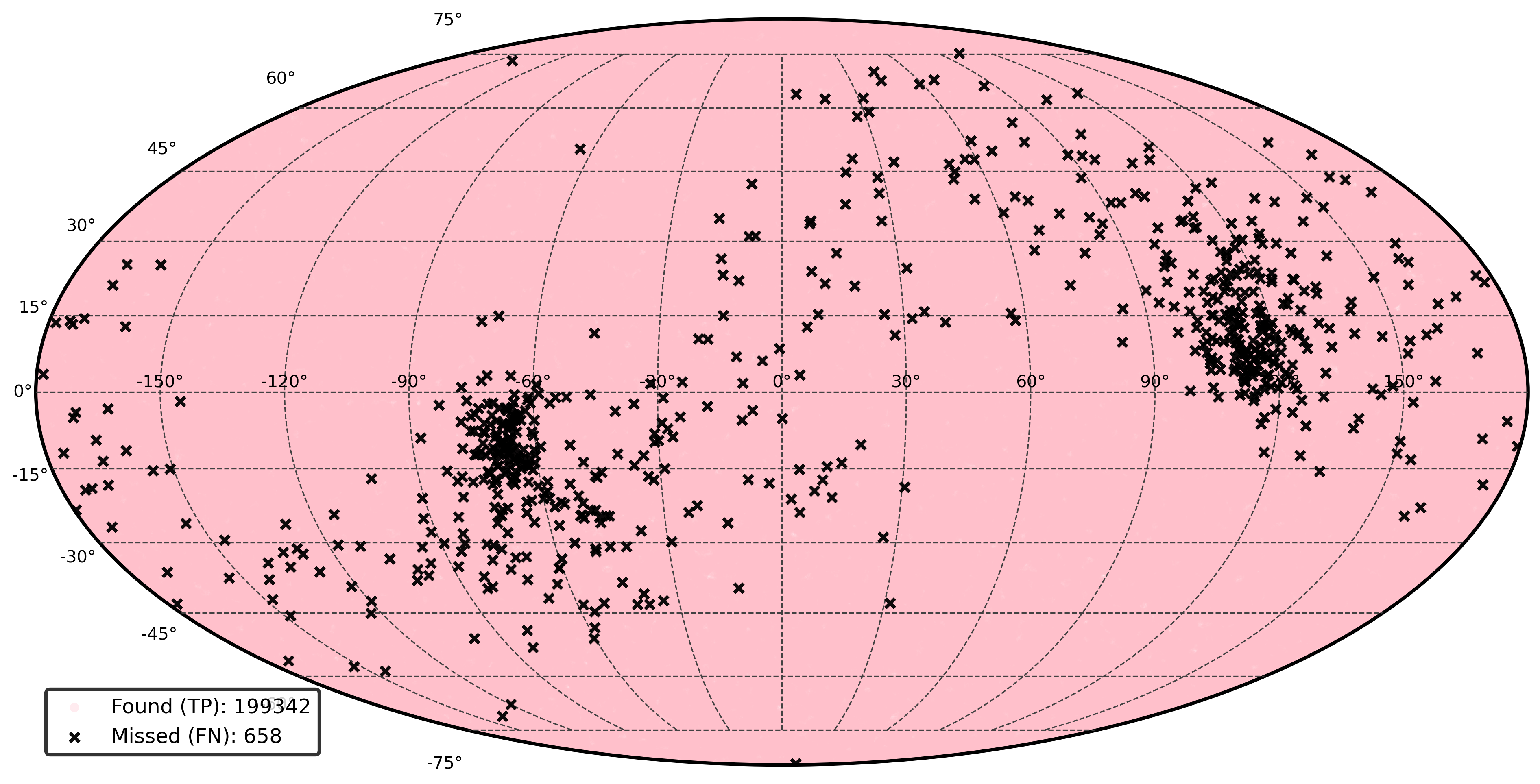}
    \label{fig:BNS_ET_plus_CE_overlay}}
    \subfloat[ET2 + CE1 + CE2 Network: BNS EW-ANNs cumulative recovered and missed signals]{%
    \includegraphics[width=0.5\textwidth]{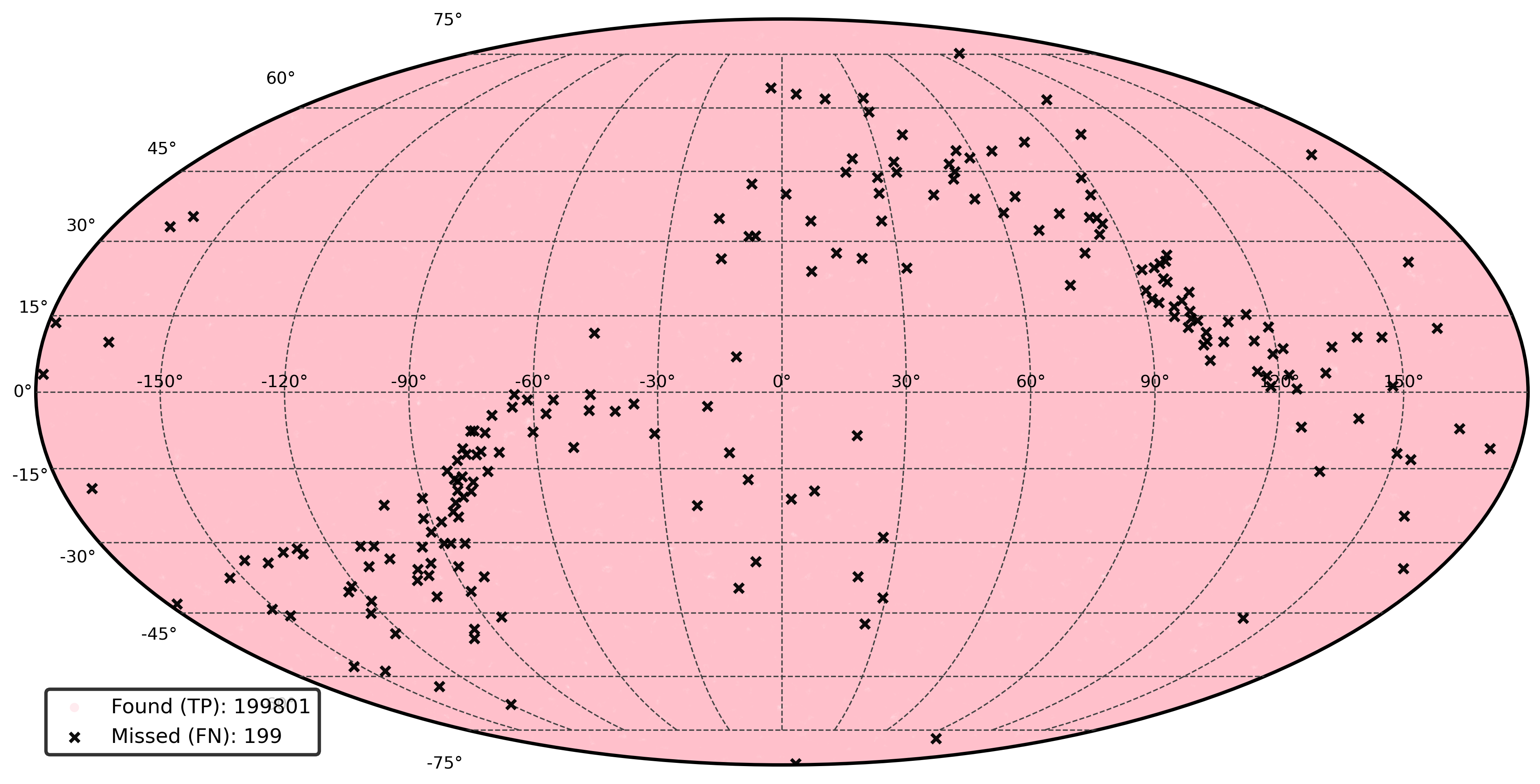}
    \label{fig:BNS_ET_plus_CE_plus_CE_overlay}}
    
    \caption{\label{fig:BNS_some_found_missed_plots} Detection performance of the network-based BNS EW-ANN models. Top left panel: number of correctly identified BNS injections in the test sets for each EW-ANN model and detector-network configuration. Top right panel: cumulative number of recovered BNS injections across the OTW sequence, where an injection is counted as recovered at a given OTW if it has been identified either by the corresponding EW-ANN model or by any preceding model associated with a lower $f_{\mathrm{max}}$. Bottom panels: representative sky distributions of the cumulative recovered true positives and missed injections, i.e., false negatives, for the selected detector-network configurations. Together, these panels illustrate both the increase in cumulative recovery as the frequency content grows and the sky-dependent concentration of missed events.}
    
\end{figure*}

In Fig. \ref{fig:BNS_some_found_missed_plots} (top left panel), we present the associated number of test-set BNS injections that were successfully identified by each network-based EW-ANN. These detection counts, as well as the cumulative results discussed below, remain unchanged under the additional $\mathrm{FAP}\leq1\%$ requirement, since all BNS network EW-ANN models already satisfy this criterion at $p=0.5$, as reported in Table~\ref{tab:detector_dataset_metrics_BNS} of Appendix~\ref{app:eval_Meas_class}. For the ET+CE two-detector configurations, the number of correctly classified injections generally increases with EW model index, and remains systematically higher than in the corresponding single-detector ET case. Small local variations are nevertheless visible. In particular, a mild decrease occurs around \(\mathcal{D}_{\mathrm{net},8}\) for the ET1+CE1, ET2+CE1, and ET2+CE2 configurations, while ET1+CE2 remains nearly monotonic up to the last model. Additional small variations are observed in the final datasets for some configurations, but these changes are minor compared with the overall increase across the sequence of EW-ANN models. Furthermore, the EW-ANNs associated with the CE1+CE2 configuration yield higher detection counts than the corresponding ET+CE models and exhibit an almost monotonic increase up to the saturation regime, with only negligible variations among the latest models. Finally, the EW-ANN models associated with the ET+CE+CE three-detector configurations yield the largest detection counts throughout the model sequence and exhibit only a weak dependence on model index. This indicates that a large fraction of the BNS injections is already correctly identified as signal-plus-noise at relatively early inspiral stages. Overall, these results show that incorporating CE detector information in the network feature representation increases the total number of correctly identified GW BNS signals and enhances the sensitivity of the associated EW-ANN models.

Furthermore, Fig. \ref{fig:BNS_some_found_missed_plots} (top right panel) shows the cumulative number of test-set BNS injections identified as one moves from one OTW to the next, corresponding to windows with progressively larger instantaneous maximum frequency. In this cumulative analysis, an injection is counted as identified at a given OTW if it is classified as signal-plus-noise either by the corresponding EW-ANN model or by any preceding model associated with a lower $f_{\mathrm{max}}$. Therefore, as the OTWs extend to progressively higher frequency content, the cumulative count increases through the inclusion of signals that were not identified by the preceding models. The cumulative curves show that a large fraction of the BNS injections in the test sets is correctly identified, with the largest gains occurring in the earlier part of the EW-ANN model sequence and progressively smaller increments at later OTWs. The EW-ANNs associated with the ET+CE+CE configurations achieve the highest cumulative detection counts, while those associated with the CE1+CE2 and ET+CE-based networks follow the same qualitative trend, with cumulative totals smaller by roughly 1000-2000 detections. For completeness, Fig. \ref{fig:BNS_models_found_missed_plots} in Appendix \ref{app:CBC_found_missed_parameter_space} shows, for each detector-network configuration, the cumulative distributions of true positives (TPs) and false negatives (FNs) across the GW parameter space. In addition, to illustrate the dependence on sky position, we present representative sky distributions of the cumulative identified and missed injections for the ET2+CE1 and ET2+CE1+CE2 network configurations, shown in the bottom-left and bottom-right panels, respectively. For the remaining detector-network configurations, the corresponding sky distributions are provided in Ref. \cite{falconmaterial}. 
These distributions indicate that most of the $200000$ injections in the examined test sets are successfully identified, while the injections missed by the cumulative EW-ANN sequence tend to cluster in localized sky regions. This behavior is consistent with geometric projection effects that reduce the network antenna response through its dependence on source sky position, polarization, and binary orientation \cite{li2022exploring,klimenko2011localization,schutz2011networks,li2024detection}.









\subsubsection{Detection efficiency as a function of network PI SNR}

To further assess the performance of the EW-ANNs across the detector-network configurations considered, we examine how the detection efficiency varies with the strength of the incoming BNS signals. More specifically, for each detector network and BNS test dataset, we compute the detection efficiency (recall) of the corresponding ANN model as a function of the mean network PI SNR. Within this framework, the injections in the test set are grouped into narrow network PI SNR bins of width 1. For each bin, we estimate the mean network PI SNR of the injections assigned to that bin, including both true positives and false negatives, and evaluate the detection efficiency as the fraction of those injections correctly identified as belonging to the signal-plus-noise class at the nominal classification threshold
$p\geq0.5$. 

Following Refs.~\cite{papigkiotis2026gw,baltus2021convolutional,baltus2022convolutional,martins2025improving}, we additionally consider a false-alarm-probability requirement of $\mathrm{FAP}\leq1\%$ to characterize the detection efficiency at a common false-alarm operating point. For each foreground prediction, the corresponding FAP is estimated from the background ranking-statistic distribution, as defined in Eq.~\eqref{eq:network_fap_definition}. Under this additional requirement, a BNS injection is counted as detected only when it satisfies both $p\geq0.5$ and $\mathrm{FAP}\leq1\%$. However, the test-set FAP values of all BNS network EW-ANN models are already below $1\%$, as reported in Table~\ref{tab:detector_dataset_metrics_BNS} of Appendix~\ref{app:eval_Meas_class}. Consequently, the additional FAP requirement does not modify the original detection efficiencies for the network configurations considered here.

\begin{figure*}[!thb]
    \centering
    \subfloat[ET2 + CE1 configuration]{%
    \includegraphics[width=0.32\textwidth]{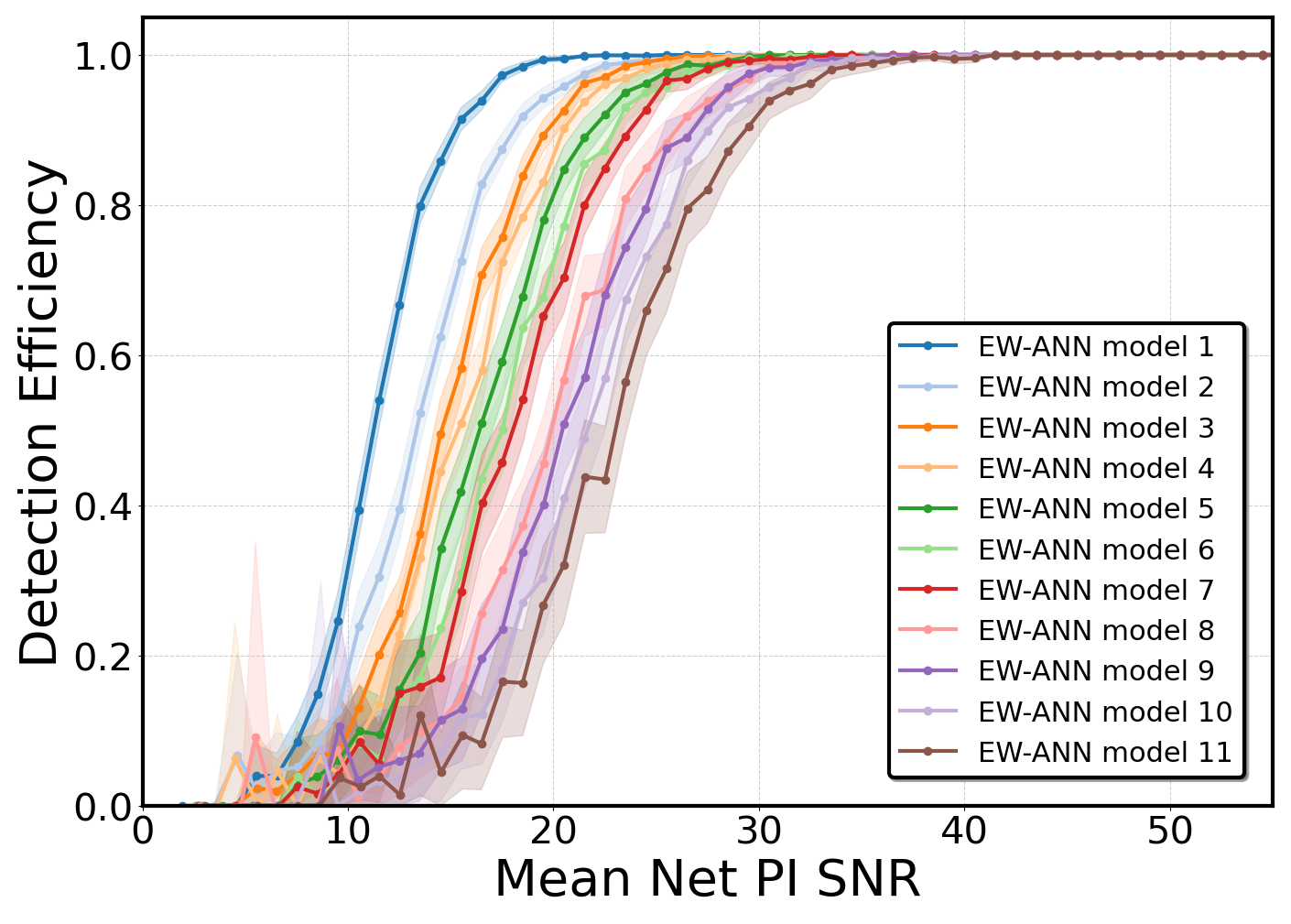}
    \label{fig:ETVG_CEH_BNS_det_efficiency}}
    \subfloat[CE2 + CE1 configuration]{%
    \includegraphics[width=0.32\textwidth]{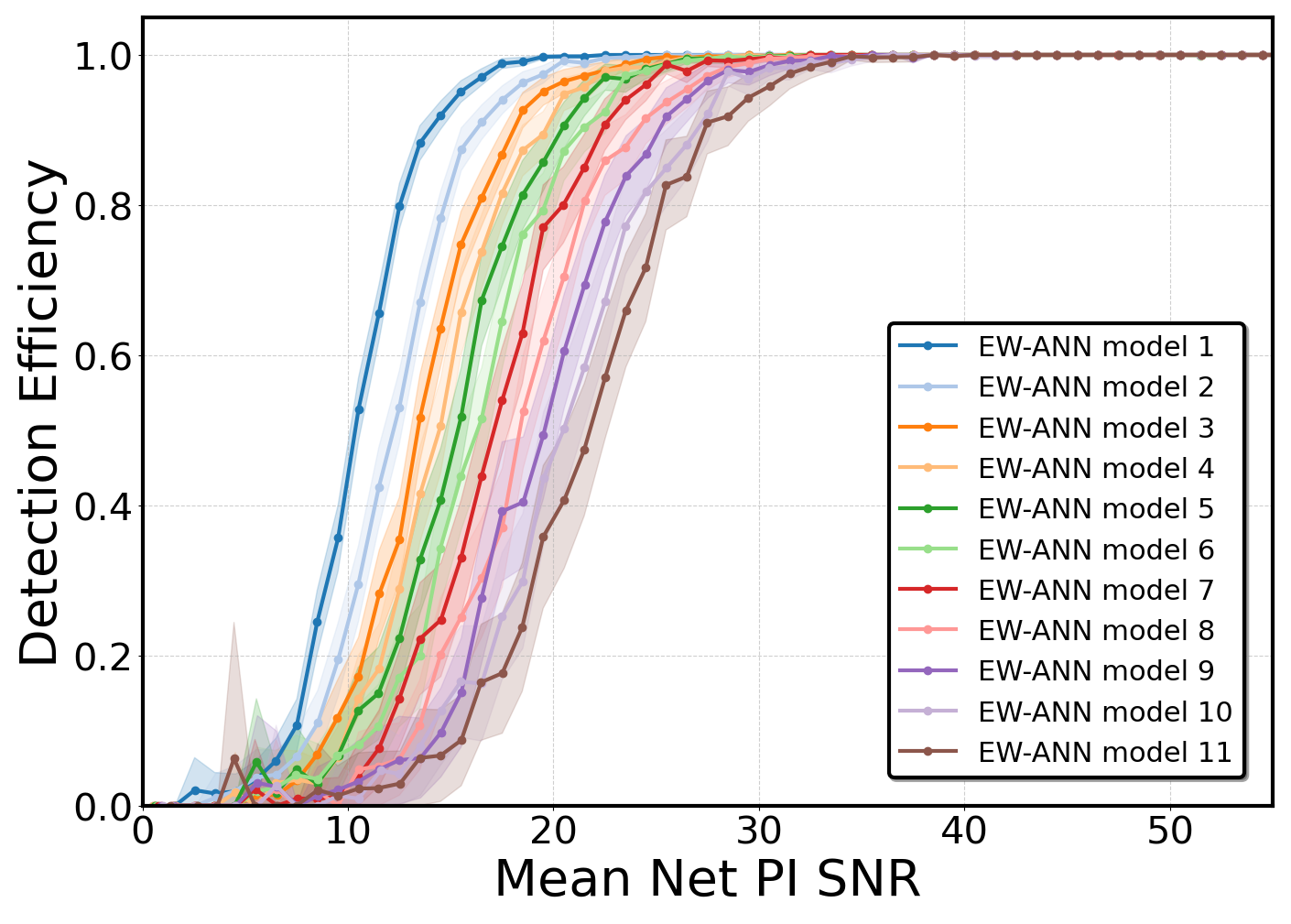}
    \label{fig:CEL_CEH_BNS_det_efficiency}}
    \subfloat[ET2 + CE1 + CE2 configuration]{%
    \includegraphics[width=0.32\textwidth]{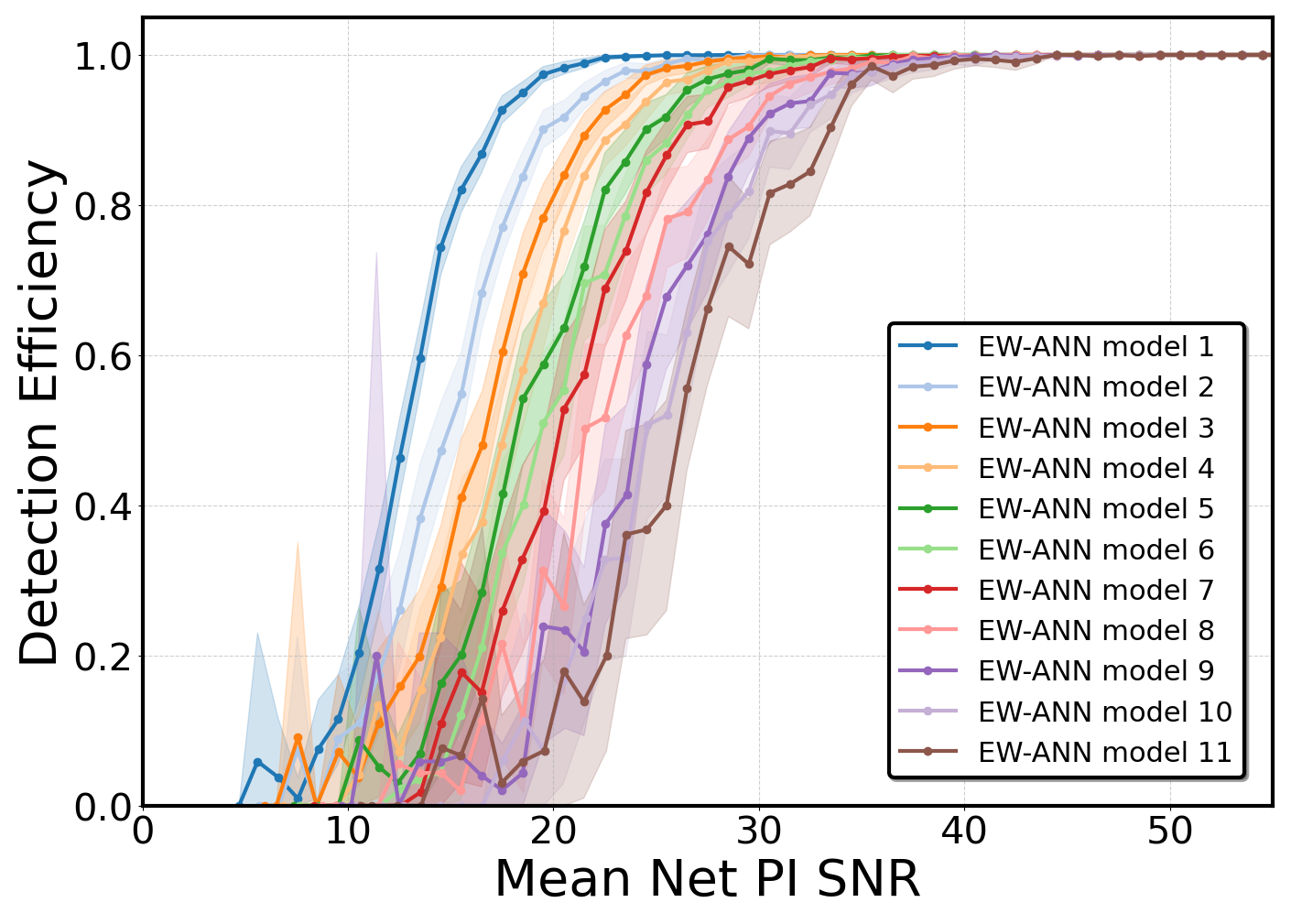}
    \label{fig:ETVG_CEL_CEH_BNS_det_efficiency}}\\
    
    \caption{\label{fig:BNS_mult_dets_efficiency_vs_mean_PI_snr}
    Detection efficiency of the BNS EW-ANN models as a function of the mean network PI SNR on the corresponding test datasets. Each panel shows one representative detector-network configuration. The solid colored curves denote the mean detection efficiency in network PI SNR bins of width 1, while the shaded bands indicate the associated $\pm 3\sigma$ uncertainty. The horizontal axis extends up to a mean network PI SNR of 55, beyond which all models attain nearly perfect detection efficiency, and the corresponding curves become visually indistinguishable. In all cases, the curves exhibit the expected sigmoidal transition from low efficiency at small mean network PI SNR to near-unity efficiency at large mean network PI SNR, with the corresponding EW-ANN models satisfying the $\mathrm{FAP}\leq1\%$ requirement.}
\end{figure*}

The resulting detection-efficiency curves for representative detector-network configurations are presented in Fig. \ref{fig:BNS_mult_dets_efficiency_vs_mean_PI_snr}. For completeness, the corresponding curves for the detector-network combinations not shown here are provided in Ref. \cite{falconmaterial}. Each panel corresponds to a given detector network and shows, for the eleven EW-ANN models, the detection efficiency as a function of the mean network PI SNR on the corresponding test dataset. The solid lines denote the mean efficiency in each network PI SNR bin, while the shaded bands indicate the associated $\pm 3\sigma$ uncertainty. In all cases, the horizontal axis extends only up to mean network PI SNR values of $55$, since at larger values all ANN models achieve essentially perfect detection efficiency and become visually indistinguishable. Complementary results, showing the corresponding efficiency curves as a function of luminosity distance for representative detector networks, are provided in Appendix~\ref{app:luminosity_distance_efficiency}. These results further characterize the dependence of the detection efficiency on source distance, complementing the aggregate classification performance measures.

For all detector configurations, the curves exhibit the anticipated sigmoidal behavior. The detection efficiency is close to zero at very low values of the mean network PI SNR, rises rapidly through an intermediate regime as the signal-related features become more distinguishable from background, and approaches unity once the mean network PI SNR is sufficiently large. In the low-SNR regime, roughly below mean network PI SNR values of $10-12$, depending on the detector network and EW-ANN model, the efficiency remains modest, and the uncertainty bands are comparatively wide. This behavior reflects the relatively weak signal contribution to the extracted features for the corresponding low-PI-SNR injections. As the mean network PI SNR increases through the intermediate range, approximately from $12$ to $30-35$, the signal characteristics become progressively more informative, and the EW-ANN classifiers transition toward a high-efficiency plateau.

Among the different network configurations, the EW-ANN models for the ET+CE two-detector cases exhibit a gradual rise in detection efficiency. The corresponding curves typically increase rapidly at mean network PI SNR values of approximately $12-15$ and approach the near-unity regime for values of roughly $30-40$. By contrast, the ANN models associated with the CE1+CE2 configuration display an earlier and steeper transition, with all eleven EW-ANN models reaching the near-unity efficiency by mean network PI SNR values of about $25-35$. This behavior is consistent with differences in the frequency-dependent detector-noise properties and the signal information encoded in the corresponding network-level feature representations. More generally, the higher sensitivity of the CE detectors yields larger network PI SNRs for the same injected BNS signals. For the three-detector ET+CE+CE configurations, the efficiency curves exhibit a broader spread among the individual EW-ANN models than in the two-detector cases, particularly across the transition region between the low-efficiency regime and the near-unity plateau. In this intermediate PI-SNR range, where the detection efficiency rises through moderate values before saturation, the models attain comparable efficiency levels at more widely separated mean network PI-SNR values.

In all cases, the efficiency curves show a systematic dependence on the selected inspiral stage. In the convention adopted here, models trained on datasets associated with later OTWs, corresponding to larger $f_{\mathrm{max}}$ and therefore higher model index, tend to rise at somewhat larger mean network PI-SNR values, while the ANN models associated with the earliest $f_{\mathrm{max}}$ values begin to respond at lower mean network PI-SNR values. This pattern is closely connected to differences in the network PI-SNR distributions of the corresponding datasets, shown for representative cases in Fig.~\ref{fig:PI_snr_examples_for_det_networks}. Here, the network PI-SNR characterizes the inspiral signal accumulated up to the corresponding $f_{\mathrm{max}}$, whereas the classifier inputs are constructed from the associated fixed-duration coincident OTWs. As $f_{\mathrm{max}}$ increases, the corresponding cumulative network PI-SNR distributions shift toward higher values. For the foreground class, each model is trained and tested on features extracted from OTWs defined by a distinct $f_{\mathrm{max}}$. As a result, both the signal-related information encoded in the input features and the distribution of foreground examples across network PI SNR bins vary across datasets, consistent with the observed rightward displacement and variations in the shape of the efficiency curves.
Nevertheless, in every configuration, all EW-ANN models ultimately approach unity in detection efficiency at sufficiently large mean network PI SNR. Finally, these trends are consistent with the underlying network PI SNR distributions of the signal injections and indicate that the proposed EW-ANNs provide a robust framework for detecting BNS inspiral signals embedded in noise across the examined network PI-SNR range relevant for early-warning applications with third-generation detector networks while satisfying the adopted $\mathrm{FAP}\leq1\%$ requirement.

As in the single-detector case, for the most favorable BNS configurations and the OTWs considered, these results suggest that the \texttt{GW-FALCON} pipeline, when applied to two- and three-detector networks, can provide robust early-warning BNS triggers from several tens to a few hundred seconds before merger, depending on the detector sensitivity in the relevant frequency band, the PI SNR of the signal, the binary source parameters, and the corresponding sky position.

\subsection{Performance of network EW-ANNs for NSBH inspirals}

\subsubsection{Global classification performance}

We next examine the performance of the proposed EW-ANNs for NSBH early-warning alerts. The corresponding global classification results are presented in Table \ref{tab:detector_dataset_metrics_NSBH} of Appendix \ref{app:eval_Meas_class}, which reports, for each detector-network configuration and dataset, the same set of performance measures used in the BNS analysis. The same decision threshold of $p=0.5$ is also adopted for the ANN-predicted foreground probability.

Across all ET- and CE-based network configurations considered, the NSBH EW-ANNs exhibit consistently strong classification performance with results closely comparable to, and in several cases slightly better than, those obtained in the BNS early-warning analysis. For the ET+CE two-detector configurations, the training and test accuracies typically range from about $98.6\%$ to $99.5\%$. The corresponding precision and specificity values are generally in the range $99.6\%$-$99.9\%$, while recall lies between $97.6\%$ and $99.1\%$. The associated MCC values lie between $97.3\%$ and $99.0\%$. For the CE1+CE2 detector network, the performance improves further. The training and test accuracies exceed $98.8\%$ across all datasets and reach values above $99.5\%$ for the later models. The precision and specificity values approach $99.9\%$, recall lies in the range $98.0\%$-$99.2\%$, and MCC values increase from about $97.8\%$ in the earliest dataset to above $99\%$ for the later ones. As in the corresponding BNS case, this behavior is consistent with the higher sensitivity of the CE detectors, which provides more informative signal content in the data and enables the networks to distinguish signal-plus-noise samples from noise-only samples more reliably.

The EW-ANN models for the three-detector configurations considered exhibit the strongest overall performance. In these cases, the train and test-set accuracies range from about $99.4\%$ to $99.8\%$. The corresponding precision values approach $99.9\%$, while recall lies approximately in the range $99.0\%$-$99.7\%$. Furthermore, the associated specificity values remain above $98.8\%$, reaching approximately $99.7\%$ for the later models, while MCC values range from $98.9\%$ to $99.7\%$. As in the BNS case, this systematic improvement relative to the two-detector networks can be attributed to the inclusion of a third detector, which provides a richer set of synchronized features and enhanced cross-detector consistency, leading to more reliable separation of signal-containing samples from pure noise.

A more detailed inspection of Table \ref{tab:detector_dataset_metrics_NSBH} shows that, across all detector-network configurations and EW-ANN models, the signal-detection efficiency remains high while the false-positive measures remain low. For the ET+CE two-detector configurations, the FAP and FDR values lie in the range $0.06\%-0.40\%$ across the training and test partitions. For the CE1+CE2 configuration, these values are further reduced, ranging from $0.05\%$ to $0.29\%$. In the three-detector configurations, the associated FAP and FDR values decrease further, ranging from $0.01\%$ to $0.17\%$. These results indicate that the NSBH EW-ANNs operate in a low-false-positive regime, particularly in the three-detector configurations, while maintaining high detection efficiency for the employed injected signals.

Finally, the close agreement between the training and test-set values reported in Table \ref{tab:detector_dataset_metrics_NSBH} indicates a small train-test gap, typically of only a few tenths of a percentage point. As in the BNS case, this behavior suggests that the NSBH EW-ANN models generalize well to unseen data drawn from the same simulated population and show no evidence of overfitting. Taken together, these results further support the robustness and generalization capability of the proposed early-warning classification framework.

\subsubsection{Detected and missed NSBH signals}

We now examine how the classification performance of the NSBH EW-ANN models varies across the sequence of feature-based datasets. For each detector-network configuration, the corresponding EW-ANN models exhibit a clear overall improvement across the datasets indexed by $i=1,\ldots,9$, with both training- and test-set performance generally becoming stronger from $\mathcal{D}_{\mathrm{net},1}$ to $\mathcal{D}_{\mathrm{net},9}$. This behavior is consistent with the underlying NSBH injection properties: 
as $f_{\mathrm{max}}$ increases, the cumulative network PI SNR grows, while the fixed-duration OTWs sample progressively later portions of the inspiral, providing more distinctive signal-related feature patterns for the EW-ANNs. As in the BNS case, the resulting evolution in signal content facilitates the discrimination between the signal-plus-noise and noise-only classes. In contrast to the BNS case, the ET-containing NSBH EW-ANNs do not exhibit any noticeable degradation in the evaluation measures for dataset $\mathcal{D}_{\mathrm{net},8}$. For the NSBH injections considered here, the OTWs associated with this frequency cutoff still retain sufficiently informative signal content, so that the extracted features remain effective for classification despite the increased ET noise level in this frequency band. This suggests that, for the injected NSBH population considered in this study, the larger signal amplitudes and the stronger contribution in these windows make the effect of the ET noise increase around this frequency less pronounced than in the corresponding BNS case.

\begin{figure*}[!thb]
    \centering
    \subfloat[NSBH detections per EW-ANN model]{%
    \includegraphics[width=0.5\textwidth]{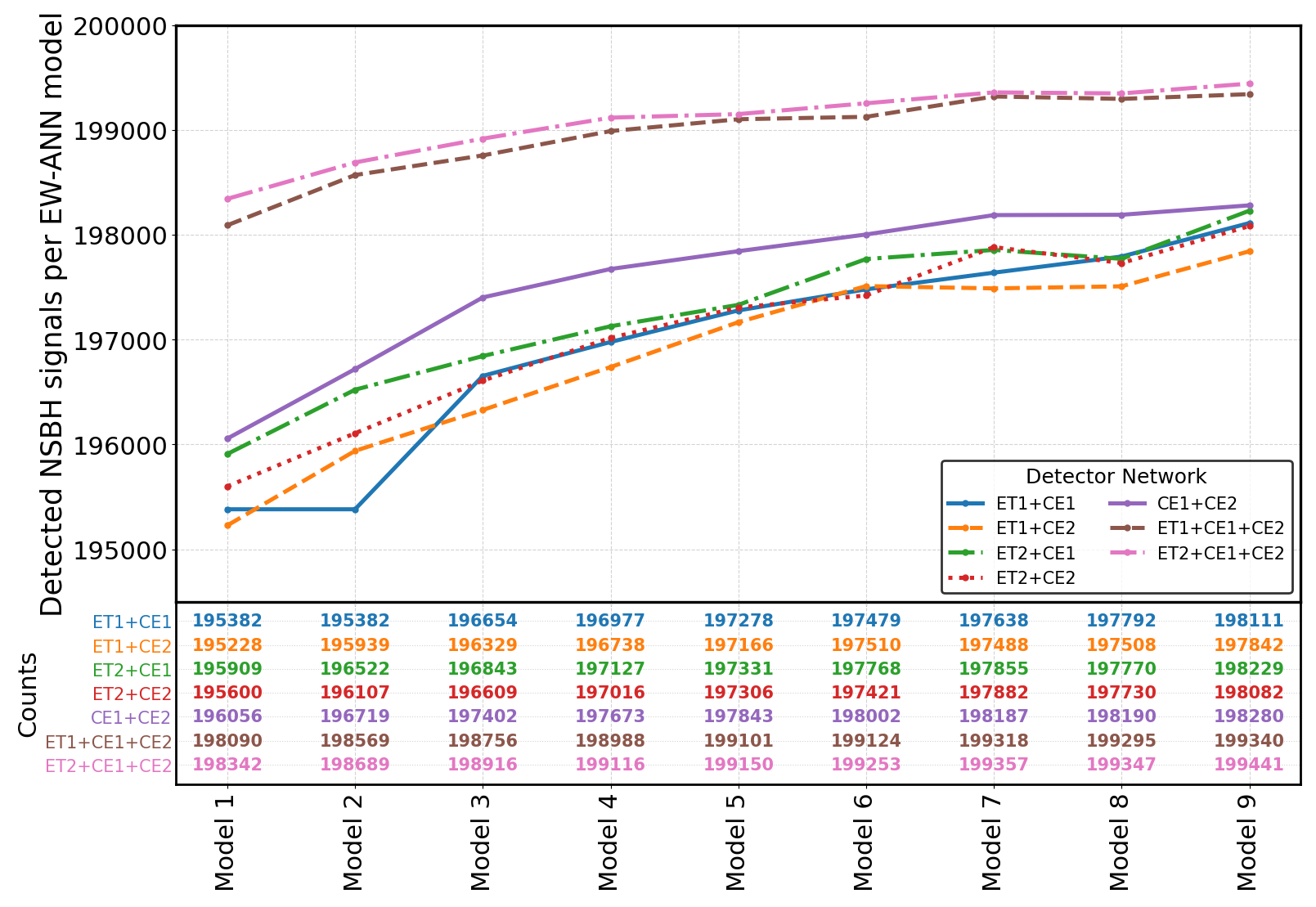}
    \label{fig:NSBH_ANN_detections}}
    \subfloat[EW-ANNs NSBH cumulative detections]{%
    \includegraphics[width=0.5\textwidth]{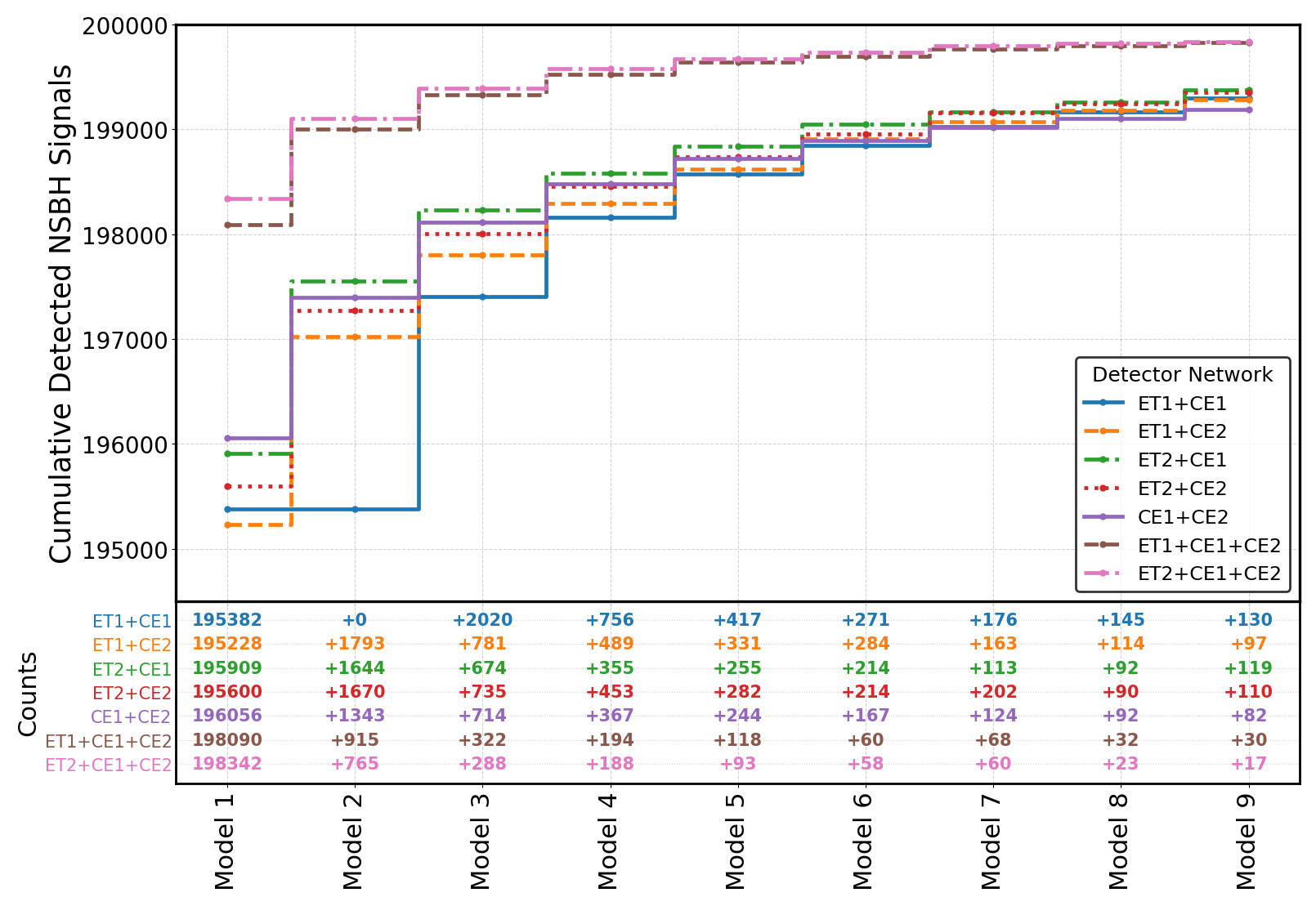}
    \label{fig:NSBH_ANN_cumulative_detections}}\\
    \subfloat[ET2 + CE1 Network: NSBH EW-ANN cumulative recovered and missed signals]{%
    \includegraphics[width=0.5\textwidth]{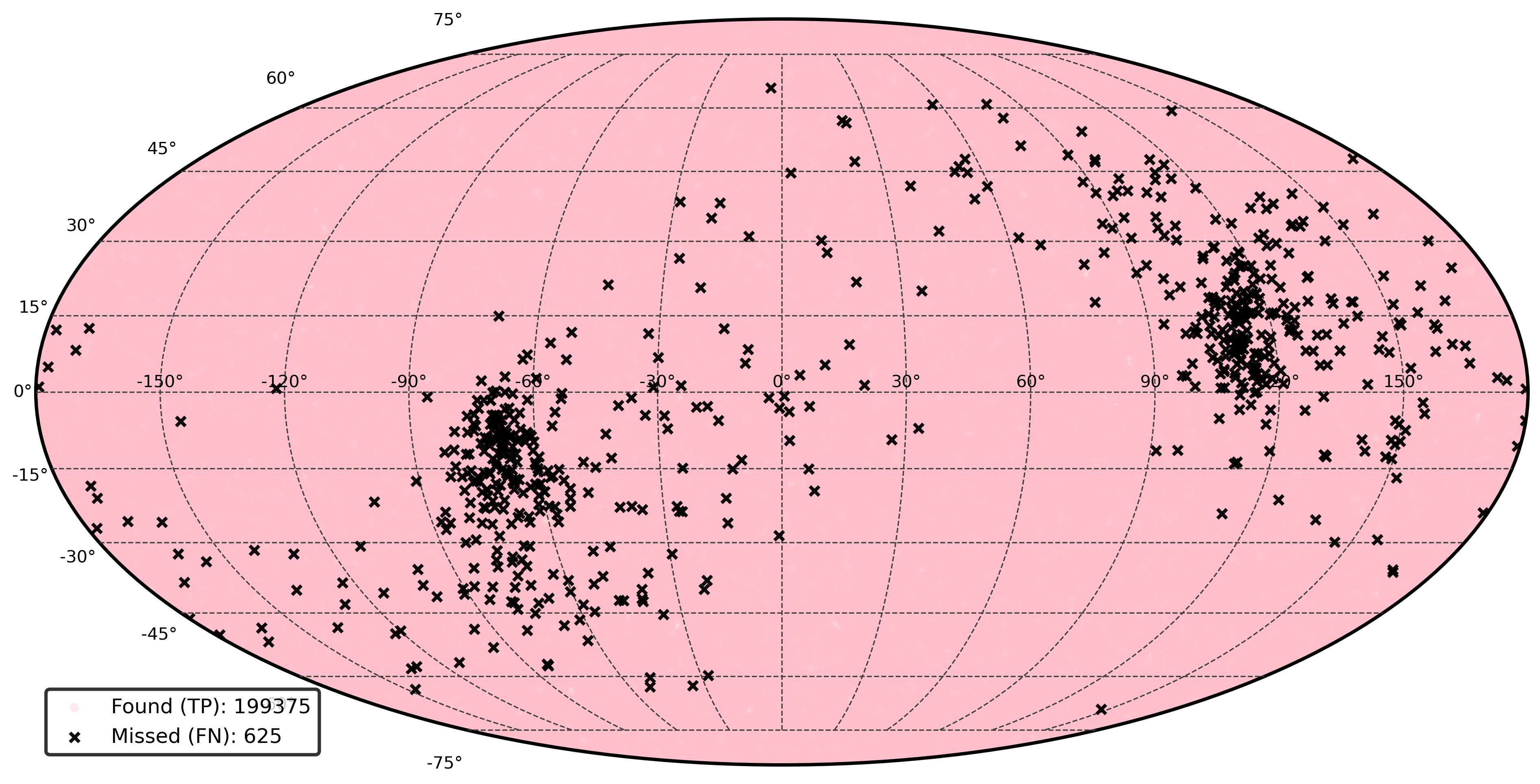}
    \label{fig:NSBH_ET_plus_CE_cumul_overlay}}
    \subfloat[ET2 + CE1 + CE2 Network: NSBH EW-ANN cumulative recovered and missed signals]{%
    \includegraphics[width=0.5\textwidth]{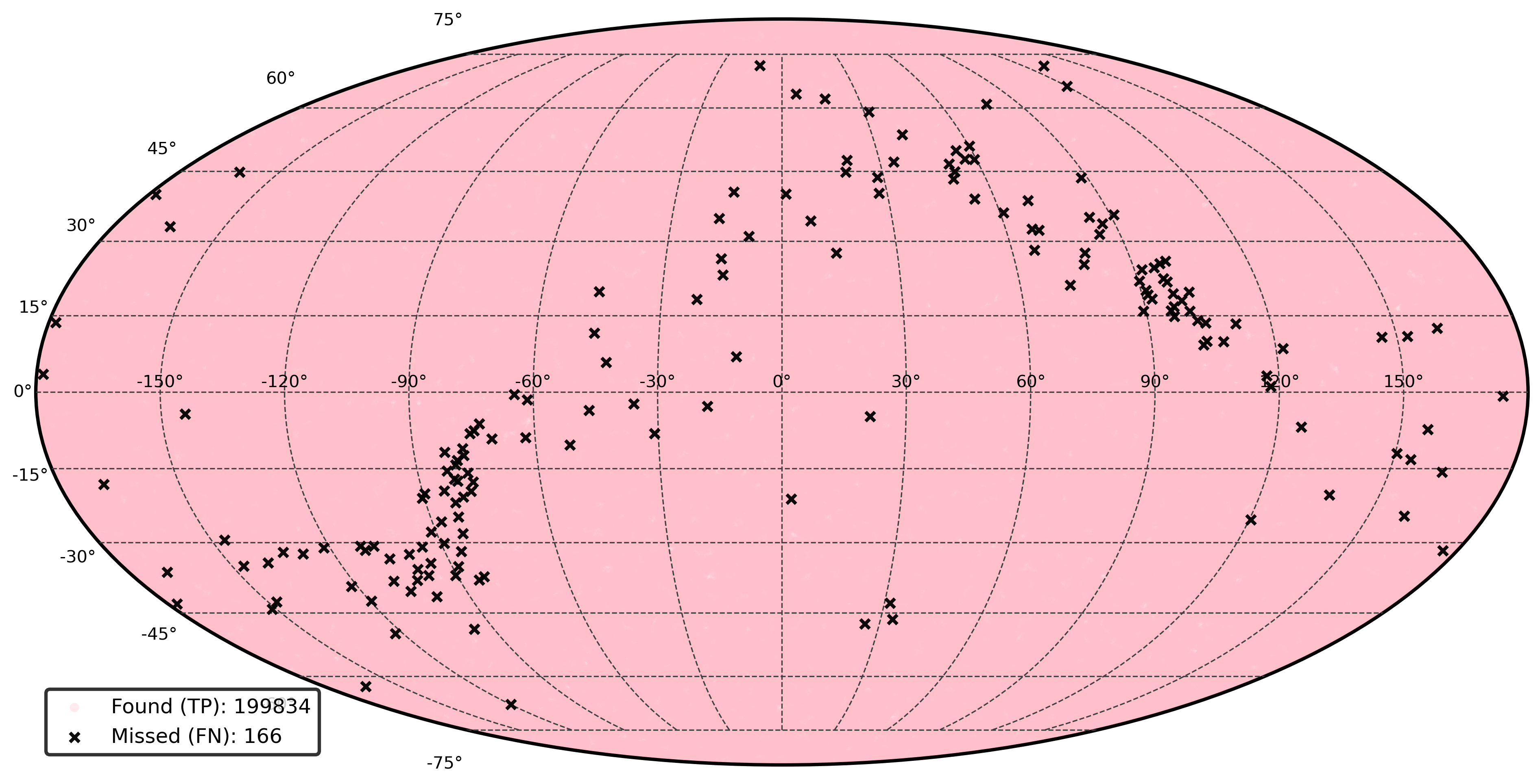}
    \label{fig:NSBH_ET_plus_CE_plus_cumul_overlay}}
    
    \caption{\label{fig:NSBH_some_found_missed_plots} Same as Fig. \ref{fig:BNS_some_found_missed_plots}, for the NSBH EW-ANN models in the early-warning analysis. The panels report the number of correctly identified test-set injections, the cumulative recovery as the OTWs extend to higher frequency content, and representative sky distributions of cumulative recovered and missed NSBH signals for selected detector-network configurations.}
    
\end{figure*}

A complementary view of the NSBH classification performance is given in Fig. \ref{fig:NSBH_some_found_missed_plots} (top left panel), where, for each detector-network configuration, we present the number of NSBH injections in the test datasets that are correctly identified by each EW-ANN. As in the BNS case, these detection counts, as well as the cumulative recovery counts discussed below, remain unchanged under the additional $\mathrm{FAP}\leq1\%$ requirement, since all NSBH
network EW-ANN models already satisfy this criterion, as reported in
Table~\ref{tab:detector_dataset_metrics_NSBH} of Appendix~\ref{app:eval_Meas_class}. For the ET+CE two-detector cases, the number of correctly identified injections generally increases from model 1 to model 9, reflecting the improved classification performance obtained as the corresponding $f_{\mathrm{max}}$
increases. Small local nonmonotonic variations are nevertheless visible, for a few configurations, but these variations are minor compared with the overall upward trend across the model sequence. A similar pattern is observed for the CE1+CE2 configuration, with the corresponding detection counts remaining systematically above those of the ET+CE configurations. The ET+CE+CE three-detector configurations yield the largest detection counts throughout the ANN model sequence and exhibit only a weak dependence on model index, with the corresponding curves remaining nearly flat. This behavior further highlights the benefit of larger detector networks for early-warning NSBH detection.

Furthermore, Fig. \ref{fig:NSBH_some_found_missed_plots} (top right panel) displays the cumulative number of NSBH injections in the corresponding test sets that are correctly identified as one progresses from one OTW to the next, corresponding to windows with progressively larger instantaneous maximum frequency. As in the BNS case, in the cumulative NSBH analysis, an injection is counted as identified at a given dataset if it has been classified as signal-plus-noise either by the corresponding EW-ANN model or by any preceding model associated with a lower $f_{\mathrm{max}}$ dataset. Consequently, the sequence progresses to higher $f_{\mathrm{max}}$ values, the cumulative recovery count increases through the inclusion of signals not identified at previous stages. The cumulative curves show that most NSBH injections in the examined test sets are correctly identified, with the largest gains occurring in the earlier part of the EW-ANN model sequence and progressively smaller increments at later OTWs. The three-detector ET+CE+CE configurations yield the highest cumulative detection counts throughout, followed by the CE1+CE2 configuration, while the mixed ET+CE configurations follow the same qualitative trend at slightly lower cumulative counts. In addition, the corresponding cumulative distributions of successfully identified and missed injections across the GW parameter space for each detector-network configuration are shown in Fig. \ref{fig:NSBH_models_found_missed_plots} of Appendix \ref{app:CBC_found_missed_parameter_space}. The dependence on sky position is illustrated in the bottom panels of Fig. \ref{fig:NSBH_some_found_missed_plots}, which show representative sky distributions of cumulative TPs and FNs for the ET2+CE1 and ET2+CE1+CE2 detector-network configurations. For completeness, the associated sky distributions of the remaining detector-network configurations are provided in Ref. \cite{falconmaterial}. These distributions indicate that most injections in the examined test sets are successfully found. By contrast, the missed injections tend to cluster in localized sky regions where geometric projection effects suppress the network antenna response through its dependence on source sky position, polarization, and binary orientation. This suppression, in turn, reduces the effective PI SNR and increases the likelihood of missed detections \cite{li2022exploring,klimenko2011localization,schutz2011networks,li2024detection}.




\subsubsection{Detection efficiency as a function of network PI SNR}

As in the BNS case, we examine how the detection efficiency of the NSBH EW-ANNs varies with the strength of the incoming signals across the detector-network configurations considered. For each detector network and NSBH test dataset, we compute the detection efficiency of the corresponding ANN model as a function of the mean network PI SNR, using the same binning and uncertainty-estimation procedure adopted in the BNS analysis. 
We also consider the $\mathrm{FAP}\leq1\%$ requirement, which leaves the NSBH detection-efficiency curves unchanged, since the corresponding network EW-ANN operating points already satisfy this criterion, as reported in Table~\ref{tab:detector_dataset_metrics_NSBH} of Appendix~\ref{app:eval_Meas_class}.

\begin{figure*}[!thb]
    \centering
    \subfloat[ET2 + CE1 configuration]{%
    \includegraphics[width=0.32\textwidth]{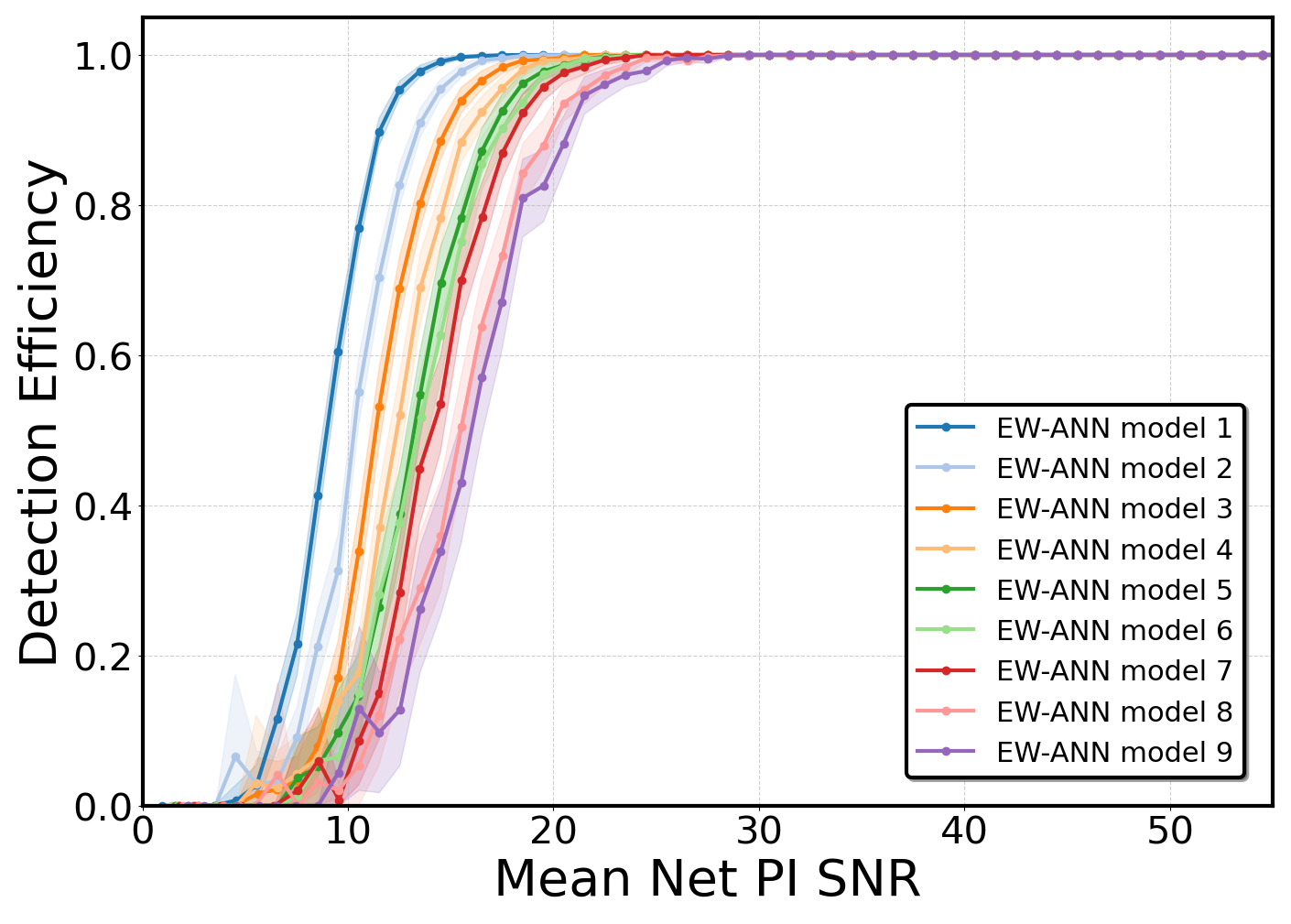}
    \label{fig:NSBH_ETVG_CEH_BNS_det_efficiency}}
    \subfloat[CE2 + CE1 configuration]{%
    \includegraphics[width=0.32\textwidth]{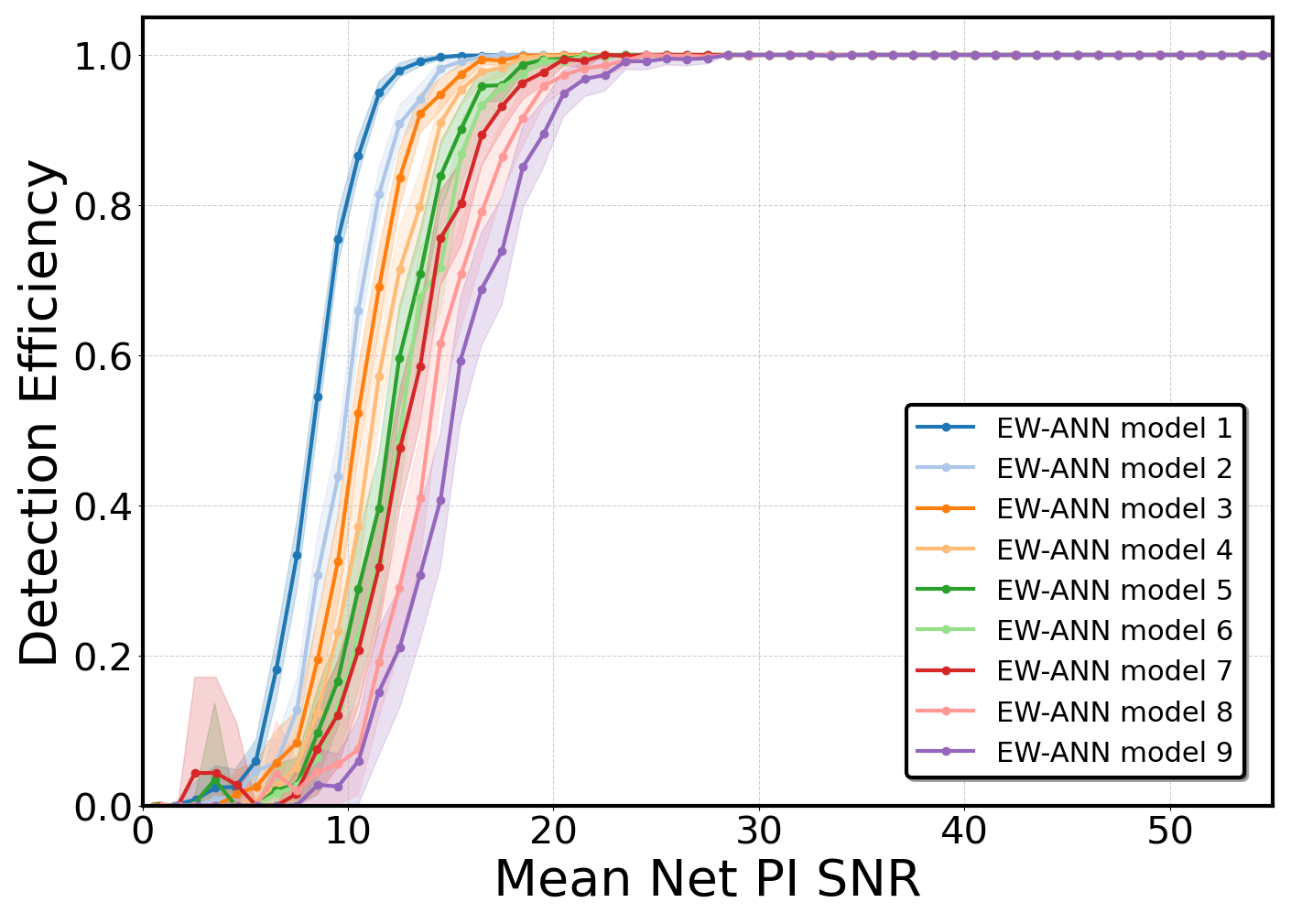}
    \label{fig:NSBH_CEL_CEH_BNS_det_efficiency}}
    \subfloat[ET2 + CE1 + CE2 configuration]{%
    \includegraphics[width=0.32\textwidth]{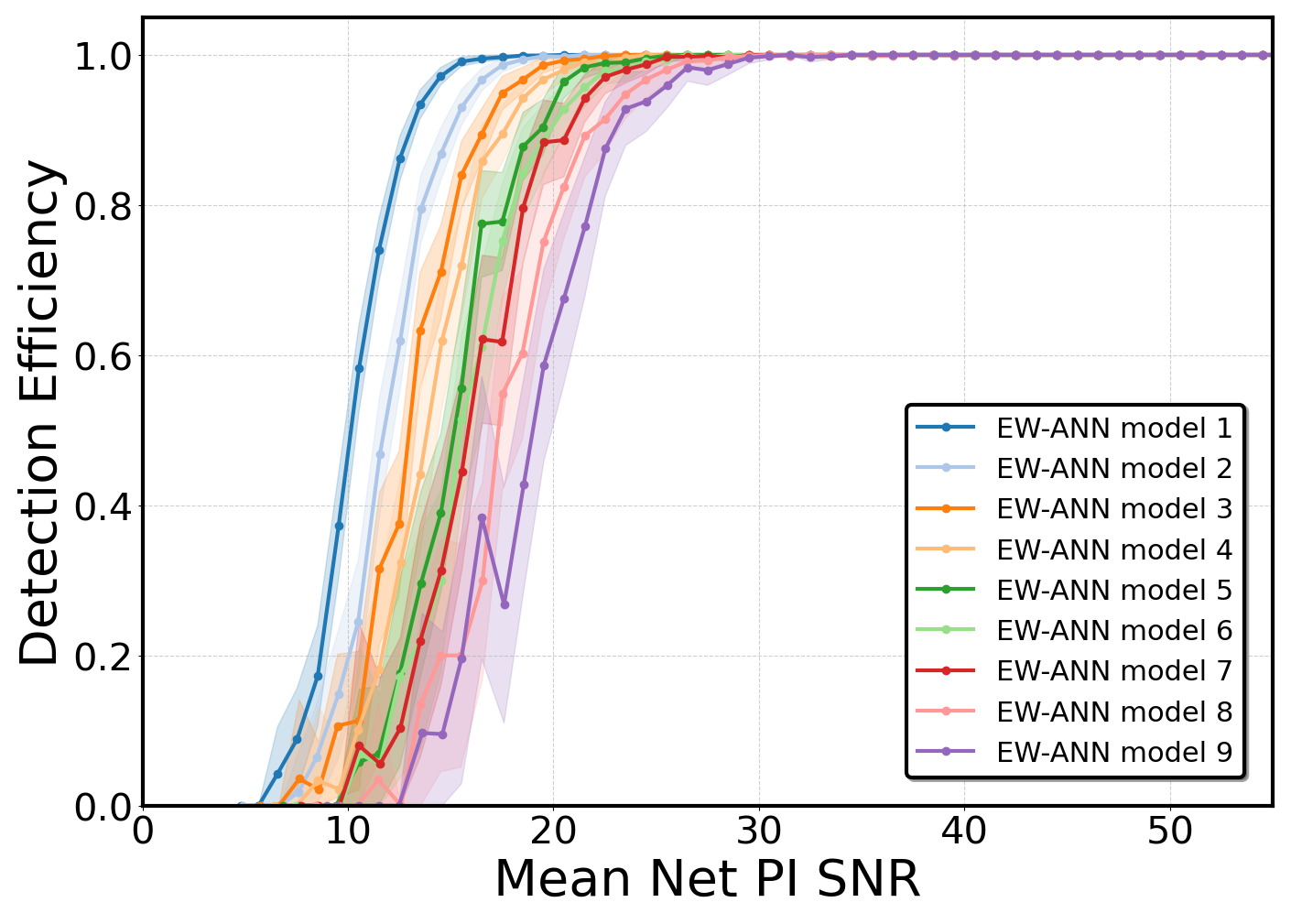}
    \label{fig:NSBH_ETVG_CEL_CEH_BNS_det_efficiency}}
    
    \caption{\label{fig:NSBH_det_efficiency_vs_mean_PI_snr}
    Same as Fig. \ref{fig:BNS_mult_dets_efficiency_vs_mean_PI_snr}, for the NSBH EW-ANN models corresponding to representative detector-network configurations. 
    }
\end{figure*}

For each EW-ANN model, Fig.~\ref{fig:NSBH_det_efficiency_vs_mean_PI_snr} summarizes the detection-efficiency behavior for the representative detector-network configurations considered, while the corresponding results for the remaining network combinations are provided in Ref. \cite{falconmaterial}. Each panel corresponds to a given detector network and shows, for the nine NSBH EW-ANN models, the detection efficiency as a function of the mean network PI SNR on the corresponding foreground test dataset. The solid lines denote the mean efficiency, while the shaded bands indicate the associated $\pm 3\sigma$ uncertainty. In each panel, the horizontal axis is shown only up to mean network PI SNR values of 55, as at higher values the EW-ANN models have already reached near-unity detection efficiency, rendering the corresponding curves visually indistinguishable. For completeness, Appendix~\ref{app:luminosity_distance_efficiency} presents the corresponding luminosity-distance dependence, computed separately for the EW-ANN models associated with representative detector-network configurations.


Across all detector-network configurations, the NSBH detection-efficiency curves in Fig.~\ref{fig:NSBH_det_efficiency_vs_mean_PI_snr} display the expected behavior, with low efficiency at small mean network PI SNR, a rapid increase over an intermediate PI-SNR range, and an approach to unity once the signal contribution becomes sufficiently prominent in the data. Compared with the BNS case, this rise occurs at lower mean network PI-SNR values and is generally steeper, indicating that the OTW-based NSBH feature representations become sufficiently informative for classification at smaller network loudness. The associated $\pm 3\sigma$ bands are also typically narrow through most of the transition region, indicating a relatively stable estimate of the detection efficiency across the relevant PI-SNR bins. Together with the steep rise of the curves and the low false-positive measures reported in Table~\ref{tab:detector_dataset_metrics_NSBH}, this behavior is consistent with effective discrimination between signal-plus-noise and noise-only samples for the NSBH feature datasets considered here.

The dependence on detector-network configuration follows the same qualitative hierarchy seen in the aggregate classification metrics. For the ET+CE two-detector networks, the rapid rise of the curves typically occurs at mean network PI-SNR values of roughly $8$-$15$, and near-unity efficiency is reached by mean network PI-SNR values of about $20$-$30$, depending on the EW-ANN model. The model curves for the CE1+CE2 configuration show a similarly sharp transition, shifted slightly toward lower PI-SNR values for several models. 
For the three-detector configurations, the efficiency curves also rise rapidly and reach the near-unity regime over a relatively compact mean network-PI-SNR interval. A systematic ordering with model index nevertheless remains visible, with later EW-ANN models generally transitioning at slightly larger mean network PI SNR values. In all cases examined, the spread among the nine NSBH model efficiency curves is generally smaller than in the corresponding BNS analysis for the same network configuration.
Therefore, for the NSBH injections considered here, the feature representations extracted from OTWs corresponding to different $f_{\mathrm{max}}$ values retain a more uniform level of discriminatory information. Consequently, the associated EW-ANN detection-efficiency curves vary less strongly with  $f_{\mathrm{max}}$ than in the BNS case. A systematic ordering with model index remains visible in most panels, with ANN models trained on features associated with later OTWs generally transitioning at slightly larger mean network PI-SNR values. However, this trend is less pronounced than in the BNS case.

This behavior is also consistent with the network PI-SNR distributions of the corresponding NSBH datasets, which contain a substantial fraction of injections at moderate and high values even for the earliest $f_{\mathrm{max}}$ cutoffs, with a comparatively limited low-PI-SNR tail. Consequently, at mean network PI-SNR values below roughly $5$-$8$, the ANN classifiers operate in a regime where the signal contribution remains only weakly distinguishable from the noise, while the number of available examples in the corresponding bins is relatively small. This leads to lower detection efficiency and broader uncertainty bands. As the mean network PI SNR increases through the $10$--$25$ range, the signal-related features become more distinctive, and the ANN classifiers rapidly approach the high-efficiency plateau. For most detector-network configurations and EW-ANN models, near-unity efficiency is reached by mean network PI-SNR values of order $20$-$30$. Taken together, these trends indicate that, for the NSBH population examined here, the high-efficiency regime is generally reached at lower mean network-PI-SNR values than in the corresponding BNS analysis.

\subsection{Time-to-merger estimation for BNS and NSBH Inspirals}

Beyond early-warning signal detection, estimating the residual time to coalescence provides operationally valuable information for coordinating multimessenger follow-up observations. As discussed in Sec. \ref{sec:time_inference_ann}, once an early-warning candidate satisfies the adopted significance and persistence requirements, the alert can be supplemented with an estimate of the remaining time before merger, $\Delta t$, calibrated in the present implementation for inspiral stages associated with specific waveform frequency cutoffs. For BNS and NSBH systems in third-generation detector configurations, the inspiral can remain in band for extended durations, depending on the component masses, so that the pre-merger timescales covered by the early-warning foreground datasets range from tens to several hundred seconds, depending on the selected $f_{\max}$ cutoff.

For each CBC source class and foreground dataset considered, we employed the EW-TM ANN architecture described in Sec. \ref{sec:time_inference_ann}. The resulting evaluation measures for the associated BNS and NSBH EW-TM models are reported in Tables \ref{tab:bns_ewtm_regression_metrics} and \ref{tab:nsbh_ewtm_regression_metrics} of Appendix \ref{app:eval_meas_reg}, which provides both training and test values for each metric. Across all models, the EW-TM ANNs reproduce the $\Delta t(\mathcal{M}_{c,\mathrm{det}})$ relation with good agreement on both the training and test sets. The small gap between the corresponding training and test metrics indicates that the models generalize well and do not exhibit overfitting. Furthermore, the $90\%$ central intervals of the relative-error distributions remain narrow for most EW-TM models, indicating that most predictions reproduce the original $\Delta t$ values with good accuracy across the range of detector-frame chirp masses and pre-merger timescales covered by each dataset. Although larger deviations appear in the tails for some configurations, the overall behavior supports the reliability of the EW-TM ANN predictions within the explored parameter ranges.

\begin{figure*}[!thb]
    \includegraphics[width=1\textwidth]{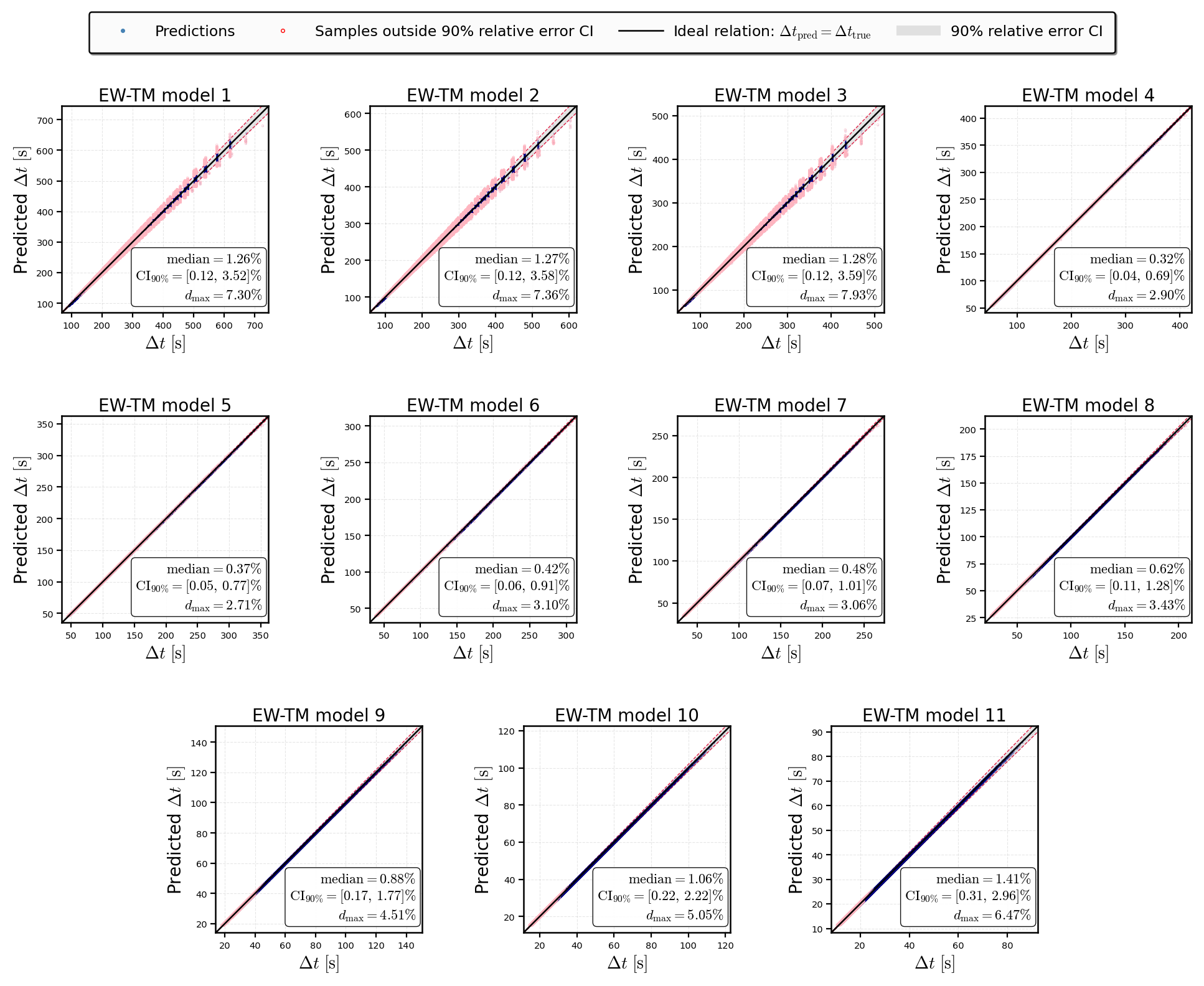}\hfill
    \caption{\label{fig:BNS_delta_t_reg} Regression performance of the BNS EW-TM ANN models on the corresponding test datasets. 
    Each panel shows the predicted residual time to merger, $\Delta t_{\mathrm{pred}}$, as a function of the target value, $\Delta t_{\mathrm{true}}$, for one of the eleven BNS EW-TM models. The scatter points denote the individual test-sample predictions, while the solid black line indicates the ideal relation $\Delta t_{\mathrm{pred}}=\Delta t_{\mathrm{true}}$. The shaded region shows the central $90\%$ relative-error interval, with pink markers highlighting the samples that fall outside this band. The inset in each panel reports the median absolute relative error, the corresponding central $90\%$ interval, and the maximum absolute relative deviation $d_{\max}$, all expressed as percentages.}
\end{figure*}
\begin{figure*}[!thb]
    \includegraphics[width=1\textwidth]{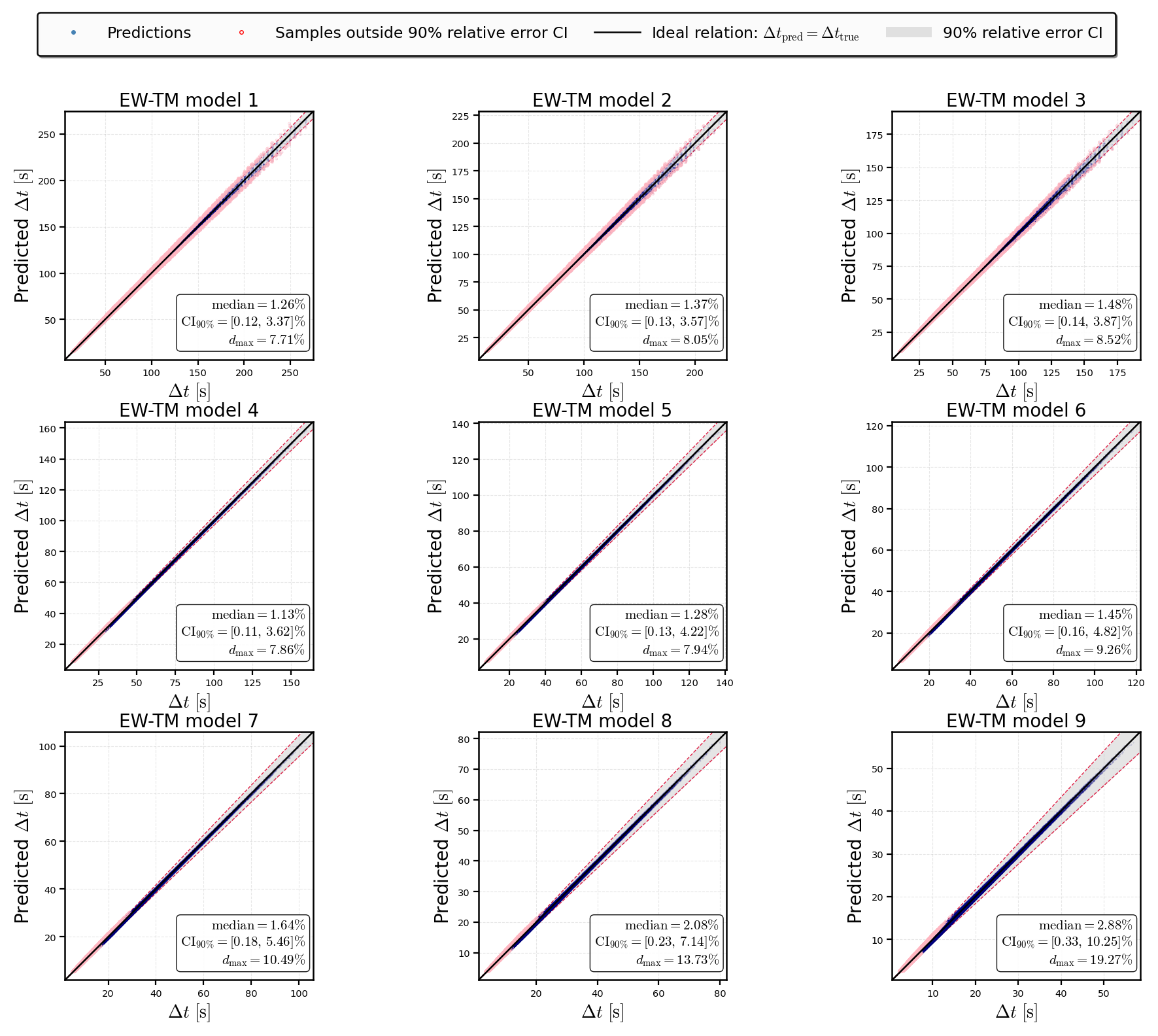}\hfill
    \caption{\label{fig:NSBH_delta_t_reg} Same as Fig. \ref{fig:BNS_delta_t_reg}, for the nine NSBH EW-TM regression models evaluated on the corresponding test datasets.}
\end{figure*}

To illustrate the regression performance, Figs.~\ref{fig:BNS_delta_t_reg} and \ref{fig:NSBH_delta_t_reg} show the predicted residual time to merger, $\Delta t_{\mathrm{pred}}$, as a function of the corresponding target value, $\Delta t_{\mathrm{true}}$, for the eleven BNS EW-TM models and the nine NSBH EW-TM models, respectively, evaluated on the associated test datasets. In each panel, the test samples are shown as scatter points, while the solid black line denotes the ideal relation $\Delta t_{\mathrm{pred}}=\Delta t_{\mathrm{true}}$. The reported annotations summarize the median absolute relative error, the corresponding central $90\%$ interval of the relative-error distribution, and the maximum absolute relative deviation $d_{\max}$.

For the BNS case, the predictions closely follow the ideal relation across the range of $\Delta t$ values covered by the eleven EW-TM models. The median absolute relative errors remain below $1.41\%$, while the central $90\%$ intervals remain contained within $[0.04,3.59]\%$ across the model sequence. The maximum absolute relative deviations are 
$d_{\max}=7.30\%,\,7.36\%,\,7.93\%,\,2.90\%,\,2.71\%,\,3.10\%,\,3.06\%,\,3.43\%,$ $\,4.51\%,\,5.05\%,\,\text{and }6.47\%$ for models \(1\)--\(11\), respectively. These values indicate that the BNS EW-TM models provide accurate residual-time estimates over the detector-frame chirp-mass range and pre-merger timescales represented in the corresponding test datasets.

For the NSBH case, the EW-TM predictions also reproduce the target $\Delta t$ values with good agreement. However, the relative-error distributions become broader for the later models, which correspond to shorter residual times before merger. The median absolute relative errors remain below $2.88\%$, with central $90\%$ intervals ranging from $[0.12,3.37]\%$ for model 1 to $[0.33,10.25]\%$ for model 9. The corresponding maximum absolute relative deviations are 
$d_{\max}=7.71\%,\,8.05\%,\,8.52\%,\,7.86\%,\,7.94\%,\,9.26\%,\,10.49\%,\,13.73\%$ $,\,\text{and }19.27\%$ for models 1-9, respectively. Therefore, although larger deviations appear in the tails of the NSBH relative-error distributions, most predictions within the central $90\%$ interval remain close to the target $\Delta t$ values. Taken together, the NSBH results show that the EW-TM regression stage remains effective over the explored NSBH parameter range. At the same time, the broader error tails associated with the latest models indicate that estimating shorter residual times closer to coalescence is a more demanding regression task.

\subsection{Representative low-latency triggering in detector-network streams}

Beyond the supervised train-test assessment presented above, it is instructive to examine how the trained EW-ANNs behave when applied to continuous, synchronized detector streams containing embedded CBC signals. This analysis probes the triggering behavior of \texttt{GW-FALCON II} in a setting that more closely resembles low-latency operation, while also clarifying how the network-level feature construction introduced in Sec. \ref{sec:gwfalconII_framework} affects the pipeline response relative to the single-detector baseline of Ref.~\cite{papigkiotis2026gw}. 
In what follows, we focus on the ET2+CE1 detector-network configuration as a representative example and examine the BNS and NSBH streaming responses using the ranking statistic $\mathcal{R}_s$ and the adopted persistence-based triggering criterion.


\subsubsection{Sliding-window network analysis}


For the streaming analysis, we adopt the same sliding-window strategy as in Ref. \cite{papigkiotis2026gw}, now applied in parallel to the detectors participating in the ET2+CE1 network. More specifically, for each detector $k$, the strain data are processed in overlapping $44\,\mathrm{s}$ analysis windows advanced in steps of $4\,\mathrm{s}$. The detector streams are aligned, accounting for the inter-site light-travel delays discussed in Sec. \ref{sec:methodology_network}. Each $44\,\mathrm{s}$ segment is whitened using a precomputed PSD obtained from an independent background realization, band-pass filtered with the cutoff frequencies associated with the corresponding supervised dataset, and truncated to a central $40\,\mathrm{s}$ OTW to mitigate filter-edge effects. With the adopted $4\,\mathrm{s}$ stride, consecutive analysis windows overlap by $40\,\mathrm{s}$, whereas the corresponding $40\,\mathrm{s}$ OTWs share $36\,\mathrm{s}$ of data. Detector-specific time series features are then extracted from the conditioned OTWs, standardized using the per-dataset statistics derived from the corresponding training set, and concatenated into the network-level feature vector introduced in Sec. \ref {sec:gwfalconII_framework}. The resulting representation is then passed to the appropriate EW-ANN associated with the selected source class $s$ and cutoff index $i$, and the corresponding foreground probability is mapped to the ranking statistic $\mathcal{R}_s$ via Eq. (\ref{eq:ranking_statistic_network}).


Because the detector-level preprocessing and inference steps are identical to those of the single-detector implementation \cite{papigkiotis2026gw}, the computational cost per analysis step is expected to increase approximately linearly with the number of interferometers in the network. The additional cost associated with feature concatenation is negligible, so in practice the dominant overhead remains the loading and conditioning of the $44\,\mathrm{s}$ strain segments. As a consequence, under the assumptions considered here, the overall processing time required to preprocess the data, extract features, standardize the inputs, and evaluate the EW-ANNs remains well below the adopted $4\,\mathrm{s}$ stride. This keeps the present implementation compatible with low-latency operation.

\subsubsection{Representative BNS and NSBH trigger examples}

To demonstrate the operation of the network-based pipeline, we consider simulated data streams associated with the ET2+CE1 detector-network configuration. The first contains a GW170817-like BNS injection with detector-frame component masses $m_{1,\mathrm{det}}=1.46\,M_{\odot}$ and $m_{2,\mathrm{det}}=1.27\,M_{\odot}$, placed at a luminosity distance of $400\,\mathrm{Mpc}$. The second contains an NSBH signal with detector-frame masses $m_{1,\mathrm{det}}=10\,M_{\odot}$ and $m_{2,\mathrm{det}}=1.4\,M_{\odot}$ at a luminosity distance of $800\,\mathrm{Mpc}$. In each case, the detector data are processed using the sliding-window procedure described above, yielding a sequence of network feature vectors which are then evaluated by the complete family of EW-ANN models corresponding to the selected source class and the adopted frequency cutoffs.

\begin{figure*}[!thb] 
    \subfloat[BNS injected signal]{
    \includegraphics[width=0.50\textwidth]{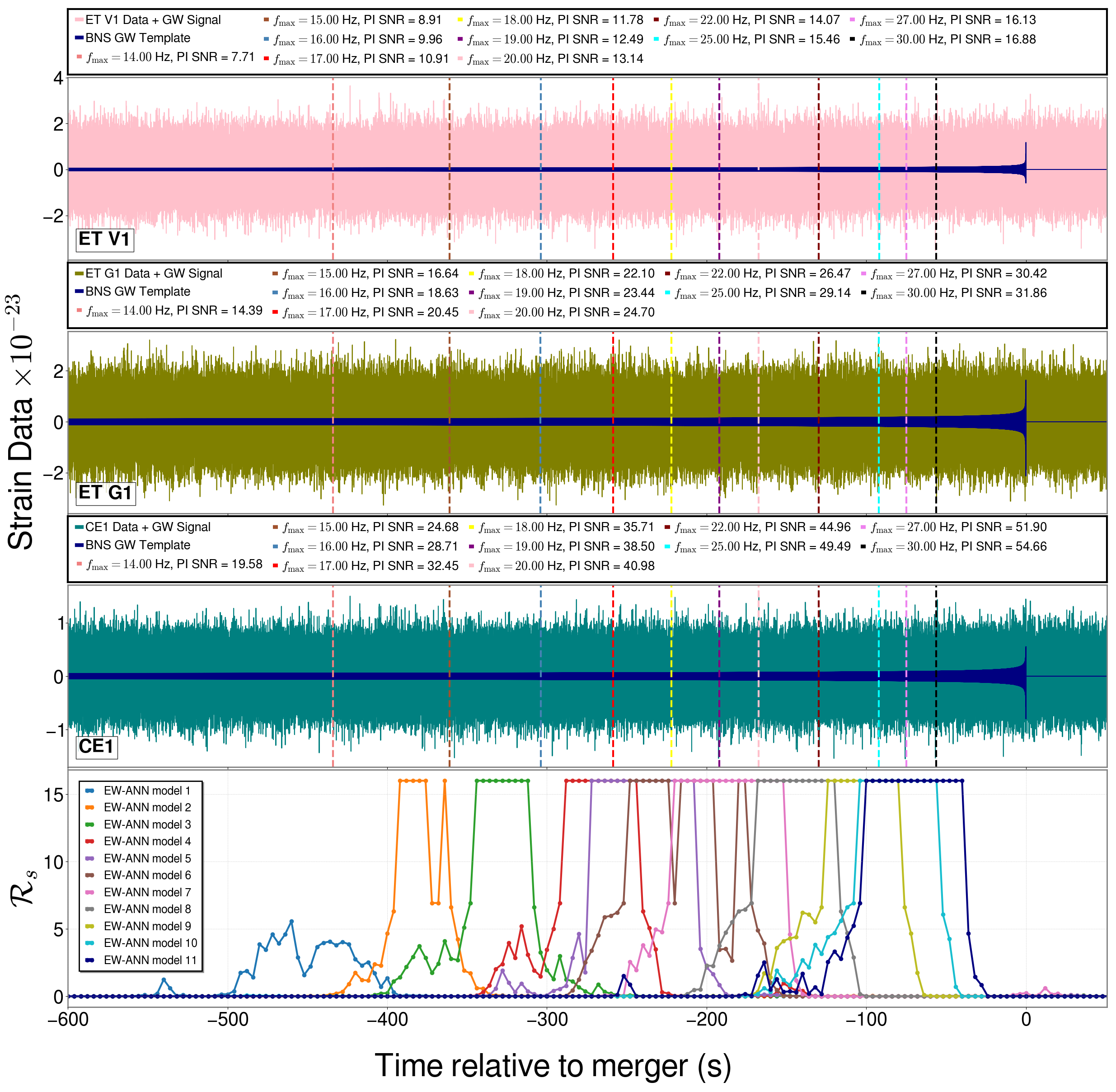}
    \label{fig:bns_example_waveform_plus_triggers}}
    \subfloat[NSBH injected signal]{
    \includegraphics[width=0.50\textwidth]{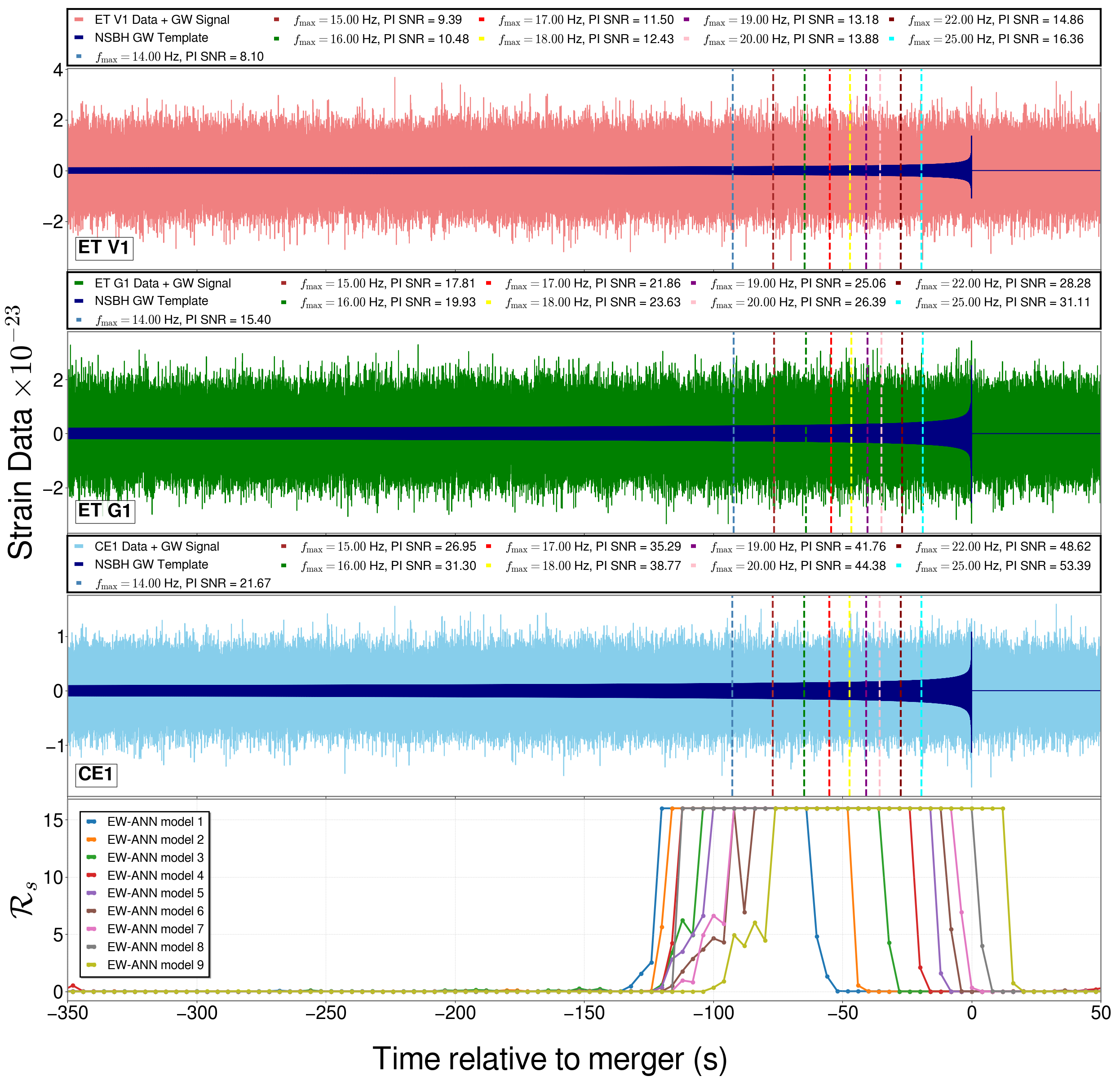}
    \label{fig:nsbh_example_waveform_plus_triggers}}\hfill
    \caption{\label{fig:network_trigger_examples} Representative low-latency trigger examples for the ET2+CE1 detector network. Top left panel: ET2+CE1 strain data containing an injected BNS signal with detector-frame component masses $m_{1,\mathrm{det}} = 1.46\, M_{\odot}$ and $m_{2,\mathrm{det}} = 1.27\, M_{\odot}$, located at a luminosity distance $d_L = 400\,\mathrm{Mpc}$. Top right panel: same, but for an injected NSBH signal with $m_{1,\mathrm{det}} = 10\, M_{\odot}$ and $m_{2,\mathrm{det}} = 1.4\, M_{\odot}$ at $d_L = 800\,\mathrm{Mpc}$. In both top panels, the colored dashed vertical lines mark the times, relative to merger, at which the waveform reaches the selected $f_{\mathrm{max}}$ values used in the analysis; the corresponding PI-SNR values are provided in the legends, and the coalescence time is at $t_c = 0\,\mathrm{s}$. Bottom left panel: evolution of the ranking statistic $\mathcal{R}_s$ across the sliding $4\,\mathrm{s}$ analysis windows for the BNS EW-ANN models. Bottom right panel: same, but for the NSBH EW-ANN models. In both cases, the simultaneous evaluation of the ANN model family on the network feature vectors illustrates the emergence of consistent early-warning activations as the signal approaches merger.}
\end{figure*}

In Fig. \ref{fig:network_trigger_examples}, the top-left and top-right panels display the simulated strain data from the detectors in the network, containing the injected BNS and NSBH signals, respectively. The common horizontal axis gives the time relative to the merger, while the colored dashed vertical lines indicate the instants at which the injected waveform reaches the selected $f_{\mathrm{max}}$ values; the associated PI-SNR values are reported in the legends. The bottom-left and bottom-right panels show the corresponding evolution of the ranking statistic $\mathcal{R}_s$ across the sliding analysis windows for the relevant EW-ANN models in the BNS and NSBH cases, respectively. Together, these panels provide a direct visualization of how early-warning triggers emerge from network data streams and how the family of EW-ANN classifiers responds as progressively more inspiral power enters each detector's band. For the BNS example, the earliest EW-ANN models, trained on the lowest-$f_{\mathrm{max}}$ datasets, begin to produce elevated values of $\mathcal{R}_s$ well before coalescence, while later models activate progressively closer to merger. In practice, the simultaneous or near-simultaneous activation of several BNS EW-ANN models over an extended interval constitutes a characteristic signature of a signal-containing data stream. For the NSBH example, the corresponding sequence of model activations becomes more compact in time, consistent with the signal's shorter in-band duration.

For the streaming examples discussed here, the persistence requirement introduced in Sec. \ref{sec:gwfalconII_framework} provides a practical trigger rule: an alert is issued only when at least one EW-ANN yields $5$ consecutive triggers with $\mathcal{R}_s>1$ (persistence criterion). With the adopted $4\,\mathrm{s}$ sliding step, this introduces an effective delay of $16\,\mathrm{s}$ between the first and fifth triggers in the sequence. This delay represents an adopted trade-off for suppressing isolated spurious activations and reducing the false-alarm rate. Because successive OTWs overlap strongly, the corresponding ranking-statistic evaluations are temporally correlated, so sustained sequences of above-threshold activations are more informative than isolated threshold crossings. As in the single-detector study of Ref. \cite{papigkiotis2026gw}, the earliest models, associated with the lowest $f_{\max}$ values, begin to produce elevated values of $\mathcal{R}_s$ well before coalescence for the BNS example and on a shorter pre-merger timescale for the NSBH case. In both cases, such sustained responses can appear before the signal reaches the nominal frequency cutoff associated with the corresponding OTW, indicating that the EW-ANNs can issue early-warning triggers while the accumulated PI SNR is still below the value quoted at that $f_{\mathrm{max}}$. Furthermore, subsequent models activate progressively closer to merger, generating overlapping sequences of high $\mathcal{R}_s$ responses that track the accumulation of inspiral signal power across the detector network.


Applying this persistence criterion, the alert condition is satisfied well before coalescence in both representative examples, with the EW-ANN model 1 producing the earliest network alert in each case. In the BNS example, the persistence requirement is first satisfied $476.00\,\mathrm{s}$ before merger; subsequent high-confidence activations from neighboring models then provide an internal consistency check of the GW candidate. In the NSBH example, the earliest alert is likewise produced by model 1 at $\Delta t = 112.00 \ \mathrm{s}$ before merger, with the corresponding sequence of activations being more compact in time than in the BNS case. In general, several adjacent EW-ANN models may satisfy the persistence condition within the same relatively short interval. In such cases, the resulting clustered activations are most naturally interpreted as a single joint early-warning notification rather than as independent alerts, as also discussed in the single-detector analysis of Ref.~\cite{papigkiotis2026gw}. At the same time, the multiplicity of such consistent triggers remains operationally useful, since it provides an internal sanity consistency check that the candidate is associated with a GW signal rather than with an isolated noise fluctuation.

In parallel, the EW-TM models provide a complementary timing interpretation of the early-warning triggers. For the representative BNS and NSBH injections discussed above, Table~\ref{tab:network_trigger_delta_t_examples} presents, for each activated EW-ANN model, the corresponding early-alert trigger time relative to coalescence, as obtained from the streaming analysis, together with the residual time to merger $\Delta t$ predicted by the associated EW-TM model. 


\begin{table*}[!thb]
\caption{\label{tab:network_trigger_delta_t_examples}
Alert times relative to coalescence and residual-time-to-merger estimates
for the representative ET2+CE1 network examples discussed in the text.
For each source class, the first row gives the early-warning (EW) alert time
at which the persistence criterion is satisfied. The subsequent rows report
the residual time to coalescence predicted by the corresponding EW-TM model,
$\Delta t_{\rm pred}$, together with the reference value
$\Delta t_{\rm orig}$ obtained directly from the waveform frequency evolution
at the associated $f_{\max}$. The absolute percentage error is defined as
$d_{\Delta t}
=100\%\left|\Delta t_{\rm orig}-\Delta t_{\rm pred}\right|/
\Delta t_{\rm orig}$.}
\centering
\begin{ruledtabular}
\begin{tabular}{lccccc}
\textbf{Source class}
& \textbf{Case}
& $\boldsymbol{f_{\max}}$ \textbf{[Hz]}
& $\boldsymbol{\Delta t_{\rm pred}}$ \textbf{[s]}
& $\boldsymbol{\Delta t_{\rm orig}}$ \textbf{[s]}
& $\boldsymbol{d_{\Delta t}}$ \textbf{[\%]} \\
\hline

\multirow{12}{*}{BNS}
& EW alert time & --- & $476.00$ & --- & --- \\
& Model 1  & $14$ & $435.13$ & $434.04$ & $0.25$ \\
& Model 2  & $15$ & $362.10$ & $361.07$ & $0.28$ \\
& Model 3  & $16$ & $304.69$ & $303.95$ & $0.24$ \\
& Model 4  & $17$ & $258.98$ & $258.54$ & $0.17$ \\
& Model 5  & $18$ & $222.37$ & $221.94$ & $0.19$ \\
& Model 6  & $19$ & $192.51$ & $192.07$ & $0.23$ \\
& Model 7  & $20$ & $167.87$ & $167.45$ & $0.25$ \\
& Model 8  & $22$ & $130.11$ & $129.73$ & $0.29$ \\
& Model 9  & $25$ & $92.46$  & $92.03$  & $0.46$ \\
& Model 10 & $27$ & $75.24$  & $74.82$  & $0.56$ \\
& Model 11 & $30$ & $56.70$  & $56.28$  & $0.74$ \\

\hline

\multirow{10}{*}{NSBH}
& EW alert time & --- & $112.00$ & --- & --- \\
& Model 1 & $14$ & $92.45$ & $92.62$ & $0.19$ \\
& Model 2 & $15$ & $76.74$ & $77.00$ & $0.34$ \\
& Model 3 & $16$ & $64.55$ & $64.75$ & $0.31$ \\
& Model 4 & $17$ & $54.83$ & $55.04$ & $0.37$ \\
& Model 5 & $18$ & $47.01$ & $47.22$ & $0.45$ \\
& Model 6 & $19$ & $40.63$ & $40.85$ & $0.54$ \\
& Model 7 & $20$ & $35.35$ & $35.57$ & $0.61$ \\
& Model 8 & $22$ & $27.26$ & $27.49$ & $0.84$ \\
& Model 9 & $25$ & $19.22$ & $19.47$ & $1.30$ \\

\end{tabular}
\end{ruledtabular}
\end{table*}

Because the EW-TM models are calibrated separately for specific $f_{\max}$ datasets, corresponding to distinct inspiral stages, the table links each triggering classifier to the merger-timescale estimate appropriate to that stage of the signal evolution. For the GW170817-like BNS example, the inferred trigger times and associated $\Delta t$ values span a comparatively broad interval, consistent with the longer in-band inspiral evolution of a low-mass binary. By contrast, for the NSBH example, both the trigger time and the corresponding residual-time estimates are systematically shorter and more tightly clustered toward merger, reflecting the more rapid inspiral progression of the higher-mass system through the detector band. In an operational setting, this would allow an initial significant early-warning alert to be supplemented with an approximate merger timescale estimate, while successively higher-$f_{\max}$ models would provide additional information connecting the remaining time to coalescence with the corresponding stages of the signal-frequency evolution.


\subsubsection{\label{sec:streaming_bg_calibration} False-alarm behavior of persistence-based triggering}


The representative BNS and NSBH examples discussed above illustrate the persistence-based triggering behavior of the network EW-ANN models when applied to overlapping OTWs extracted from continuous detector strain streams. The FAR curves obtained from independent, non-overlapping background network samples are presented in Appendix~\ref{app:independent_window_far}. These estimates are based on $2\times10^5$ background network samples per classifier, each comprising coincident $40\,\mathrm{s}$ OTWs, corresponding to approximately $92.6\,\mathrm{days}$ of effective background livetime per test dataset. Although these curves characterize the background response of individual EW-ANN evaluations, they do not directly determine the false-alarm rate associated with persistence-based triggering.

As demonstrated in Ref.~\cite{papigkiotis2026gw}, the corresponding FAR must be estimated by applying the same sliding-window and persistence procedure to continuous background-only data. Specifically, the background streams must be analyzed using overlapping $40\,\mathrm{s}$ OTWs, a $4\,\mathrm{s}$ stride, and the requirement of $k=5$ consecutive triggers with $\mathcal{R}_s>1$. Since successive OTWs overlap substantially, their ranking-statistic values are temporally correlated, and consecutive above-threshold responses forming the same persistent background event must be grouped accordingly. The FAR is then estimated by dividing the number of distinct persistent background events with an event-level mean ranking statistic $\langle\mathcal{R}_s\rangle$ equal to or exceeding a given threshold by the total analyzed background livetime.

For the representative BNS and NSBH examples, EW-ANN model~1 is the first classifier to satisfy the persistence criterion in both cases, yielding mean ranking statistics $\langle\mathcal{R}_s\rangle=2.47$ and $\langle\mathcal{R}_s\rangle=10.78$, respectively, over the corresponding sequences of five consecutive triggers. These values indicate strongly signal-like classifier responses, while their statistical significance must be assessed against the corresponding background distribution of persistent-event ranking statistics.

In an approximately one-year continuous background evaluation of the ET2+CE1 network, no persistent background events were observed for EW-ANN model~1 in either the BNS or NSBH analysis. Consequently, the available background livetime does not permit a nonzero empirical FAR to be resolved, and a longer background evaluation would be required to probe lower false-alarm rates. Under the adopted stationary-Gaussian-noise assumptions, this result is consistent with the potential of coincident multi-detector information to suppress spurious background responses. Furthermore, the FAR associated with a combined notification involving multiple EW-ANN models requires applying the corresponding multi-model triggering and clustering procedure to continuous background-only streams.

Although the representative ET2+CE1 BNS and NSBH trigger examples are based on individual source realizations, they illustrate the potential benefits of incorporating coincident multi-detector information into persistence-based early-warning triggering, complementing the single-detector analysis of Ref.~\cite{papigkiotis2026gw}. Together with the continuous-background evaluation discussed above, these results indicate promising network-level triggering and background-rejection behavior under the conditions considered. Nevertheless, the present FAR assessment should be interpreted as a baseline characterization, since it is based on idealized stationary Gaussian noise. Real data from next-generation GW observatories will also contain non-Gaussian transients, non-stationary noise fluctuations, and potentially correlated inter-detector noise artifacts that are not represented in the current simulations and
could increase the effective false-alarm rate. Extending the present background calibration to more realistic glitch populations, non-stationary mock data, and eventually ET/CE-like challenge datasets therefore remains an important step toward operational deployment. Overall, the present analysis provides a controlled assessment of the potential of network-based EW-ANN models for persistence-based early-warning triggering under the simulated conditions considered.

\section{\label{sec:summary_conclusions}Summary and Conclusions}

In this work, we introduced \texttt{GW-FALCON II}, an extension of our previously developed feature-driven deep-learning early-warning framework for coincident observations in networks of next-generation gravitational-wave detectors. The present analysis was motivated by the prospects for systematic pre-merger alerts from BNS and NSBH inspirals in ET and CE observatories, where improved low-frequency sensitivity is expected to provide substantial early-warning times before coalescence \cite{punturo2010einstein,hild2011sensitivity,maggiore2020science,abac2025science,abbott2017exploring,reitze2019cosmic,evans2021horizon,branchesi2023science,li2022exploring,hu2023rapid,sachdev2020early,tsutsui2022early,chan2018binary}. Building on the single-detector benchmark of Ref. \cite{papigkiotis2026gw}, we constructed synchronized multi-detector foreground and background datasets from partial-inspiral signal portions embedded in colored Gaussian noise generated from ET and CE design sensitivity curves. Each detector stream was mapped to a fixed-length feature representation using TSFEL \cite{barandas2020tsfel}, and the detector-specific feature representations were concatenated into network-level inputs for compact feed-forward ANNs.


Within this framework, we trained dedicated early-warning ANN classifiers (EW-ANNs) for representative two- and three-detector network configurations and for multiple inspiral stages characterized by different maximum instantaneous frequencies $f_{\mathrm{max}}$. Across all detector-network configurations examined, the resulting EW-ANN models achieved consistently strong performance for both CBC source classes. For the BNS case, the training- and test-set accuracies are better than $\sim 97\%$, while for NSBH they exceed $98\%$, with the best performance achieved for the three-detector ET+CE+CE configuration. 
For the three-detector configurations, the training- and test-set false-alarm probabilities lie in the $0.04\%$--$0.34\%$ range for BNS and the $0.01\%$--$0.17\%$ range for NSBH, indicating improved false-positive control relative to the corresponding two-detector cases. More generally, across all detector-network configurations, the BNS and NSBH EW-ANN models yield train and test set false-alarm probabilities below $1\%$. The close agreement between training and test metrics across all datasets further indicates that the proposed EW-ANN models generalize well within the simulated datasets and show no evidence of overfitting \cite{bishop2006pattern,goodfellow2016deep,lecun2015deep,prince2023understanding,papigkiotis2026gw}. The reported aggregate performance metrics therefore describe the behavior of the ANNs within the simulated source populations adopted in this study, providing a consistent evaluation over the explored parameter space and injection distributions.

The results also show a clear dependence of the classification performance on both the detector-network configuration and the inspiral stage retained in the observational time windows. 
As $f_{\mathrm{max}}$ increases, the corresponding OTWs sample progressively later and generally louder portions of the inspiral, providing more distinctive signal-related feature representations and generally improving signal--noise discrimination. This overall improvement is also reflected in the cumulative recovery analysis, where the number of correctly identified injections increases as the sequence progresses to higher $f_{\mathrm{max}}$ values.
Moreover, the cumulative found/missed distributions across the GW parameter space and across the sky show that the vast majority of injections in the examined test sets are successfully identified, while missed events tend to cluster in regions 
consistent with geometric projection effects that reduce the network antenna response and the corresponding network PI SNR 
\cite{schutz2011networks,klimenko2011localization,li2022exploring,li2024detection}.

To characterize the loudness dependence of the method more directly, we examined the detection efficiency as a function of the mean network PI SNR, including under an additional
per-network-sample false-alarm requirement of
$\mathrm{FAP}\leq1\%$. For both BNS and NSBH systems, the corresponding efficiency curves exhibit the expected sigmoidal behavior, transitioning from low efficiency at small network PI SNR to near-unity efficiency once the signal becomes sufficiently prominent in the data. Networks containing two CE detectors and three-detector ET+CE+CE configurations reach high efficiency at lower network PI SNR than the ET+CE cases, reflecting the cleaner and more informative feature representations available in these networks. 
In addition, the NSBH efficiency curves rise more steeply and saturate at lower network PI SNR values than the corresponding BNS curves, consistent with differences in signal amplitude and inspiral frequency evolution between the adopted source populations, which influence the signal content within the OTWs and the corresponding feature representations \cite{hild2011sensitivity,maggiore2020science, abac2025science,reitze2019cosmic, evans2021horizon,papigkiotis2026gw}.

The detection-efficiency results presented here can be placed in the context of previous matched-filter and ML-based early-warning studies, although direct quantitative comparisons are limited by differences in detector sensitivities and network configurations, source populations, PI-SNR definitions, and false-alarm criteria \cite{papigkiotis2026gw,baltus2021convolutional,baltus2022convolutional,martins2025improving,nitz2020gravitational,sachdev2020early,yu2021early}. From a computational perspective, \texttt{GW-FALCON II} retains a lightweight, feature-based inference architecture, employing compact feed-forward ANNs operating on fixed-length network-level feature vectors without requiring a template bank during inference. Nevertheless, a controlled comparison of detection sensitivity and end-to-end computational performance would require a common evaluation framework with consistent datasets, background calibration, and performance measures, following the general approach of standardized GW search benchmarks such as MLGWSC-1 \cite{schafer2023first}.

Beyond signal detection, we implemented a complementary early-warning time-to-merger ANN model (EW-TM) to estimate the residual time to coalescence from detector-frame chirp-mass information taken from the injected source parameters in the present evaluation. The corresponding mapping is calibrated for inspiral stages defined by the adopted waveform frequency cutoffs.  Across the BNS and NSBH datasets considered, the EW-TM models reproduce the calibrated $\Delta t(\mathcal{M}_{c,\mathrm{det}})$ relation with good agreement on the corresponding test sets. The median absolute relative errors remain below $1.41\%$ for BNS and $2.88\%$ for NSBH, while the central $90\%$ intervals remain bounded by $3.59\%$ and $10.25\%$, respectively. The largest absolute relative deviations reach $7.93\%$ for BNS and $19.27\%$ for NSBH, with the latter mainly reflecting broader error tails in the late NSBH models associated with shorter residual times before merger. These results indicate that the proposed regression models can provide reliable merger-time estimates over the detector-frame chirp-mass range and pre-merger timescales covered by the early-warning datasets. In this way, the overall framework extends the classification stage to a more complete early-warning workflow, in which an early-warning trigger candidate 
can be supplemented by a time-to-merger estimate~\cite{abbott2019low,chaudhary2024low,dax2025real}.


In a realistic low-latency setting, the output of the network-based EW-ANNs can be treated not only as a binary classification decision but also as a continuous ranking statistic whose operating point is determined through the corresponding false-alarm rate (FAR), estimated on extended background streams \cite{messick2017analysis,nitz2018rapid,cannon2021gstlal,usman2016pycbc,davies2020extending,nitz2022dfinstad,kumar2024optimized,koloniari2025new}. Synchronized sliding-window analyses of coincident detector data then provide a natural proof-of-concept setting for assessing the streaming behavior of the proposed method, while the persistence criterion employed in this work helps suppress isolated noise-induced activations. For the representative ET2+CE1 BNS and NSBH injections, the persistence criterion is satisfied
$476\,\mathrm{s}$ and $112\,\mathrm{s}$ before
coalescence, respectively, with EW-ANN model~1
producing the earliest alert in both cases.
These examples suggest that the suggested network-based EW-ANNs may provide early-warning alerts from tens to several hundred seconds before coalescence, depending on the source parameters, detector-network sensitivity, and adopted triggering criteria.

Unlike the individual-OTW FAR estimates obtained from $2\times10^5$ independent background network samples, corresponding to approximately $92.6\,\mathrm{days}$ per classifier, the persistence-based FAR is determined from distinct background events identified in continuous sliding-window data and normalized by the corresponding analyzed livetime. In the corresponding ET2+CE1 continuous-background evaluation, approximately one year of simulated noise-only data yielded no persistent background triggers for the EW-ANN model~1 in either the BNS or NSBH analysis. Although encouraging, this result does not imply a vanishing FAR, and longer background evaluations are necessary to place tighter constraints on the underlying persistent-trigger rate. This event-level background calibration follows the general approach adopted in established low-latency GW searches, while preserving the computational efficiency of the feature-based ANN inference framework  \cite{sachdev2019gstlal,biwer2019pycbc,hanna2020fast,adams2016low,aubin2021mbta,chu2022spiir,klimenko2016method,drago2021coherent,klimenko2021cwb}. This further supports the use of the proposed framework as a complementary approach for background-calibrated pre-merger triggering in future multimessenger applications \cite{sachdev2020early,tsutsui2022early,chan2018binary,li2022exploring,hu2023rapid,chaudhary2024low}. 

In parallel, the EW-TM regression stage shows that early-warning candidates can be augmented with residual-time-to-coalescence estimates across the inspiral stages defined by the adopted waveform frequency cutoffs, thereby broadening the practical utility of the pipeline for electromagnetic follow-up campaigns \cite{abbott2019low,chaudhary2024low,dax2025real}. For the representative ET2+CE1 BNS and NSBH examples, the corresponding EW-TM models yield absolute relative errors ranging from $0.17\%$ to $0.74\%$ and from $0.19\%$ to $1.30\%$, respectively, depending on the selected inspiral stage, as reported in Table~\ref{tab:network_trigger_delta_t_examples}.

Taken together, these results demonstrate that feature-based multi-detector deep-learning inference provides a robust and computationally efficient approach for joint early-warning detection and timing estimation in next-generation detector networks. The proposed framework remains modular and can be naturally extended to more realistic detector conditions, including non-Gaussian and non-stationary noise, site-dependent detector-noise configurations, richer waveform models including spin and tidal effects, and integration with external rapid parameter-estimation and sky-localization pipelines \cite{maggiore2020science,abac2025science,branchesi2023science,reitze2019cosmic,evans2021horizon,abbott2019low,chaudhary2024low,dax2025real}. Finally, extending the single-detector methodology of Ref. \cite{papigkiotis2026gw}, \texttt{GW-FALCON II} constitutes, to the best of our knowledge, the first deep-learning framework for early-warning BNS and NSBH detection in next-generation GW detector networks that integrates low-latency classification based on features extracted from strain time series properties with a dedicated residual-time-to-merger estimation stage within a unified pipeline.

\section*{\label{sec:acknowledgements} Acknowledgements}
G.~P. acknowledges financial support from the Hellenic Foundation for Research and Innovation (H.F.R.I.) under the 5th Call for H.F.R.I. PhD Fellowships (Fellowship No.~20450), as well as partial funding from the project “3rd Call for H.F.R.I. Research Projects to support Faculty Members and Researchers” (Project No.~26254). G.~V. and N.~S. also acknowledge funding from the same H.F.R.I. project (Project No.~26254). In addition, this publication is part of a project that has received funding from the European Union’s Horizon Europe Research and Innovation Programme under Grant Agreement No 101131928. The data collection and analysis were carried out at the Department of Physics, Aristotle University of Thessaloniki (AUTh), Greece. Training of the proposed deep-learning models was performed on the Department’s computational facilities. We gratefully acknowledge the AUTh IT Center for providing access to the university’s High-Performance Computing infrastructure, on which the results of this work were obtained. 


\section*{Data Availability}
Supplementary material is available in Ref. \cite{falconmaterial}. This includes the network PI SNR distributions, the sky maps of recovered and missed BNS and NSBH signals, as well as the detection-efficiency curves as a function of the Network PI SNR, and the EW-ANN FAP and FAR curves for the detector-network configurations not shown in the main text. For completeness, we also report the detection-efficiency curves evaluated as functions of both luminosity distance and chirp distance for all CBC source classes and detector-network configurations examined in this work. In any case, the BNS and NSBH datasets, the derived foreground/background feature representations, and the trained ANN weights that support the findings of this study are not publicly available. In each case, the trained model parameters $\theta^\star$ can be obtained from the authors upon reasonable request.

\appendix

\section{\label{app:ew_ann_training_properties} Training properties of EW-ANN models}

This subsection summarizes the training procedure adopted for the EW-ANN classifiers leading to the final parameter sets $\theta^{\star}$ discussed in the main text. In total, 140 ANN models were trained across all cases considered in this study. Table \ref{tab:multi_detector_train_specifics} collects the principal training hyperparameters and the corresponding learning strategy used in each case, including the batch size, the total number of epochs, and the learning-rate schedule.

\begin{table*}[!t]
\caption{\label{tab:multi_detector_train_specifics} 
Training hyperparameter settings for the multi-detector EW-ANN models. 
Each table element is given as $(B,\eta\times10^{-4},E)$, where $B$ denotes the batch size, $\eta$ the learning rate, and $E$ the number of training epochs.}
\centering
\resizebox{\textwidth}{!}{%
\begin{tabular}{c c | c | c | c | c | c | c | c}
\toprule
\textbf{Case} & \textbf{EW Model} & \textbf{ET1+CE1} & \textbf{ET1+CE2} & \textbf{ET2+CE1} & \textbf{ET2+CE2} & \textbf{CE1+CE2} & \textbf{ET1+CE1+CE2} & \textbf{ET2+CE1+CE2} \\
\midrule
\multirow{11}{*}{BNS}
& 1 & $(512,2.0,200)$ & $(512,2.0,200)$ & $(512,2.0,200)$ & $(512,2.5,200)$ & $(512,2.5,200)$ & $(512,2.0,200)$ & $(512,2.0,150)$ \\
& 2 & $(512,2.0,250)$ & $(512,2.0,200)$ & $(512,2.0,200)$ & $(512,2.0,200)$ & $(512,2.5,150)$ & $(512,2.0,200)$ & $(512,2.0,150)$ \\
& 3 & $(512,2.0,250)$ & $(512,2.0,200)$ & $(512,2.0,200)$ & $(512,2.0,150)$ & $(512,2.5,150)$ & $(512,2.0,200)$ & $(512,2.5,200)$ \\
& 4 & $(512,2.0,100)$ & $(512,2.0,100)$ & $(512,2.0,100)$ & $(512,2.0,100)$ & $(512,2.5,200)$ & $(512,2.0,100)$ & $(512,2.5,100)$ \\
& 5 & $(512,2.0,100)$ & $(512,2.0,100)$ & $(512,2.0,100)$ & $(512,2.0,100)$ & $(512,2.5,200)$ & $(512,2.5,200)$ & $(512,2.0,100)$ \\
& 6 & $(512,2.0,100)$ & $(512,2.0,100)$ & $(512,2.0,100)$ & $(512,2.0,100)$ & $(512,2.5,200)$ & $(512,2.5,200)$ & $(512,2.0,100)$ \\
& 7 & $(512,2.5,200)$ & $(512,2.0,100)$ & $(1024,1.0,300)$ & $(512,2.0,100)$ & $(512,2.5,200)$ & $(512,2.0,100)$ & $(512,2.0,100)$ \\
& 8 & $(512,2.5,150)$ & $(512,2.0,150)$ & $(512,2.0,150)$ & $(512,2.0,100)$ & $(512,2.5,200)$ & $(512,2.0,100)$ & $(512,2.0,100)$ \\
& 9 & $(512,2.0,100)$ & $(512,2.0,100)$ & $(512,2.0,150)$ & $(512,2.0,150)$ & $(512,2.5,200)$ & $(512,2.0,100)$ & $(512,2.5,200)$ \\
& 10 & $(1024,2.0,100)$ & $(512,2.5,200)$ & $(512,1.5,200)$ & $(512,2.0,200)$ & $(512,2.5,200)$ & $(512,2.0,100)$ & $(512,2.0,100)$ \\
& 11 & $(512,1.5,150)$ & $(512,2.0,100)$ & $(512,1.5,300)$ & $(512,2.0,150)$ & $(512,2.5,200)$ & $(512,2.0,100)$ & $(512,2.0,100)$ \\
\midrule
\multirow{9}{*}{NSBH}
& 1 & $(512,1.5,200)$ & $(512,2.0,200)$ & $(512,1.5,100)$ & $(512,2.0,200)$ & $(512,2.0,100)$ & $(512,2.0,250)$ & $(512,2.0,200)$ \\
& 2 & $(512,1.5,250)$ & $(512,2.0,200)$ & $(512,1.5,100)$ & $(512,2.0,200)$ & $(512,2.0,250)$ & $(512,2.0,250)$ & $(512,2.0,200)$ \\
& 3 & $(512,1.5,250)$ & $(512,2.0,200)$ & $(512,1.5,200)$ & $(512,2.0,200)$ & $(512,2.0,150)$ & $(512,2.0,250)$ & $(512,2.0,200)$ \\
& 4 & $(512,1.5,150)$ & $(512,2.0,150)$ & $(512,1.5,100)$ & $(512,2.0,100)$ & $(512,2.0,100)$ & $(512,2.0,150)$ & $(512,2.0,100)$ \\
& 5 & $(512,1.5,150)$ & $(512,2.0,150)$ & $(512,1.5,100)$ & $(512,2.0,100)$ & $(512,2.0,100)$ & $(512,2.0,100)$ & $(512,2.0,100)$ \\
& 6 & $(512,2.0,200)$ & $(512,2.0,150)$ & $(1024,2.0,150)$ & $(512,1.5,150)$ & $(512,2.0,100)$ & $(512,2.0,150)$ & $(512,2.0,100)$ \\
& 7 & $(512,2.0,150) $ & $(512,2.0,200)$ & $(512,2.0,100)$ & $(512,1.5,200)$ & $(512,2.0,100)$ & $(512,2.0,150)$ & $(512,2.0,100)$ \\
& 8 & $(512,2.0,150)$ & $(512,2.0,150)$ & $(1024,2.0,100)$ & $(512,2.0,150)$ & $(512,2.0,100)$ & $(512,2.0,150)$ & $(512,2.0,100)$ \\
& 9 & $(512,2.0,150)$ & $(512,2.0,200)$ & $(1024,2.0,150)$ & $(512,2.0,100)$ &$(512,2.0,150)$ & $(512,2.0,150)$ & $(512,2.0,100)$ \\
\bottomrule
\end{tabular}%
}
\end{table*}

\section{\label{app:eval_Meas_class} Classification evaluation measures}

In this subsection, Tables \ref{tab:detector_dataset_metrics_BNS} and \ref{tab:detector_dataset_metrics_NSBH} report the values of the classification measures used in this work to assess the performance and robustness of the EW-ANN models on the training and test sets for BNS and NSBH early-warning alerts investigation.

\begin{table*}[!t]
\caption{\label{tab:detector_dataset_metrics_BNS}
Overall classification performance of the EW-ANN models for each detector-network configuration and dataset considered in the BNS early-warning analysis. For each detector-network--dataset combination, a separate EW-ANN is trained, and its performance on the training and test sets is reported using the classification measures adopted in this work. In all cases, a decision threshold of $p=0.5$ is applied to the ANN-predicted foreground probability to determine the corresponding class assignments.}

  \centering
  \footnotesize
  \setlength{\tabcolsep}{3.5pt}
  \renewcommand{\arraystretch}{0.95}
  
  \resizebox{\textwidth}{!}{%
  \begin{tabular}{c|c|c|cc|cc|cc|cc|cc|cc|cc|cc}
    \toprule
    \multirow{2}{*}{Detector Network}& \multirow{2}{*}{Dataset Train and}& \multirow{2}{*}{EW-ANN}&
    \multicolumn{2}{c}{Accuracy [\%]} &
    \multicolumn{2}{c}{Precision [\%]} &
    \multicolumn{2}{c}{Recall [\%]} &
    \multicolumn{2}{c}{F1-score [\%]} &
    \multicolumn{2}{c}{Specificity [\%]} &
    \multicolumn{2}{c}{MCC [\%]} &
    \multicolumn{2}{c}{FAP [\%]} &
    \multicolumn{2}{c}{FDR [\%]} \\
    \cmidrule(lr){4-5}
    \cmidrule(lr){6-7}
    \cmidrule(lr){8-9}
    \cmidrule(lr){10-11}
    \cmidrule(lr){12-13}
    \cmidrule(lr){14-15}
    \cmidrule(lr){16-17}
    \cmidrule(lr){18-19}
    &Test Subsets&
    & Train & Test    
    & Train & Test    
    & Train & Test    
    & Train & Test    
    & Train & Test    
    & Train & Test    
    & Train & Test    
    & Train & Test    
    \\
    \midrule
    \multirow{11}{*}{ET1+CE1}
      & $\mathcal{D}_{\mathrm{net},1}$ & model 1 & 98.05 & 97.86 & 99.37 & 99.15 & 96.71 & 96.55 & 98.02 & 97.84 & 99.39 & 99.18 & 96.13 & 95.76 & 0.61 & 0.82 & 0.63 & 0.86 \\
      & $\mathcal{D}_{\mathrm{net},2}$ & model 2 & 98.24 & 98.08 & 99.46 & 99.29 & 96.99 & 96.86 & 98.21 & 98.06 & 99.48 & 99.30 & 96.50 & 96.20 & 0.52 & 0.70 & 0.55 & 0.71 \\
      & $\mathcal{D}_{\mathrm{net},3}$ & model 3 & 98.47 & 98.28 & 99.47 & 99.26  & 97.46 & 97.28 & 98.46 & 98.26 & 99.48 & 99.28 & 96.96 & 96.58 & 0.52 & 0.72 & 0.53 & 0.74 \\
      & $\mathcal{D}_{\mathrm{net},4}$ & model 4 & 98.61 & 98.54 & 99.57 & 99.50 & 97.64 & 97.57 & 98.60 & 98.52 & 99.58 & 99.51 & 97.24 & 97.09 & 0.42& 0.49 & 0.43 & 0.50 \\
      & $\mathcal{D}_{\mathrm{net},5}$ & model 5 & 98.74 & 98.64& 99.55 & 99.45& 97.91& 97.82& 98.72& 98.63& 99.56& 99.46& 97.48& 97.29& 0.44& 0.54& 0.45& 0.55\\
      & $\mathcal{D}_{\mathrm{net},6}$ & model 6 &98.85& 98.75&99.61& 99.50&98.08& 98.00& 98.84 & 98.74&99.62& 99.51& 97.71& 97.52 &0.38& 0.49&0.39& 0.50\\
      & $\mathcal{D}_{\mathrm{net},7}$ & model 7 & 98.94 & 98.82 & 99.66 & 98.54 & 98.21 & 98.09 & 98.93& 98.81& 99.66 & 99.55 & 97.88 & 97.65 & 0.34 & 0.44 &0.34 & 0.45\\
      & $\mathcal{D}_{\mathrm{net},8}$ & model 8 & 98.92 & 98.83 & 99.67 & 99.57 & 98.17 & 98.09& 98.91 & 98.83& 99.67 & 99.58 & 97.86 & 97.68 & 0.33& 0.42&0.33 &0.43 \\
      & $\mathcal{D}_{\mathrm{net},9}$ & model 9 & 99.11 & 99.02 & 99.73 & 99.68 & 98.49 & 98.36 & 99.10 & 99.01 & 99.73 & 99.68 & 98.23 & 98.05 & 0.27 & 0.32 & 0.27 & 0.32\\
      & $\mathcal{D}_{\mathrm{net},10}$ & model 10 & 99.10 & 99.03 & 99.76 & 99.68& 98.44 & 98.38 & 99.09 & 99.03 & 99.76 & 99.69 & 98.21 & 98.07& 0.24 & 0.31& 0.24 & 0.32\\
      & $\mathcal{D}_{\mathrm{net},11}$ & model 11 & 99.10 & 99.02& 99.76& 99.67& 98.44& 98.36 & 99.09& 99.01 & 99.76& 99.67& 98.21 & 98.04& 0.24&0.33&0.24&0.33 \\
    \midrule
    \multirow{11}{*}{ET1+CE2}
      & $\mathcal{D}_{\mathrm{net},1}$ & model 1 & 97.99 & 97.79 & 99.37 & 99.20 & 96.58 & 96.36 & 97.96 & 97.76 & 99.39 & 99.23 & 96.01 & 95.62 & 0.61 & 0.77 & 0.63 & 0.80 \\
      & $\mathcal{D}_{\mathrm{net},2}$ & model 2 & 98.19 & 98.03 & 99.51 & 99.34  & 96.87 & 96.71 & 98.17 & 98.01 & 99.52 & 99.36 & 96.42 & 96.10 & 0.48 & 0.64 & 0.49 & 0.66 \\
      & $\mathcal{D}_{\mathrm{net},3}$ & model 3 & 98.42 & 98.23 & 99.38 & 99.22 &97.44 & 97.23 & 98.40 & 98.22 & 99.40 & 99.24 & 96.85 & 96.49 & 0.60 & 0.76 & 0.62 & 0.78 \\
      
      & $\mathcal{D}_{\mathrm{net},4}$ & model 4 &98.60& 98.50&99.62& 99.55&97.58& 97.45& 98.59& 98.48& 99.63& 99.56& 97.23& 97.02& 0.37& 0.44& 0.38& 0.45\\
      & $\mathcal{D}_{\mathrm{net},5}$ & model 5 & 98.73 & 98.63& 99.63& 99.55& 97.82 & 97.71& 98.72& 98.62& 99.64 & 99.56& 97.48 & 97.29& 0.36& 0.44& 0.37&0.45 \\
      & $\mathcal{D}_{\mathrm{net},6}$ & model 6 & 98.82 & 98.69& 99.55 & 99.42& 98.08 & 97.96 & 98.81 & 98.68& 99.56 &99.43 & 97.65 & 97.40 & 0.44 & 0.57& 0.45 & 0.58\\
      & $\mathcal{D}_{\mathrm{net},7}$ & model 7 & 98.88 & 98.78 & 99.65 & 99.57 & 98.10& 97.99& 98.87 & 98.77& 99.66& 99.57& 97.77& 97.58& 0.34& 0.43& 0.35&0.43 \\
      & $\mathcal{D}_{\mathrm{net},8}$ & model 8 & 98.87& 98.80& 99.64& 99.57& 98.10& 98.02& 98.86& 98.79& 99.64& 99.58& 97.76& 97.61& 0.36& 0.42& 0.36&0.43\\
      & $\mathcal{D}_{\mathrm{net},9}$ & model 9 & 99.08& 98.98& 99.78& 98.72& 98.37& 98.24& 99.07& 98.97& 99.79& 99.72&98.16 & 97.97& 0.21& 0.28& 0.22&0.28 \\
      & $\mathcal{D}_{\mathrm{net},10}$ & model 10 & 99.13& 99.00& 99.69& 99.60& 98.56& 98.40& 99.12& 98.99& 99.70& 99.60 & 98.26 & 98.01& 0.30& 0.40& 0.31 & 0.40 \\
      & $\mathcal{D}_{\mathrm{net},11}$ & model 11 & 99.08& 99.00& 99.73& 99.66& 98.43& 98.34& 99.08& 98.99& 99.74& 99.66& 98.17 & 98.01& 0.26& 0.34& 0.27&0.34 \\
    \midrule
    \multirow{11}{*}{ET2+CE1}
      & $\mathcal{D}_{\mathrm{net},1}$ & model 1 & 98.06 & 97.98 & 99.39 & 99.30 & 96.71 & 96.65 & 98.03 & 97.95 & 99.41 & 99.31 & 96.16 & 96.00 & 0.59 & 0.69 & 0.61 & 0.70 \\
      & $\mathcal{D}_{\mathrm{net},2}$ & model 2 & 98.23 & 98.11 & 99.51 & 99.39 & 96.93& 96.82 & 98.20 & 98.08 & 99.52 & 99.40 & 96.48 & 96.25 & 0.48 & 0.60 & 0.49 & 0.61 \\
      & $\mathcal{D}_{\mathrm{net},3}$ & model 3 & 98.46 & 98.34 & 99.56 & 99.44 & 97.34 & 97.23 & 98.44 & 98.32 & 99.57 & 99.46 & 96.94 & 96.71 & 0.43 & 0.54 & 0.44 & 0.56 \\
      & $\mathcal{D}_{\mathrm{net},4}$ & model 4 & 98.66& 98.60& 99.54& 99.47& 97.78& 97.72& 98.65& 98.59& 99.55& 99.48&97.34 & 97.22 & 0.45 & 0.52& 0.46&0.53 \\
      & $\mathcal{D}_{\mathrm{net},5}$ & model 5 & 98.79&  98.71& 99.62& 99.54& 97.95& 97.87& 98.78& 98.70& 99.63& 99.54&99.59 & 97.43& 0.37& 0.46& 0.38&0.46 \\
      & $\mathcal{D}_{\mathrm{net},6}$ & model 6 & 98.87& 98.81& 99.69& 99.62& 98.05& 98.00& 98.86& 98.80& 99.70& 99.62&97.76 & 97.63 & 0.30& 0.38& 0.31&0.38 \\
      & $\mathcal{D}_{\mathrm{net},7}$ & model 7 & 98.96& 98.89& 99.67& 99.60& 98.24& 98.17& 98.95& 98.88& 99.67& 99.61&97.92 & 97.78& 0.33& 0.39& 0.33&0.40 \\
      & $\mathcal{D}_{\mathrm{net},8}$ & model 8 & 98.92& 98.85& 99.71& 99.65& 98.12 & 98.04& 98.91 & 98.84& 99.72& 99.66 &97.85 & 97.72 & 0.28& 0.34& 0.29&0.35 \\
      & $\mathcal{D}_{\mathrm{net},9}$ & model 9 & 99.14& 99.07& 99.73& 99.66& 98.54& 98.47& 99.13& 99.06& 99.73& 99.66&98.28 & 98.14& 0.27& 0.34& 0.27&0.34 \\
      & $\mathcal{D}_{\mathrm{net},10}$ & model 10 & 99.18& 99.08& 99.80& 99.71 & 98.55& 98.44& 99.17& 99.08& 99.81& 99.72 & 98.37 & 98.17& 0.19& 0.28& 0.20&0.29 \\
      & $\mathcal{D}_{\mathrm{net},11}$ & model 11 & 99.16& 99.07 & 99.76 & 99.71& 98.53 & 98.43& 99.15& 99.06& 99.79& 99.71&98.33 & 98.15& 0.21 & 0.29& 0.21&0.29 \\
    \midrule
    \multirow{11}{*}{ET2+CE2}
      & $\mathcal{D}_{\mathrm{net},1}$ & model 1 & 97.99 & 97.87 & 99.44 & 99.35 & 96.53 & 96.37 & 97.96 & 97.84 & 99.46 & 99.47 & 96.03 & 95.78 & 0.54 & 0.63 & 0.56 & 0.65 \\
      & $\mathcal{D}_{\mathrm{net},2}$ & model 2 & 98.19 & 98.09 & 99.46 & 99.37 & 96.90 & 96.79 & 98.17 & 98.06 & 99.47 & 99.39 & 96.41 & 96.21 & 0.53 & 0.61 & 0.54 & 0.63 \\
      & $\mathcal{D}_{\mathrm{net},3}$ & model 3 & 98.40 & 98.28 & 99.56 & 99.46  & 97.23 & 97.09 & 98.38 & 98.26 & 99.57 & 99.48 & 96.83 & 96.59 & 0.43 & 0.52 & 0.44 & 0.54 \\
      & $\mathcal{D}_{\mathrm{net},4}$ & model 4 & 98.63& 98.53& 99.51& 99.43& 97.75& 97.62& 98.62& 98.52& 99.52& 99.44&97.28 & 97.09& 0.48& 0.56& 0.49&0.57 \\
      & $\mathcal{D}_{\mathrm{net},5}$ & model 5 & 98.76& 98.66& 99.67& 99.57& 97.85& 97.74& 98.75 & 98.65 & 99.68 & 99.58& 97.54 & 97.34& 0.32& 0.42& 0.33&0.43 \\
      & $\mathcal{D}_{\mathrm{net},6}$ & model 6 & 98.83 & 98.75& 99.59& 99.54& 98.05& 97.95& 98.82& 98.74& 99.60& 99.54& 97.66 & 97.51& 0.40& 0.46& 0.41& 0.46\\
      & $\mathcal{D}_{\mathrm{net},7}$ & model 7 & 98.92 & 98.84 & 99.66 & 99.60& 98.17 & 98.07& 98.91 & 98.83 & 99.67 & 99.61& 97.84 & 97.69& 0.33 & 0.39& 0.34&0.40 \\
      & $\mathcal{D}_{\mathrm{net},8}$ & model 8 & 98.88 & 98.83& 99.66& 99.62& 98.10& 98.03& 98.87& 98.82& 99.67& 99.63& 97.78 & 97.67& 0.33& 0.37& 0.34&0.38 \\
      & $\mathcal{D}_{\mathrm{net},9}$ & model 9 & 99.09& 99.00& 99.72& 99.64& 98.47& 98.36& 99.09 & 98.99& 99.72 & 99.64&98.20 & 98.01& 0.28& 0.36& 0.28&0.36 \\
      & $\mathcal{D}_{\mathrm{net},10}$ & model 10 & 99.12& 99.04& 99.76& 99.69& 98.47& 98.39& 99.11& 99.04& 99.76& 99.69&98.24 & 98.10& 0.24& 0.31& 0.24&0.31 \\
      & $\mathcal{D}_{\mathrm{net},11}$ & model 11 & 99.11& 99.02& 99.75& 99.68& 98.47& 98.36& 99.11& 99.02& 99.76& 99.69&98.23 & 98.05& 0.24& 0.31& 0.25&0.32 \\

    \midrule
    \multirow{11}{*}{CE2+CE1}
      & $\mathcal{D}_{\mathrm{net},1}$ & model 1 &  98.42 & 98.35 & 99.56 & 99.51 & 97.27 & 97.19 & 98.40 & 98.33 & 99.57 & 99.52 & 96.87 & 96.73 & 0.43 & 0.48 & 0.44 & 0.49 \\
      & $\mathcal{D}_{\mathrm{net},2}$ & model 2 & 98.72 & 98.67 & 99.71 & 99.68 & 97.74 & 97.65 & 98.71 & 98.65 & 99.71 & 99.68 & 97.47 & 97.36 & 0.29 & 0.32 & 0.29 & 0.32 \\
      & $\mathcal{D}_{\mathrm{net},3}$ & model 3 & 98.90 & 98.85 & 99.73 & 99.74 & 98.06 & 97.95 & 98.89 & 97.71 & 99.74 & 99.74 & 97.81 & 97.71 & 0.26 & 0.26 & 0.27 & 0.26 \\
      & $\mathcal{D}_{\mathrm{net},4}$ & model 4 & 99.03 & 98.99& 99.78& 99.74& 98.28& 98.23& 99.02& 98.98& 99.78& 99.75&98.07 & 97.99& 0.21& 0.25& 0.22&0.26 \\
      & $\mathcal{D}_{\mathrm{net},5}$ & model 5 & 99.10&  99.06& 99.71&  99.70& 98.49& 98.42& 99.09& 99.05& 99.71& 99.70& 98.20& 98.12& 0.29& 0.30& 0.29&0.30 \\
      & $\mathcal{D}_{\mathrm{net},6}$ & model 6 & 99.16& 99.13& 99.78& 99.76& 98.54& 98.49& 99.16& 99.12& 99.78& 99.77& 98.33 & 98.26& 0.22& 0.23& 0.22&0.24 \\
      & $\mathcal{D}_{\mathrm{net},7}$ & model 7 & 99.20& 99.16& 99.83& 99.80& 98.56& 98.51& 99.19& 99.16& 99.83& 99.81&98.40 & 98.33& 0.17& 0.19& 0.17&0.20 \\
      & $\mathcal{D}_{\mathrm{net},8}$ & model 8 & 99.24& 99.21& 99.86& 99.84& 98.62& 98.58& 99.24& 99.21& 99.87& 99.85&98.49 & 98.43& 0.13& 0.15& 0.14&0.16 \\
      & $\mathcal{D}_{\mathrm{net},9}$ & model 9 &99.29& 99.26& 99.80& 99.78& 98.77& 98.73& 99.28& 99.25& 99.80& 99.79& 98.58& 98.52& 0.20& 0.21& 0.20&0.22\\
      & $\mathcal{D}_{\mathrm{net},10}$ & model 10 & 99.28& 99.25& 99.82& 99.80& 98.73& 98.70& 99.27& 99.25& 99.83& 99.80&98.56 & 98.50& 0.18& 0.20& 0.18& 0.20\\
      & $\mathcal{D}_{\mathrm{net},11}$ & model 11 & 99.29& 99.26& 99.84& 99.82& 98.74& 98.70& 99.28& 99.26& 99.84& 99.83& 98.58 & 98.53& 0.16& 0.17& 0.16&0.18\\

    \midrule
    \multirow{11}{*}{ET1 + CE1 + CE2}
      & $\mathcal{D}_{\mathrm{net},1}$ & model 1 & 99.15 & 99.02 & 99.79 & 99.67 & 98.51 & 98.37 & 99.15  &  99.01 & 99.79 & 99.67 & 98.31 & 98.04 & 0.21 & 0.33 & 0.21 & 0.33 \\
      & $\mathcal{D}_{\mathrm{net},2}$ & model 2 & 99.32 & 99.14 & 99.83 & 99.66 & 98.80 & 98.63 & 99.31 & 99.14 & 99.83 & 99.66 & 98.64 & 98.29 & 0.17 & 0.34 & 0.17 & 0.34 \\
      & $\mathcal{D}_{\mathrm{net},3}$ & model 3 & 99.42 & 99.28 & 99.85 &99.70  & 99.00& 98.86 & 99.42 & 99.28 & 99.85 & 99.70 & 98.85 & 98.56 & 0.15 & 0.30 & 0.15 & 0.30 \\    
      & $\mathcal{D}_{\mathrm{net},4}$ & model 4 & 99.50& 99.43& 99.84& 99.78& 99.15 & 99.07& 99.49& 99.42& 99.84& 99.78&98.99 & 98.85& 0.16& 0.22& 0.16&0.22 \\
      & $\mathcal{D}_{\mathrm{net},5}$ & model 5 & 99.61& 99.48& 99.92& 99.81& 99.29& 99.14& 99.60 & 99.47& 99.92& 99.81 & 99.21 & 98.95& 0.08& 0.19& 0.08&0.19 \\
      & $\mathcal{D}_{\mathrm{net},6}$ & model 6 & 99.65& 99.52& 99.93& 99.81& 99.37& 99.22& 99.65& 99.52& 99.94& 99.81 & 99.31 & 99.03& 0.06& 0.19& 0.07&0.19 \\
      & $\mathcal{D}_{\mathrm{net},7}$ & model 7 & 99.64& 99.53& 99.94& 99.86& 99.34& 99.21& 99.64& 99.53& 99.94& 99.86&99.28 & 99.07& 0.06& 0.14& 0.06&0.14 \\
      & $\mathcal{D}_{\mathrm{net},8}$ & model 8 & 99.66& 99.57& 99.90& 99.81& 99.43& 99.33& 99.66& 99.57& 99.90& 99.81& 99.33 & 99.14& 0.10 & 0.18& 0.10&0.19 \\
      & $\mathcal{D}_{\mathrm{net},9}$ & model 9 & 99.73& 99.65& 99.95& 99.90& 99.50& 99.40& 99.73& 99.65& 99.95& 99.90& 99.45 & 99.30& 0.05& 0.10& 0.05&0.10 \\
      & $\mathcal{D}_{\mathrm{net},10}$ & model 10 & 99.73& 99.65& 99.95& 99.89& 99.51& 99.41& 99.73& 99.65& 99.95& 99.90& 99.46 & 99.31& 0.05& 0.10& 0.05& 0.11\\
      & $\mathcal{D}_{\mathrm{net},11}$ & model 11 & 99.73& 99.63& 99.96& 99.88& 99.50& 99.38& 99.73& 99.63& 99.96& 99.88 & 99.46 & 99.27& 0.04& 0.12& 0.04& 0.12\\

    \midrule
    \multirow{11}{*}{ET2 + CE1 + CE2}
      & $\mathcal{D}_{\mathrm{net},1}$ & model 1 & 99.15 & 99.07 & 99.82 & 99.75 & 98.49 & 98.39 & 99.15 & 99.07 & 99.82 & 99.75 & 98.32 & 98.15 & 0.18 & 0.25 & 0.18 & 0.25 \\
      & $\mathcal{D}_{\mathrm{net},2}$ & model 2 & 99.30 & 99.18 & 99.83 & 99.72 & 98.77& 98.63 & 99.30 & 99.18 & 99.83 & 99.72 & 98.61 & 98.36 & 0.17 & 0.28 & 0.17 & 0.28 \\
      & $\mathcal{D}_{\mathrm{net},3}$ & model 3 & 99.42 & 99.33 & 99.86 &99.77  & 98.97 & 98.88 & 99.41 & 99.32 & 99.87 & 99.78 & 98.84 & 98.66 & 0.14 & 0.22 & 0.14 & 0.23 \\    
      & $\mathcal{D}_{\mathrm{net},4}$ & model 4 & 99.53 & 99.46 & 99.89 & 99.84 & 99.18 & 99.08& 99.53 & 99.46 & 99.89 & 99.84 & 99.07 & 98.92& 0.11& 0.16& 0.11&0.16 \\
      & $\mathcal{D}_{\mathrm{net},5}$ & model 5 & 99.57 & 99.50 & 99.89 & 99.83 & 99.25 & 99.18& 99.57 & 99.50 & 99.89 & 99.83 & 99.15 & 99.01& 0.11 & 0.17& 0.11 &0.17 \\
      & $\mathcal{D}_{\mathrm{net},6}$ & model 6 & 99.62 & 99.55 & 99.91 & 99.86 & 99.32 & 99.24 & 99.62 & 99.55 & 99.91 & 99.86 & 99.24 & 99.11 & 0.09 & 0.14 & 0.09 & 0.14 \\
      & $\mathcal{D}_{\mathrm{net},7}$ & model 7 & 99.65 & 99.59 & 99.92 & 99.86 & 99.38 & 99.32 & 99.65 & 99.59 & 99.92 & 99.86& 99.31& 99.18& 0.08 & 0.14 & 0.08 & 0.14\\
      & $\mathcal{D}_{\mathrm{net},8}$ & model 8 & 99.65 & 99.60& 99.92 & 99.88& 99.38 & 99.32& 99.65 & 99.60& 99.92 & 99.88& 99.31 & 99.20& 0.08 & 0.12& 0.08& 0.12\\
      & $\mathcal{D}_{\mathrm{net},9}$ & model 9 & 99.73 & 99.67 & 99.96 & 99.91 & 99.51 & 99.44 & 99.73 & 99.67 & 99.96 & 99.91 & 99.46 & 99.35 & 0.04 & 0.09& 0.04 & 0.09\\
      & $\mathcal{D}_{\mathrm{net},10}$ & model 10 & 99.75 & 99.68 & 99.95 & 99.90 & 99.55 & 99.46& 99.75& 99.68& 99.95& 99.90 & 99.50 & 99.35 & 0.05& 0.10& 0.05&0.10 \\
      & $\mathcal{D}_{\mathrm{net},11}$ & model 11 & 99.75& 99.68 & 99.95& 99.89 & 99.54 & 99.46& 99.75 & 99.68 & 99.95 & 99.89 & 99.49 & 99.36& 0.05 & 0.10 & 0.05 & 0.11\\
    \bottomrule
    
  \end{tabular}
  }
\end{table*}

\begin{table*}[!t]
\caption{\label{tab:detector_dataset_metrics_NSBH}
Same as Table \ref{tab:detector_dataset_metrics_BNS}, for the EW-ANN classifiers used in the NSBH early-warning analysis.}

  \centering
  \resizebox{\textwidth}{!}{%
  \begin{tabular}{c|c|c|cc|cc|cc|cc|cc|cc|cc|cc}
    \toprule
    \multirow{2}{*}{Detector Network}& \multirow{2}{*}{Dataset Train and}& \multirow{2}{*}{EW-ANN}&
    \multicolumn{2}{c}{Accuracy [\%]} &
    \multicolumn{2}{c}{Precision [\%]} &
    \multicolumn{2}{c}{Recall [\%]} &
    \multicolumn{2}{c}{F1-score [\%]} &
    \multicolumn{2}{c}{Specificity [\%]} &
    \multicolumn{2}{c}{MCC [\%]} &
    \multicolumn{2}{c}{FAP [\%]} &
    \multicolumn{2}{c}{FDR [\%]} \\
    \cmidrule(lr){4-5}
    \cmidrule(lr){6-7}
    \cmidrule(lr){8-9}
    \cmidrule(lr){10-11}
    \cmidrule(lr){12-13}
    \cmidrule(lr){14-15}
    \cmidrule(lr){16-17}
    \cmidrule(lr){18-19}
    &Test Subsets&
    & Train & Test    
    & Train & Test    
    & Train & Test    
    & Train & Test    
    & Train & Test    
    & Train & Test    
    & Train & Test    
    & Train & Test    
    \\
    \midrule
    \multirow{9}{*}{ET1+CE1}
      & $\mathcal{D}_{\mathrm{net},1}$ & model 1 & 98.76 & 98.68 & 99.73 & 99.66 & 97.79 & 97.69 & 98.75  & 98.67 & 99.74 & 99.67 & 97.55 & 97.38 & 0.26 & 0.33 & 0.27 & 0.34 \\
      & $\mathcal{D}_{\mathrm{net},2}$ & model 2 & 98.98 & 98.89 & 99.77 & 99.69 & 98.18 & 98.08 & 98.97 & 98.88 & 99.77 & 99.70 & 97.97 &97.79  & 0.23 & 0.30 & 0.23 & 0.31 \\
      & $\mathcal{D}_{\mathrm{net},3}$ & model 3 & 99.13 & 98.97 & 99.75 & 99.60 & 98.50& 98.33 & 99.12 & 98.96 & 99.75 & 99.60 & 98.26 & 97.94 & 0.25 & 0.40 & 0.25 & 0.40 \\    
       & $\mathcal{D}_{\mathrm{net},4}$ & model 4 & 99.20 & 99.11 & 99.80 & 99.73 & 98.59 & 98.49 & 99.19 & 99.10 & 99.81 & 99.73 & 98.40 & 98.23 & 0.19 & 0.27 & 0.20 & 0.27 \\
       & $\mathcal{D}_{\mathrm{net},5}$ & model 5 & 99.29 & 99.19 & 99.84 & 99.75 & 98.73 &  98.64 & 99.28 & 99.19 &  99.84 & 99.75 & 98.58 & 98.40 & 0.16 & 0.25 & 0.16 & 0.25 \\
       & $\mathcal{D}_{\mathrm{net},6}$ & model 6 & 99.33 & 99.26 & 99.85 & 99.77 & 98.81 & 98.74 & 99.33 & 99.25 &  99.85 & 99.77 & 98.67 & 98.52 & 0.15 & 0.23 & 0.15 & 0.23 \\
       & $\mathcal{D}_{\mathrm{net},7}$ & model 7 & 99.38 & 99.30 & 99.84 & 99.77 & 98.92 & 98.82 & 99.38 & 99.29 &  99.84 & 99.78 & 98.77 & 98.60 & 0.16 & 0.22 & 0.16 & 0.23 \\
       & $\mathcal{D}_{\mathrm{net},8}$ & model 8 & 99.43 & 99.35 & 99.87 & 99.79 & 98.98 &  98.90 & 99.42 & 99.34 & 99.87 & 99.79 & 98.85 & 98.69 & 0.13 & 0.21 & 0.13 & 0.21 \\
       & $\mathcal{D}_{\mathrm{net},9}$ & model 9 & 99.51 & 99.43 & 99.88 & 99.81 & 99.14 & 99.06 & 99.51 & 99.43 & 99.88 & 99.81 & 99.02 & 98.87 & 0.12 & 0.19 & 0.12 & 0.19 \\
    \midrule
    \multirow{9}{*}{ET1+CE2}
      & $\mathcal{D}_{\mathrm{net},1}$ & model 1 & 98.76 & 98.62 & 99.73 & 99.62 & 97.79 & 97.61 & 98.75 & 98.61 & 99.73 & 99.63 & 97.54 & 97.26 & 0.27 & 0.37 & 0.27 & 0.38 \\
      & $\mathcal{D}_{\mathrm{net},2}$ & model 2 & 98.96 & 98.82 & 99.78 & 99.67 & 98.14 & 97.97 & 98.95 & 98.81 & 99.78 & 99.67 & 97.93 & 97.66 & 0.22 & 0.33 & 0.22 & 0.33 \\
      & $\mathcal{D}_{\mathrm{net},3}$ & model 3 & 99.06 & 98.95 & 99.80 & 99.72 & 98.30 & 98.16 & 99.05 & 98.94 & 99.81 & 99.73 & 98.12 & 97.90 & 0.19 & 0.27 & 0.20 & 0.28 \\    
       & $\mathcal{D}_{\mathrm{net},4}$ & model 4 & 99.16 & 99.08 & 99.86 & 99.78 & 98.46 & 98.37 & 99.15 & 99.07 & 99.86 & 99.78 & 98.33 & 98.16 & 0.14 & 0.22 & 0.14 & 0.22 \\
       & $\mathcal{D}_{\mathrm{net},5}$ & model 5 & 99.27 & 99.18 & 99.86 & 99.77 & 98.69 &  98.58 & 99.27 & 99.17 & 99.86 & 99.77 & 98.56 & 98.36 & 0.14 & 0.23 & 0.14 & 0.23 \\
       & $\mathcal{D}_{\mathrm{net},6}$ & model 6 & 99.32 & 99.24 & 99.80 & 99.72 & 98.84 & 98.76  & 99.32 & 99.23 & 99.80 & 99.72 & 98.65 & 98.48 & 0.20 & 0.28 & 0.20 & 0.28 \\
       & $\mathcal{D}_{\mathrm{net},7}$ & model 7 & 99.37 & 99.28 & 99.89 & 99.81 & 98.85 & 98.74 & 99.37 & 99.27 & 99.89 & 99.81 & 98.75 & 98.56 & 0.11 & 0.19 & 0.11 & 0.19 \\
       & $\mathcal{D}_{\mathrm{net},8}$ & model 8 & 99.37 & 99.31 & 99.92 & 99.86 & 98.82 & 98.75 & 99.37 & 99.30 & 99.92 & 99.86 & 98.75 & 98.62 & 0.08 & 0.14 & 0.08 & 0.14 \\
       & $\mathcal{D}_{\mathrm{net},9}$ & model 9 & 99.46 & 99.41 & 99.94 & 99.89 & 98.99 & 98.92 & 99.46 & 99.40 & 99.94 & 99.89 & 98.93 & 98.82 & 0.06 & 0.11 & 0.06 & 0.11 \\
    \midrule
    \multirow{9}{*}{ET2+CE1}
      & $\mathcal{D}_{\mathrm{net},1}$ & model 1 & 98.87 & 98.79 & 99.70 & 99.62 & 98.03 & 97.95 & 98.86 & 98.78 & 99.70 & 99.63 & 97.75 & 97.59 & 0.30 & 0.37 & 0.30 & 0.38 \\
      & $\mathcal{D}_{\mathrm{net},2}$ & model 2 & 99.04 & 98.96 & 99.76 & 99.66 & 98.32 & 98.26 & 99.04 & 98.96 & 99.77 & 99.67 & 98.10 & 97.94 & 0.23 & 0.33 & 0.24 & 0.34 \\
      & $\mathcal{D}_{\mathrm{net},3}$ & model 3 & 99.13 & 99.05 & 99.77 & 99.68 & 98.48 & 98.42 & 99.12 & 99.05 & 99.78 & 99.68 & 98.26 & 98.11 & 0.22 & 0.32 & 0.23 & 0.32 \\    
       & $\mathcal{D}_{\mathrm{net},4}$ & model 4 & 99.22 & 99.18 & 99.85 & 99.79 & 98.58 & 98.56 & 99.21 & 99.17 & 99.85 & 99.79 & 98.45 & 98.36 & 0.15 & 0.21 & 0.15 & 0.21 \\
       & $\mathcal{D}_{\mathrm{net},5}$ & model 5 & 99.28 & 99.25 & 99.87 & 99.83 & 98.70 &98.67  & 99.28 & 99.24 & 99.87 & 99.83 & 98.58 & 98.50 & 0.13 & 0.17 & 0.13 & 0.17 \\
       & $\mathcal{D}_{\mathrm{net},6}$ & model 6 & 99.36 & 99.33 & 99.81 & 99.76 & 98.91 & 98.88 & 99.36 & 99.32 & 99.81 & 99.77 & 98.72 & 98.65 & 0.19 & 0.23 & 0.19 & 0.24 \\
       & $\mathcal{D}_{\mathrm{net},7}$ & model 7 & 99.40 & 99.37 & 99.84 & 99.82 & 98.95 & 98.93 & 99.40 & 99.37 & 99.84 & 99.82 & 98.80 & 98.75 & 0.16 & 0.18 & 0.16 & 0.18 \\
       & $\mathcal{D}_{\mathrm{net},8}$ & model 8 & 99.41 & 99.38 & 99.90 & 99.87 & 98.93 & 98.89 & 99.41 & 99.38 & 99.90 & 99.87 & 98.83 & 98.76 & 0.10 & 0.13 & 0.10 & 0.13 \\
       & $\mathcal{D}_{\mathrm{net},9}$ & model 9 & 99.52 & 99.48 & 99.90 & 99.85 & 99.14 & 99.11 & 99.52 & 99.48 & 99.90 & 99.85 & 99.04 & 98.97 & 0.10 & 0.15 & 0.10 & 0.15 \\
    \midrule
    \multirow{9}{*}{ET2+CE2}
      & $\mathcal{D}_{\mathrm{net},1}$ & model 1 & 98.82 & 98.74 & 99.74 & 99.67 & 97.89 & 97.80  & 98.81 & 98.73  & 99.75  & 99.68 & 97.65  & 97.49 & 0.25 & 0.32 & 0.25 & 0.33 \\
      & $\mathcal{D}_{\mathrm{net},2}$ & model 2 & 98.99 & 98.89 & 99.80 & 99.72 & 98.18 & 98.05 & 98.98 & 98.88 & 99.81 & 99.73 & 98.00  & 99.79 & 0.19 & 0.27 & 0.20 & 0.28 \\
      & $\mathcal{D}_{\mathrm{net},3}$ & model 3 & 99.09 & 99.01 & 99.78 & 99.71 & 98.41 & 98.30 & 99.09 & 99.00 & 99.78 & 99.71 & 98.20 & 98.03 & 0.22 & 0.29 & 0.22 & 0.29 \\    
       & $\mathcal{D}_{\mathrm{net},4}$ & model 4 & 99.19 & 99.12 & 99.78 & 99.72 & 98.59 & 98.51 & 99.18 & 99.11 & 99.78 & 99.72 & 98.38 & 98.24 & 0.22 & 0.28 & 0.22 & 0.28 \\
       & $\mathcal{D}_{\mathrm{net},5}$ & model 5 & 99.27 & 99.23 & 99.83 & 99.80 & 98.71 & 98.65 & 99.26 & 99.23 & 99.83 & 99.81 & 98.54 & 98.47 & 0.17 & 0.19 & 0.17 & 0.20 \\
       & $\mathcal{D}_{\mathrm{net},6}$ & model 6 & 99.32 & 99.27 & 99.87 & 99.84 & 98.76 & 98.71 & 99.31 & 99.27 & 99.88 & 99.84 & 98.64 & 98.56 & 0.12 & 0.16 & 0.13 & 0.16 \\
       & $\mathcal{D}_{\mathrm{net},7}$ & model 7 & 99.39 & 99.31 & 99.75 & 99.68 & 99.02 & 98.94 & 99.38 & 99.31 & 99.75 & 99.68 & 98.78 & 98.62 & 0.25 & 0.32 & 0.25 & 0.32 \\
       & $\mathcal{D}_{\mathrm{net},8}$ & model 8 & 99.41 & 99.36 & 99.89 & 99.85 & 98.93 & 98.87 & 99.41 & 99.36 & 99.89 & 99.85 & 98.83 & 98.72 & 0.11 & 0.15 & 0.11 & 0.15 \\
       & $\mathcal{D}_{\mathrm{net},9}$ & model 9 & 99.49 & 99.44 & 99.89 & 99.83 & 99.09 & 99.04 & 99.49 & 99.43 & 99.89 & 99.83 & 98.98 & 98.88 & 0.11 & 0.17 & 0.11 & 0.17 \\
    \midrule
    \multirow{9}{*}{CE1+CE2}
      & $\mathcal{D}_{\mathrm{net},1}$ & model 1 & 98.92 & 98.87 & 99.73 & 99.71 &98.10 & 98.03 & 98.91 & 98.86 & 99.73 & 99.71 & 97.84 & 97.75 & 0.27 & 0.29 & 0.27 & 0.29 \\
      & $\mathcal{D}_{\mathrm{net},2}$ & model 2 & 99.15 & 99.11 & 99.88 & 99.85 & 98.42 & 98.36 & 99.15 & 99.10 & 99.88 & 99.85 & 98.31 & 98.22 & 0.12& 0.15 & 0.12 & 0.15 \\
      & $\mathcal{D}_{\mathrm{net},3}$ & model 3 & 99.29 & 99.25 & 99.82 & 99.80 & 98.76 & 98.70  & 99.29 & 99.25 & 99.83 & 99.80 & 98.59 & 98.51 & 0.18 & 0.20 & 0.18 & 0.20 \\    
       & $\mathcal{D}_{\mathrm{net},4}$ & model 4 & 99.37 & 99.34 & 99.87 & 99.85 & 98.87 & 98.84 & 99.37 & 99.34 & 99.87 & 99.85 & 98.75 & 98.69 & 0.13 & 0.15 & 0.13 & 0.15 \\
       & $\mathcal{D}_{\mathrm{net},5}$ & model 5 & 99.42 & 99.41 & 99.90 & 99.89 & 98.94 & 98.92 & 99.42 & 99.40 & 99.90 & 99.89 & 98.85 & 98.82 & 0.10 & 0.11 & 0.10 & 0.11 \\
       & $\mathcal{D}_{\mathrm{net},6}$ & model 6 & 99.46 & 99.45 & 99.91 & 99.89 & 99.02 & 99.00 & 99.46 & 99.45 & 99.91 & 99.90 & 98.93 & 98.90 & 0.09 & 0.10 & 0.09 & 0.11 \\
       & $\mathcal{D}_{\mathrm{net},7}$ & model 7 & 99.49 & 99.47 & 99.87 & 99.85 & 99.11 & 99.09 & 99.49 & 99.47 & 99.87 & 99.85 & 98.99 & 98.94 & 0.13 & 0.15 & 0.13 & 0.15 \\
       & $\mathcal{D}_{\mathrm{net},8}$ & model 8 & 99.52 & 99.52 & 99.95 & 99.94 & 99.09 & 99.09 & 99.52 & 99.51 & 99.95 & 99.94 & 99.04 & 99.04 & 0.05 & 0.06 & 0.05 & 0.06 \\
       & $\mathcal{D}_{\mathrm{net},9}$ & model 9 & 99.56 & 99.54 & 99.94 & 99.54 & 99.17 & 99.14 & 99.55 & 99.54 & 99.94 & 99.94 & 99.11 & 99.08 & 0.06 & 0.06 & 0.06 & 0.06 \\
    \midrule
    \multirow{9}{*}{ET1 + CE1 + CE2}
      & $\mathcal{D}_{\mathrm{net},1}$ & model 1 & 99.57 & 99.44 & 99.92 & 99.83 & 99.21 & 99.05 & 99.57 & 99.44 & 99.92 & 99.83 & 99.14 & 98.88 & 0.08 & 0.17 & 0.08 & 0.17 \\
      & $\mathcal{D}_{\mathrm{net},2}$ & model 2 & 99.69 & 99.58 & 99.96 & 99.86 & 99.42 & 99.28 & 99.69 & 99.57 & 99.96 & 99.87 & 99.38 & 99.15 & 0.04 & 0.13 & 0.04 & 0.14 \\
      & $\mathcal{D}_{\mathrm{net},3}$ & model 3 & 99.73 & 99.64 & 99.96 &  99.89 & 99.51 & 99.38 & 99.73 & 99.63 & 99.96 & 99.89 & 99.46 & 99.27 & 0.04 & 0.11 & 0.04 & 0.11 \\    
       & $\mathcal{D}_{\mathrm{net},4}$ & model 4 & 99.78 & 99.70 & 99.96 & 99.90 & 99.60 & 99.49 & 99.78 & 99.70 & 99.96 & 99.90 & 99.66 & 99.39 & 0.04 & 0.10 & 0.04 & 0.10 \\
       & $\mathcal{D}_{\mathrm{net},5}$ & model 5 & 99.80 & 99.75 & 99.98 & 99.95 & 99.63 & 99.55 & 99.80 & 99.75 & 99.98 & 99.95 & 99.61 & 99.50 & 0.02 & 0.05 & 0.02 & 0.05 \\
       & $\mathcal{D}_{\mathrm{net},6}$ & model 6 & 99.81 & 99.76 & 99.99 & 99.95 & 99.64 & 99.56 & 99.81 & 99.76 & 99.99 & 99.95 & 99.63 & 99.52 & 0.01 & 0.05 & 0.01 & 0.05 \\
       & $\mathcal{D}_{\mathrm{net},7}$ & model 7 & 99.85 & 99.78 & 99.96 & 99.89 & 99.75 & 99.66 & 99.85 & 99.77 & 99.96 & 99.89 & 99.71 & 99.55 & 0.04 & 0.11 & 0.04 & 0.11 \\
       & $\mathcal{D}_{\mathrm{net},8}$ & model 8 & 99.86 & 99.80 & 99.98 & 99.94 & 99.74 &99.65  & 99.86 & 99.79 &  99.98 & 99.94 & 99.72 & 99.59 & 0.02 & 0.06 & 0.02 & 0.06 \\
       & $\mathcal{D}_{\mathrm{net},9}$ & model 9 & 99.87 & 99.82 & 99.99 & 99.97 & 99.75 & 99.67 & 99.87 & 99.82 & 99.99 & 99.97 & 99.74 & 99.64 & 0.01 & 0.03 & 0.01 & 0.03 \\
    \midrule
    \multirow{9}{*}{ET2 + CE1 + CE2}
      & $\mathcal{D}_{\mathrm{net},1}$ & model 1 & 99.61 & 99.50 & 99.91 & 99.83 & 99.30& 99.17 & 99.60 & 99.50 & 99.91 & 99.83 & 99.21 & 99.00 & 0.09& 0.17 & 0.09 & 0.17 \\
      & $\mathcal{D}_{\mathrm{net},2}$ & model 2 & 99.70 & 99.62 & 99.95 & 99.89 & 99.46& 99.34 & 99.70 & 99.61 & 99.95 & 99.89 & 99.41 & 99.23 & 0.05 & 0.11 & 0.05 & 0.11 \\
      & $\mathcal{D}_{\mathrm{net},3}$ & model 3 & 99.74 & 99.68 & 99.96 & 99.91 & 99.53 & 99.46 & 99.74 & 99.68 & 99.96 & 99.91 & 99.48 & 99.37 & 0.04 & 0.09 & 0.04 & 0.09 \\    
       & $\mathcal{D}_{\mathrm{net},4}$ & model 4 & 99.79 & 99.72 & 99.94 & 99.89 & 99.64 & 99.56 & 99.79 & 99.72 & 99.94 & 99.89 & 99.58 & 99.45 & 0.06 & 0.11 & 0.06 & 0.11 \\
       & $\mathcal{D}_{\mathrm{net},5}$ & model 5 & 99.81 & 99.76 & 99.98 & 99.95 & 99.64 & 99.58 & 99.81 & 99.76 & 99.98 & 99.95 & 99.61 & 99.53  & 0.02 & 0.05 & 0.02 & 0.05 \\
       & $\mathcal{D}_{\mathrm{net},6}$ & model 6 & 99.83 & 99.79 & 99.98 & 99.96 & 99.68 & 99.63 & 99.83 & 99.79 & 99.98 & 99.96 & 99.66 & 99.59 & 0.02 & 0.04 & 0.02 & 0.04 \\
       & $\mathcal{D}_{\mathrm{net},7}$ & model 7 & 99.86 & 99.80 & 99.97 & 99.92 & 99.75 & 99.68 & 99.86 & 99.80 & 99.97 & 99.92 & 99.71 & 99.60 & 0.03 & 0.08 & 0.03 & 0.08 \\
       & $\mathcal{D}_{\mathrm{net},8}$ & model 8 & 99.85 & 99.82 & 99.98 & 99.96 & 99.72 &  99.67 & 99.85 & 99.82 & 99.98 & 99.96 & 99.70 & 99.63 & 0.02 & 0.04 & 0.02 & 0.04 \\
       & $\mathcal{D}_{\mathrm{net},9}$ & model 9 & 99.88 & 99.84 & 99.99 & 99.96 & 99.78 & 99.72 & 99.88 & 99.84 & 99.99 & 99.96 & 99.77 & 99.68 & 0.01 & 0.04 & 0.01 & 0.04 \\
    \bottomrule
    
  \end{tabular}
  }
\end{table*}

\section{\label{app:independent_window_far} False-alarm behavior of individual network OTWs}

In this section, we provide a complementary characterization of the background response of the network EW-ANN models using the ranking statistic $\mathcal{R}_s$ introduced in Sec.~\ref{sec:ranking_far_fap_defs}. For each classifier, the analysis is performed on $2\times10^5$ independent, non-overlapping noise-only network samples, each comprising coincident OTWs of duration
$\Delta t_{\mathrm{OTW}}=40\,\mathrm{s}$. The corresponding effective background observation time is $T_{\mathrm{obs}}\simeq8\times10^6\,\mathrm{s}$, or approximately $92.6\,\mathrm{days}$ per classifier. The resulting FAR estimates therefore characterize individual network-classifier responses under the stationary-Gaussian-noise assumptions adopted in this work.

\begin{figure*}[!thb]
    \centering
    \subfloat[\label{fig:ETVG_CEH_FAR_BNS} $\mathrm{FAR}$ vs $\mathrm{R}_s$ for BNS EW-ANN models]{%
        \includegraphics[width=0.50\textwidth]{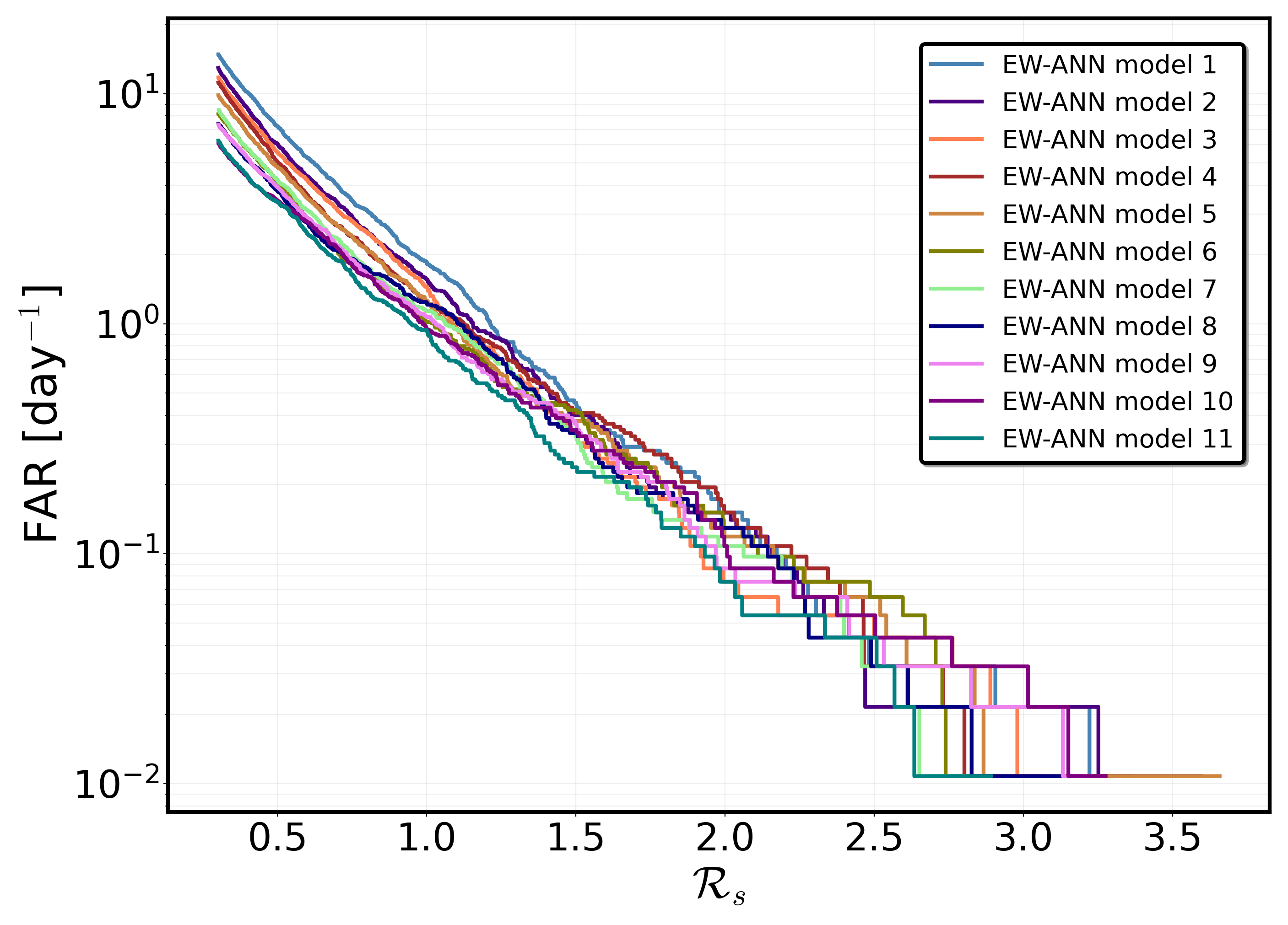}}
    \subfloat[$\mathrm{FAR}$ vs $\mathrm{R}_s$ for NSBH EW-ANN models]{%
        \includegraphics[width=0.50\textwidth]{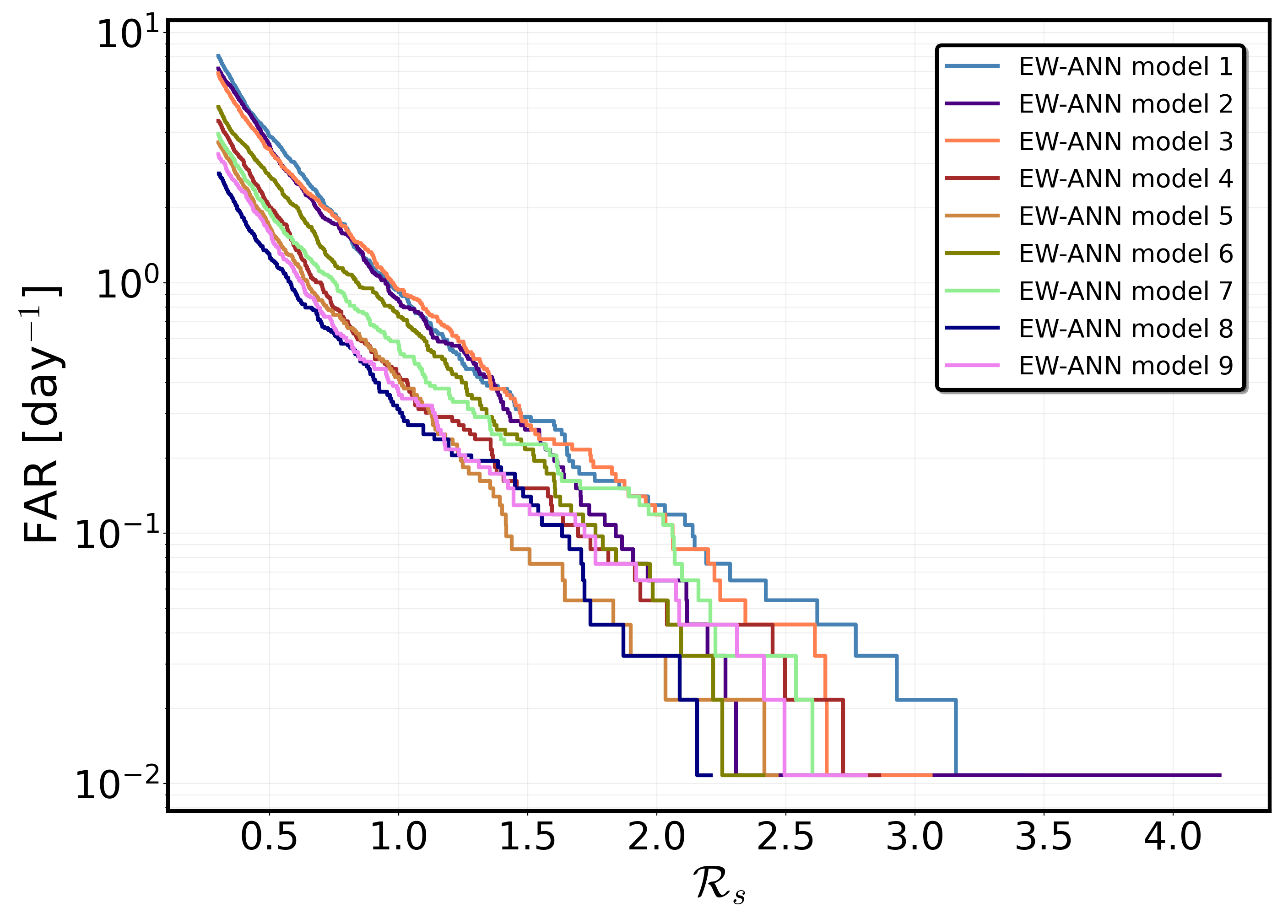}
        \label{fig:ETVG_CEH_FAR_NSBH}}
    \caption{\label{fig:network_FAR_examples} 
    False-alarm rate as a function of the ranking statistic $\mathcal{R}_s$ for the ET2+CE1 network EW-ANN models, evaluated using independent, non-overlapping noise-only network OTWs. The left panel corresponds to the BNS EW-ANN models and the right panel to the NSBH EW-ANN models. For both source classes, $\mathrm{FAR}$ decreases rapidly with increasing $\mathcal{R}_s$, while at high thresholds the curves become step-like due to the finite number of background samples. At sufficiently large $\mathcal{R}_s$, noise-only responses become increasingly rare in the analyzed background, leading to a decrease in the estimated FAR. The smallest nonzero FAR corresponds to a single above-threshold background sample within the available observation time. At higher thresholds, the absence of above-threshold background samples reflects the limited background statistics and does not imply a vanishing underlying false-alarm rate. 
    }
\end{figure*}

Figure~\ref{fig:network_FAR_examples} presents the corresponding FAR curves as a function of
$\mathcal{R}_s$ for the ET2+CE1 network, with the BNS results shown in the left panel and the NSBH results in the right panel. For the other detector-network configurations considered, we provide the corresponding EW-ANN FAR curves as supplementary material in Ref.~\cite{falconmaterial}. For both CBC source classes, the estimated FAR decreases rapidly with increasing $\mathcal{R}_s$, spanning several orders of magnitude. At higher thresholds, the curves show step-like behavior due to the finite number of background samples. For the BNS case, the inter-model spread is more pronounced at intermediate and moderately high ranking-statistic values, whereas the NSBH curves remain more tightly clustered over most of the plotted range.

As follows from Eq.~(\ref{eq:network_fap_far_relation}), the per-network-sample FAP and FAR differ
only by a constant normalization for the independent, non-overlapping network OTWs considered here. Consequently, the two measures exhibit the same dependence on the ranking-statistic threshold, and the FAR curves in Fig.~\ref{fig:network_FAR_examples} also characterize the corresponding FAP behavior after a constant rescaling. The smallest nonzero FAR resolvable with the adopted background duration corresponds to a single above-threshold network sample, yielding approximately $1.08\times10^{-2}\,\mathrm{day}^{-1}$. At thresholds where no background samples are observed, the empirical FAR is zero, although this does not imply a vanishing underlying false-alarm rate. These independent-window estimates should be distinguished from the false-alarm early warning rate of persistence-based triggering in overlapping detector streams, discussed in Sec.~\ref{sec:streaming_bg_calibration}.

\section{\label{app:eval_meas_reg} Regression evaluation measures}

For completeness, this subsection reports the regression evaluation measures used to assess the performance and generalization of the EW-TM ANN models in the BNS and NSBH time-to-merger analyses. The corresponding training and test values are listed in Tables \ref{tab:bns_ewtm_regression_metrics} and \ref{tab:nsbh_ewtm_regression_metrics}, respectively.

\begin{table*}[!t]
\caption{\label{tab:bns_ewtm_regression_metrics}
Overall regression performance of the eleven EW-TM ANN models used in the BNS early-warning time-to-merger analysis. For each model, the training and test values of the regression evaluation measures adopted in this work are reported.}
\centering
\resizebox{\textwidth}{!}{%
\begin{tabular}{c|cc|cc|cc|cc|cc|cc|cc}
\toprule
\multirow{2}{*}{EW-TM ANN} 
& \multicolumn{2}{c|}{MAE $\times 10^{-1}$} 
& \multicolumn{2}{c|}{MRE} 
& \multicolumn{2}{c|}{MSE $\times 10^{-1}$} 
& \multicolumn{2}{c|}{$d_{\max}$ [\%]} 
& \multicolumn{2}{c|}{MAPE$\times 10^{-3}$[\%]} 
& \multicolumn{2}{c|}{ExpVar $\times 10^{-2}$} 
& \multicolumn{2}{c}{$R^2$ $\times 10^{-2}$} \\
\cmidrule(lr){2-3}
\cmidrule(lr){4-5}
\cmidrule(lr){6-7}
\cmidrule(lr){8-9}
\cmidrule(lr){10-11}
\cmidrule(lr){12-13}
\cmidrule(lr){14-15}
& Train & Test
& Train & Test
& Train & Test
& Train & Test
& Train & Test
& Train & Test
& Train & Test \\
\midrule
Model 1 & 36.612 & 36.415 & 50.235 & 48.036 & 275.981 & 271.982 &  7.92 & 7.30 & 14.665 &14.615 &99.689  & 99.691 & 99.689 & 99.691 \\
Model 2 & 30.865 & 30.872 & 41.589 & 43.125 & 198.384 &  199.040 & 7.85  & 7.36 & 14.834 & 14.824& 99.681 & 99.681 & 99.681 &  99.681\\
Model 3 & 26.087 & 26.099 & 36.276 & 34.899 & 141.360 & 141.424 & 7.60  & 7.93 & 14.920 & 14.915 & 99.680 & 99.681 & 99.680  & 99.681 \\
Model 4 & 4.098 & 4.104 & 15.030 & 6.198 & 2.270 & 2.273 &  5.61 & 2.90 & 3.363 & 3.364 & 99.993 & 99.993 & 99.993 & 99.993 \\
Model 5 & 4.009 & 4.014 &  9.049 & 5.483 & 2.088 & 2.091 & 6.39 & 2.71 & 3.872 & 3.872 & 99.991 &  99.991 & 99.991 &  99.991 \\
Model 6 & 3.919 & 3.925 &  6.879 & 4.448 & 1.962 & 1.968 & 4.24 & 3.10 & 4.401 & 4.403 & 99.989 &  99.989 & 99.989 & 99.989 \\
Model 7 & 3.881 & 3.886 & 5.996 & 4.433 & 1.864 & 1.867 & 4.24 & 3.06 & 5.029  & 5.029 & 99.986 & 99.986 & 99.986 &  99.986 \\
Model 8 & 3.834 & 3.838  & 4.717 & 3.595  & 1.748 & 1.751 & 4.30 & 3.43 & 6.462 & 6.462 &  99.978 & 99.978 & 99.978 & 99.978 \\
Model 9 & 3.807 & 3.811 & 3.333 & 1.590 & 1.664 & 1.666 & 4.28 & 4.51 & 9.101 & 9.102 &  99.959 & 99.959 & 99.959 & 99.959 \\
Model 10 & 3.791 & 3.795 & 2.674 & 1.430 & 1.635 & 1.636 & 4.64 & 5.05 & 11.179 & 11.179 & 99.940 &  99.940 & 99.940 &  99.940 \\
Model 11 & 3.791 & 3.794 & 1.904 & 1.049 & 1.612 & 1.614 & 6.05 & 6.47 & 14.905 & 14.906 & 99.896 & 99.896 & 99.896 & 99.896 \\
\bottomrule
\end{tabular}%
}
\end{table*}

\begin{table*}[!t]
\caption{\label{tab:nsbh_ewtm_regression_metrics} Same as Table~\ref{tab:bns_ewtm_regression_metrics}, for the NSBH time-to-merger analysis.}
\centering
\resizebox{\textwidth}{!}{%
\begin{tabular}{c|cc|cc|cc|cc|cc|cc|cc}
\toprule
\multirow{2}{*}{EW-TM ANN} 
& \multicolumn{2}{c|}{MAE $\times 10^{-1}$} 
& \multicolumn{2}{c|}{MRE} 
& \multicolumn{2}{c|}{MSE$\times 10^{-1}$} 
& \multicolumn{2}{c|}{$d_{\max}$ [\%]} 
& \multicolumn{2}{c|}{MAPE$\times 10^{-3}$[\%]} 
& \multicolumn{2}{c|}{ExpVar} 
& \multicolumn{2}{c}{$R^2 \times 10^{-2}$} \\
\cmidrule(lr){2-3}
\cmidrule(lr){4-5}
\cmidrule(lr){6-7}
\cmidrule(lr){8-9}
\cmidrule(lr){10-11}
\cmidrule(lr){12-13}
\cmidrule(lr){14-15}
& Train & Test
& Train & Test
& Train & Test
& Train & Test
& Train & Test
& Train & Test
& Train & Test \\
\midrule

Model 1 & 8.235 & 8.235 & 12.168 & 12.533 & 14.676 & 14.739 & 8.69 & 7.71 & 14.464 & 14.433 & 99.875 & 99.875 & 99.875 & 99.875 \\
Model 2 & 7.191 & 7.156 & 10.629 & 9.766 & 10.739 & 10.613 & 9.81 & 8.05  & 15.584 & 15.531 & 99.868 & 99.870 & 99.868 & 99.870 \\
Model 3 & 6.353 & 6.322 & 9.534 & 8.416 & 8.076 & 7.983 & 9.01 & 8.52 & 16.842 & 16.782 & 99.860 & 99.862 & 99.860 & 99.862 \\
Model 4 & 3.659 & 3.661 & 1.892 & 2.626 & 1.954 & 1.955 & 7.15 & 7.86 & 14.067 & 14.071 & 99.953 & 99.953 & 99.953 & 99.953 \\
Model 5 & 3.558 & 3.556 & 1.802 & 1.886 & 1.831 & 1.833 & 8.14 & 7.94 & 16.082 & 16.087 & 99.941 & 99.941 & 99.941 & 99.941 \\
Model 6 & 3.476 & 3.478 & 1.700 & 1.759 & 1.726 & 1.727 & 9.23 & 9.26 & 18.312 & 18.319 & 99.926 & 99.926 & 99.926 & 99.926 \\
Model 7 & 3.409 & 3.404 & 1.614 & 1.666 & 1.641 & 1.636 & 10.49 & 10.49 & 20.783 & 20.767 & 99.907 & 99.907 & 99.907 & 99.907 \\
Model 8 & 3.294 & 3.293 & 1.467 & 1.491 & 1.508 & 1.505 & 13.76 & 13.73 & 26.421 & 26.484 & 99.859 & 99.858 & 99.859 & 99.858 \\
Model 9 & 3.174 & 3.117 & 1.311 & 1.262 & 1.373 & 1.375 & 20.46 & 19.27 & 37.148 & 37.174 & 99.746 & 99.747 & 99.746 & 99.747 \\
\bottomrule
\end{tabular}%
}
\end{table*}

\section{\label{app:CBC_found_missed_parameter_space} Recovered and missed signals across the GW parameter space}

\begin{figure*}[!thb]
    \centering
    
    \includegraphics[width=1\textwidth]{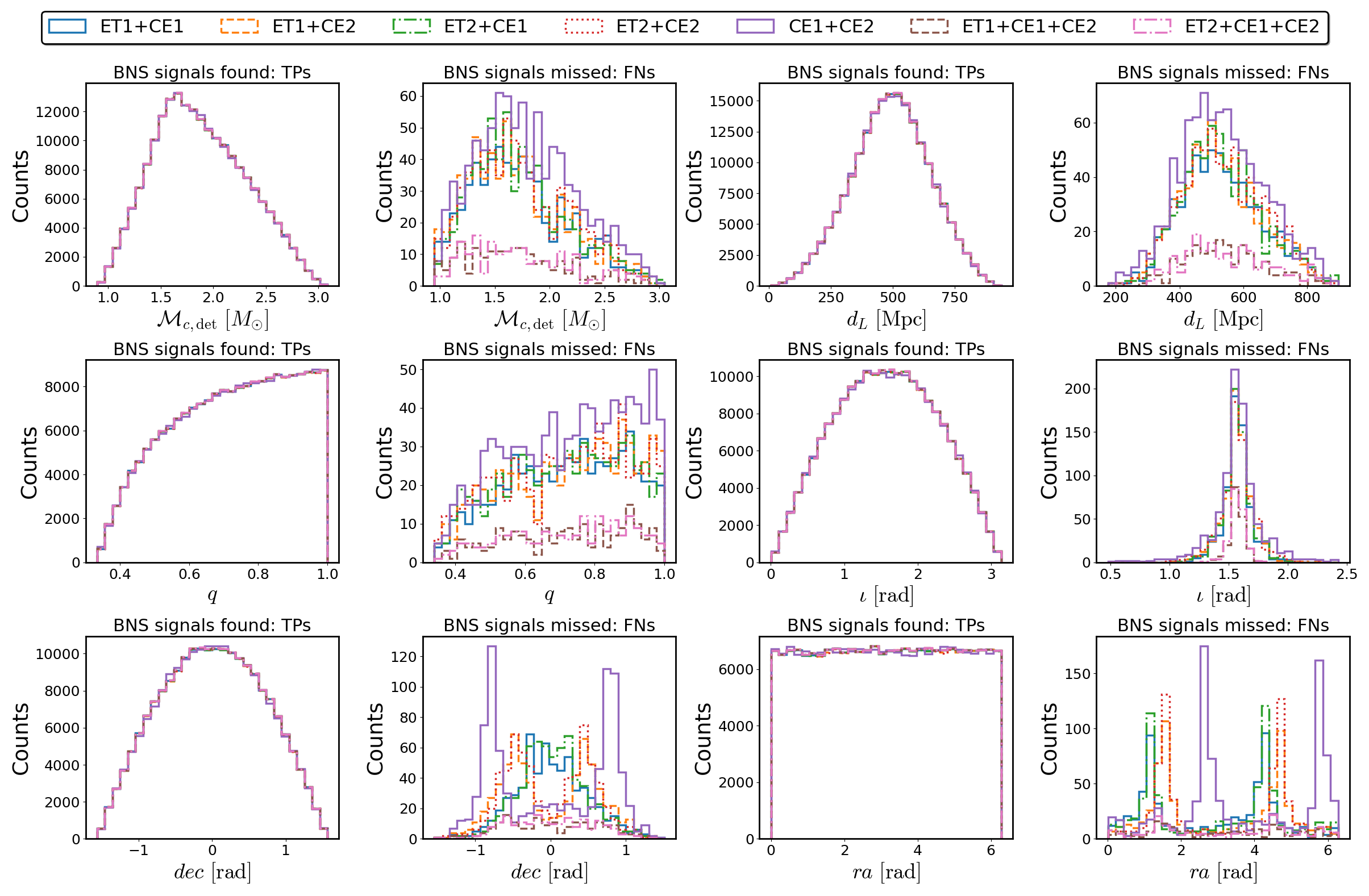}

    
    
    \caption{\label{fig:BNS_models_found_missed_plots} Cumulative true positives (found) and false negatives (missed) of the EW-ANN models for BNS signals across the GW parameter space.}
    
\end{figure*}

\begin{figure*}[!thb]
    \centering
    
    \includegraphics[width=1\textwidth]{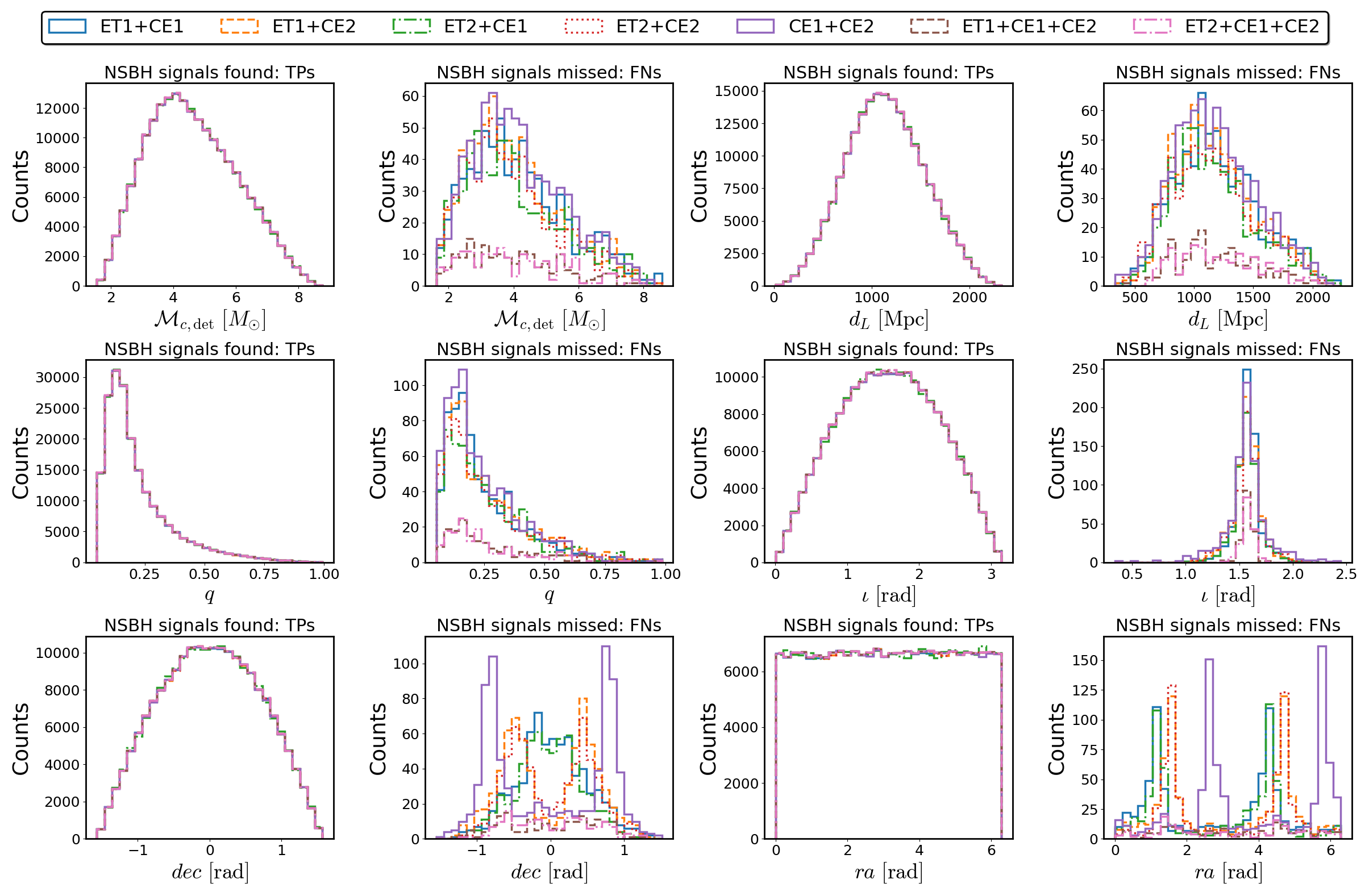}
    \caption{\label{fig:NSBH_models_found_missed_plots} Same as Fig. \ref{fig:BNS_models_found_missed_plots}, for the EW-ANN models applied to NSBH signals across the GW parameter space.}
    
\end{figure*}

In this appendix, we present additional visualizations of the cumulative recovery performance of the EW-ANN models across the GW parameter space for the BNS and NSBH injections considered in this work. Figures \ref{fig:BNS_models_found_missed_plots} and \ref{fig:NSBH_models_found_missed_plots} show the corresponding cumulative distributions of true positives (TPs) and false negatives (FNs) over the parameter space covered by the test sets, for the BNS and NSBH cases, respectively. These plots complement the main-text discussion by illustrating where the classifiers recover injections most efficiently and where missed detections remain concentrated. Across all CBC source classes and detector-network configurations considered, the classifiers recover the large majority of the 200000 injections in the corresponding test sets, while the three-detector networks consistently yield the smallest number of FNs. In all cases, these cumulative recovery results are consistent with the per-network-sample $\mathrm{FAP}\leq1\%$ requirement.

\section{\label{app:luminosity_distance_efficiency} Detection efficiency as a function of luminosity distance}

This section provides a complementary view of the PI-SNR-based efficiency analysis discussed in the main text by examining the dependence of the EW-ANN detection efficiency on luminosity distance. For each representative detector network and test dataset considered, the injected signals are grouped into luminosity-distance bins of width $50 \ \mathrm{Mpc}$. In each bin, we compute the mean luminosity distance across all signal injections, including both true positives and false negatives, and define the detection efficiency as the fraction of injections correctly classified. As in the detection-efficiency analysis as a function of network PI SNR, these efficiencies are evaluated at the adopted classification threshold, at which the corresponding EW-ANN models satisfy the per-network-sample $\mathrm{FAP}\leq1\%$ requirement.

\begin{figure*}[!thb]
    \centering
    \subfloat[ET2+CE1 detector: BNS case]{%
    \includegraphics[width=0.50\textwidth]{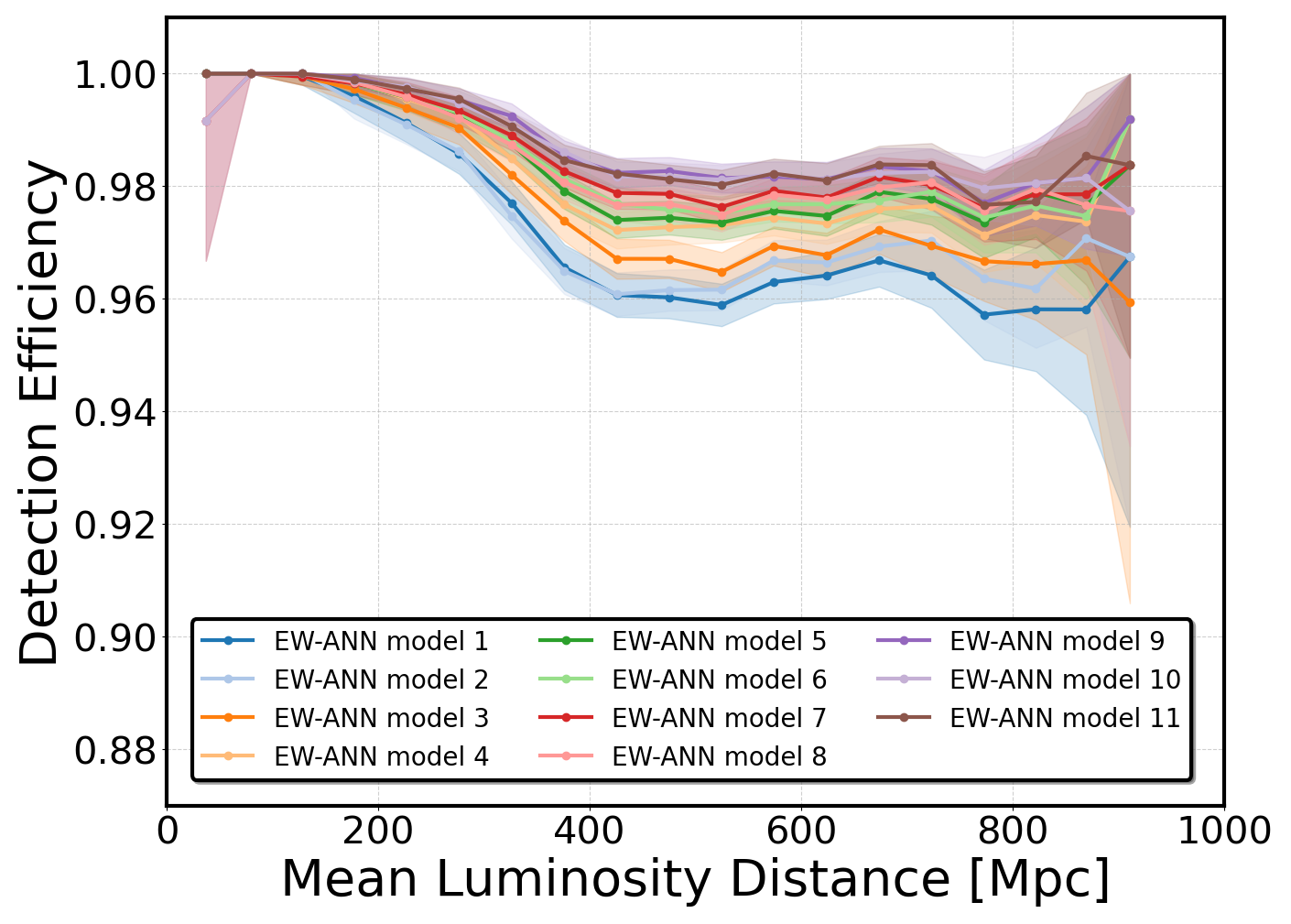}
    \label{fig:ETVG_CEH_BNS_det_efficiency_ds}}
    \subfloat[ET2+CE1+CE2 detector: BNS case]{%
    \includegraphics[width=0.50\textwidth]{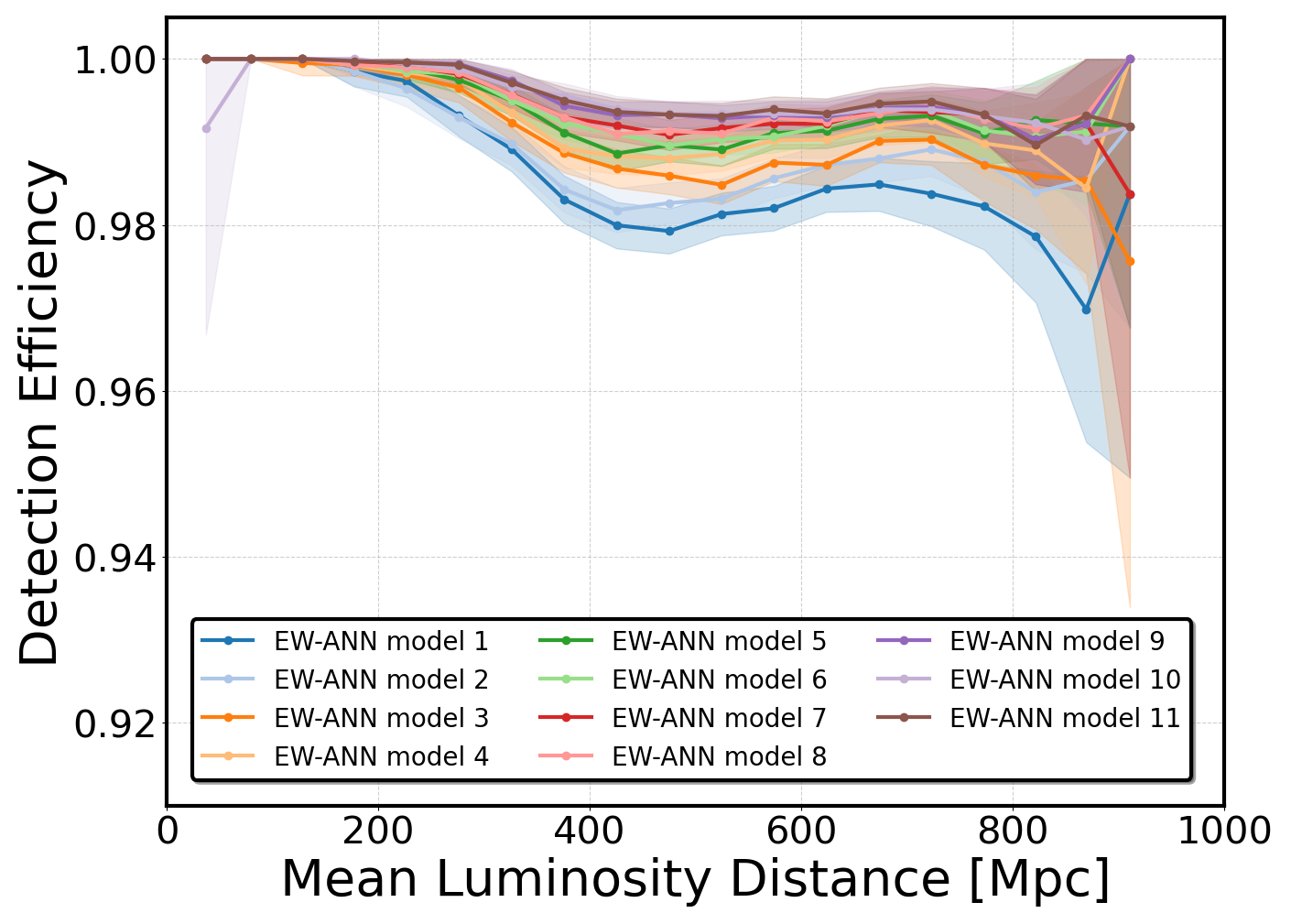}
    \label{fig:ETVG_CEL_CEH_BNS_det_efficiency_ds}}\\
    \subfloat[ET2+CE1 detector: NSBH case]{%
    \includegraphics[width=0.50\textwidth]{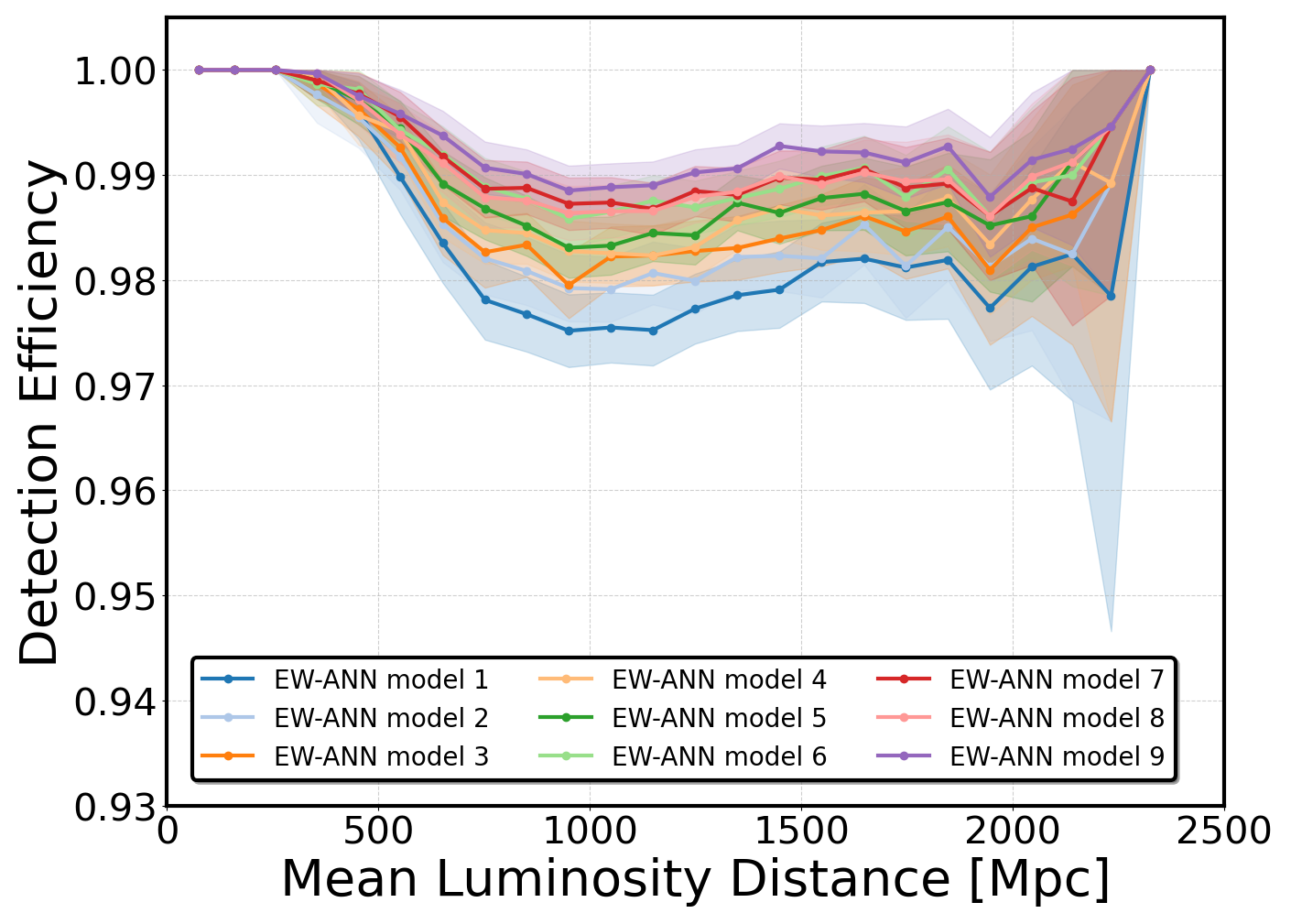}
    \label{fig:ETVG_CEH_NSBH_det_efficiency_ds}}
    \subfloat[ET2+CE1+CE2 detector: NSBH case]{%
    \includegraphics[width=0.50\textwidth]{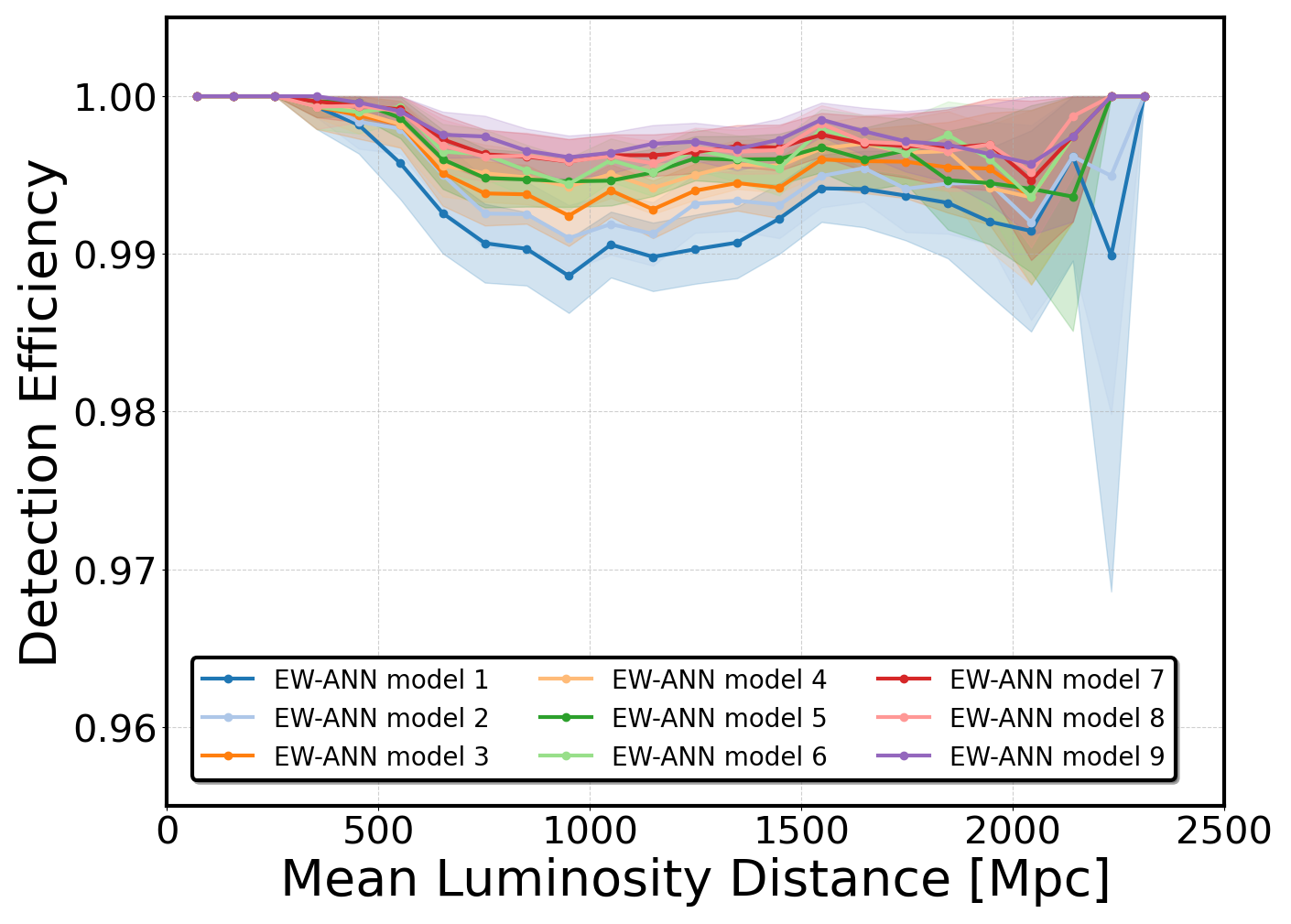}
    \label{fig:ETVG_CEL_CEH_NSBH_det_efficiency_ds}}\\
    \caption{\label{fig:detection_efficiency_luminosity_distance}
    EW-ANN detection efficiency as a function of mean luminosity distance for representative BNS and NSBH detector-network configurations. The top panel shows the BNS results for ET2+CE1 and ET2+CE1+CE2 detector network configurations, while the bottom panel shows the corresponding NSBH results. Colored curves denote the test-set detection efficiency of the different EW-ANN models, with shaded bands representing the associated $3\sigma$ uncertainty regions. In all cases, the corresponding EW-ANN models satisfy the per-network-sample $\mathrm{FAP}\leq1\%$ requirement.
    }
\end{figure*}

The resulting curves therefore illustrate how the performance of the trained network-based EW-ANN models varies with source distance. Representative results for the BNS and NSBH cases are shown in Fig.~\ref{fig:detection_efficiency_luminosity_distance}, focusing on the ET2+CE1 and ET2+CE1+CE2 detector-network configurations. Overall, the curves exhibit a clear luminosity-distance dependence, although they do not decrease strictly monotonically over the full sampled range. This behavior is expected because the injections are generated using chirp distance rather than luminosity distance alone. Since the conversion between chirp distance and luminosity distance depends on the chirp mass, binaries with different intrinsic parameters can populate the same luminosity-distance bin. As a result, injections at the same luminosity distance can have different chirp masses and therefore different expected signal strengths. Each luminosity-distance bin can thus contain a mixture of easier- and harder-to-detect systems, producing broad efficiency plateaus and bin-to-bin fluctuations instead of a strictly monotonic decrease.

\bibliography{apssamp}

\end{document}